\pdfoutput=1
\documentclass[11pt,a4paper]{article}
\usepackage[T1]{fontenc}
\usepackage[utf8]{inputenc}
\usepackage{lmodern}
\usepackage[margin=2.5cm]{geometry}
\usepackage{amsmath,amssymb,amsthm,mathtools}
\usepackage{microtype,booktabs,enumitem,graphicx,placeins,array}
\usepackage[authoryear,round]{natbib}
\usepackage{xcolor}
\usepackage[colorlinks=true,linkcolor=blue!45!black,citecolor=blue!45!black,urlcolor=blue!45!black]{hyperref}
\newtheorem{theorem}{Theorem}
\newtheorem{proposition}{Proposition}
\newtheorem{corollary}{Corollary}
\newtheorem{lemma}{Lemma}
\theoremstyle{definition}\newtheorem{assumption}{Assumption}
\theoremstyle{remark}\newtheorem{remark}{Remark}
\newcommand{\Prb}{\mathbb P}
\newcommand{\E}{\mathbb E}
\newcommand{\cZ}{\mathcal Z}

\newcommand{\ind}{\mathbf 1}
\newcommand{\dd}{\,\mathrm d}
\newcommand{\hA}{\widehat A}
\newcommand{\hG}{\widehat G}

\newcommand{\hS}{\widehat S}
\newcommand{\otw}{^{\otimes2}}

\title{Nonparametric identification and estimation\\ of Archimedean copula models for dependent censoring\\ with one excluded covariate}
\author{Lorenzo Tedesco\thanks{Department of Economics, University of Bergamo, Italy. \texttt{lorenzo.tedesco@unibg.it}}}
\date{}
\makeatletter
\renewcommand\paragraph{\@startsection{paragraph}{4}{\parindent}{0pt}{-0.35em}{\normalfont\normalsize\itshape}}
\makeatother
\begin{document}
\maketitle
\begin{abstract}
In survival analysis the event of interest is often censored by another event that depends on it. On a transplant waiting list, for instance, death is censored by transplantation, and the sickest patients are transplanted first. The distribution of the event time is then not identified, and Kaplan--Meier is biased. We show that a single covariate solves the problem if it affects the censoring time but neither the event time nor the dependence between the two. When the dependence is described by an Archimedean copula, the copula and the distributions of both times are then identified over the observed follow-up, without parametric assumptions. A continuous covariate needs no condition on the copula beyond the Archimedean form; a categorical one, such as a blood group, needs a mild condition on the copula, which a counterexample shows cannot simply be dropped. The result leads to a simple estimator: the model is a Cox regression whose regressor is the overall survival in each covariate group, and whose link function carries the dependence. We prove consistency for a version of the estimator with bounded slopes and asymptotic normality for a link with fixed knots. The estimator used in practice, which averages over the number of knots, is studied by simulation, including when the covariate is weak, and is illustrated on the US liver transplant waiting list.
\end{abstract}

\section{Introduction}
Let $T$ be the time to an event of interest and $C$ a censoring time that may depend on it. On a waiting list for liver transplantation, for instance, $T$ is death and $C$ is transplantation, and if organs go preferentially to the sickest patients, those who are transplanted early are those who would have died early. We observe $Y=\min(T,C)$, which of the two came first, and covariates. Without further assumptions the survival function of $T$, $S_T(t)=\Prb(T>t)$, is not identified: every law of the observables is reproduced by a model in which $T$ and $C$ are independent \citep{tsiatis1975}. Kaplan--Meier, which censors at $C$, estimates $S_T$ under that particular model, and its error under dependence does not shrink with the sample size.

Identification therefore needs restrictions. If the copula is known, the margins follow from the copula-graphic construction \citep{zhengklein1995,rivestwells2001}; the dependence is then chosen by the analyst, and within the Archimedean class the data cannot choose it without covariates \citep{wang2012}. If the margins are parametric or semiparametric and the copula belongs to a parametric family, the dependence parameter is identified \citep{czado2023,deresa2024,deresa2025}; what identifies it is the form of the margins, and a misspecified margin can bias it. If covariates act multiplicatively on both risks, the dependence is identified under a condition at the origin of time \citep{heckmanhonore1989,abbring2003,wang2015}. Exclusion restrictions avoid these structures. \citet{hiabu2025} and \citet{akhmedov2026} use two covariates, each excluded from one risk, to identify the parameter of a known Archimedean family, and \citet{shih2026} use two covariates excluded from the same risk to identify ratios of covariate effects under a nonparametric copula. According to the review of \citet{crommen2025}, identification with Archimedean copulas generally requires a parametric specification of at least one margin, the exception being these exclusion restrictions. Appendix~\ref{app:lit} gives a fuller account of the literature.

In this paper we assume neither a known copula or copula family, nor a model for either margin, nor a multiplicative effect of covariates. We do assume a strict Archimedean copula and one exclusion, which covers the copula as well as the margin of $T$. The price is the Archimedean form and, for a categorical covariate, a condition on the generator at one, which a counterexample shows cannot simply be dropped. On the waiting list, the ABO blood group is a candidate: it determines which donor organs a patient can receive and therefore the waiting time, and we know of no direct effect on the mortality of liver disease. Two invariances are assumed here: that the blood group does not change the distribution of the time to death, and that it does not change the dependence between death and transplantation. The second is the less transparent one; Section~\ref{sec:application} discusses both.

The mechanism is simple. An Archimedean copula is described by a single decreasing function $\phi$, its generator, which turns the joint survival function into a sum: $\Prb(T>t,C>c\mid Z=z)=\phi^{-1}\{\phi(S_T(t))+\phi(S_C(c\mid z))\}$, where $S_C(c\mid z)=\Prb(C>c\mid Z=z)$ is the survival function of the censoring time in the group with covariate value $z$. Independence is the case $\phi(u)=-\log u$, and the Clayton, Frank and Gumbel families are other choices of $\phi$. Let $G(t,z)=\Prb(T>t,C>t\mid Z=z)$ be the probability that neither event has occurred by time $t$ in that group, which is observable. Taking $c=t$, $\phi(G)$ is a sum of two terms, one for each time: $\phi(G(t,z))=\phi(S_T(t))+\phi(S_C(t\mid z))$. The first term has no $z$ in it: this is the exclusion, by which the covariate changes neither $S_T$ nor $\phi$. The rate at which subjects leave because of $T$, $p_1(t,z)=\mathrm d\,\Prb(Y\le t,\,T\le C\mid Z=z)/\mathrm dt$, is also observable, and multiplying it by $-\phi'(G(t,z))$ gives the derivative of the first term. With the true generator this product is therefore the same function of $t$ in every group; with a wrong generator it changes from group to group, and this is what identifies $\phi$. Once $\phi$ is known the margins follow: integrating the product over time gives $\phi(S_T(t))$, hence $S_T$, and the sum then gives $S_C(t\mid z)$ by difference.

\paragraph{Contributions.}
\begin{enumerate}[label=(\roman*),nosep,leftmargin=2em]
\item \emph{Identification.} With a continuous excluded covariate, the generator and both margins are identified with no further condition on the copula (Theorem~\ref{thm:continuous}); the generator is determined up to a multiplicative constant, which does not change the copula. The reason is that, as $z$ varies, $G(t,z)$ covers an interval, and these intervals overlap as $t$ varies.

With a categorical covariate, such as a blood group, $G(t,z)$ takes only a few values at each time and that argument is not available. One condition is then needed: the derivative of the generator at one must not vanish, $\phi'(1-)\ne0$. It holds for the Clayton and Frank copulas and fails for the Gumbel copula. Under it, the generator is identified over the range of survival probabilities observed during follow-up, and the margins over the follow-up period (Theorem~\ref{thm:categorical}).

Without the condition identification can fail: we construct two different models with a binary covariate, one of them with a Gumbel copula, that generate the same data (Proposition~\ref{prop:counter}). The condition is not always needed, however: with three or more groups the generator can be identified without it (Proposition~\ref{prop:multiscale}).
\item \emph{A regression representation.} The cause-specific hazard of $T$ in the group with covariate value $z$ is $\lambda_1(t\mid z)=a(t)\exp\{\psi(G(t,z))\}$, with a baseline $a(t)$ common to all groups and $\psi(u)=-\log\{-u\phi'(u)\}$ (Proposition~\ref{prop:cox}). This is a Cox model in which the regressor is $G(t,z)$, the probability that neither event has occurred in the subject's group. The link $\psi$ carries the dependence: it is constant under independence and linear in $\log u$ for the Clayton copula.
\item \emph{Estimation and theory.} The Cox form suggests the estimator. We replace $G(t,z)$ by its product-limit estimate in each group and maximise the partial likelihood over links $\psi$ that are piecewise linear in $\log u$, under a linear constraint which ensures that $\psi$ comes from a generator. The simplest such link, with two knots, has the form of the Clayton copula on the fitted range; we fit links with two to six knots and average them, with weights that favour the simpler ones unless the data ask for more. The estimate of $S_T$ then follows from the estimated baseline, as in a Cox model. Each fit is a convex optimisation problem, no density has to be estimated, and when the fitted link is constant the method returns the usual analysis that treats $C$ as independent censoring.

We prove consistency for a version of the estimator with bounded slopes and a number of knots that grows with the sample size (Theorem~\ref{thm:consistency}). When the link belongs to a fixed finite-dimensional family we prove asymptotic normality, with a variance that accounts for the estimation of $G$ (Theorems~\ref{thm:normal} and \ref{thm:Snormal}).

The exclusion is often plausible only among similar subjects: the blood group, for instance, is associated with the type of liver disease, which affects mortality. We then require it only within strata defined by such a covariate. Each stratum has its own baseline hazard and all strata share the link $\psi$, which gives a stratified Cox model (Section~\ref{sec:strata}).
\item \emph{Evidence.} Simulations locate the estimator against Kaplan--Meier and against parametric, semiparametric and neural competitors, and show how its precision depends on the strength of the excluded covariate (Section~\ref{sec:simulation}). The application uses 55,027 candidates on the US liver waiting list before MELD, with the blood group taken as excluded within diagnoses. The joint hypothesis of exclusion and independent censoring is rejected. Under the model, Kaplan--Meier understates the two-year latent probability of death on the list by 0.05 to 0.06 in each of the five diagnostic groups (Section~\ref{sec:application}).
\end{enumerate}

\paragraph{Relation to known results.} Three ingredients of the paper have precedents.

First, the identity on which everything rests (Lemma~\ref{lem:factor}) is known. For a given generator it is the formula of \citet{rivestwells2001}, who use it to estimate the margins when the copula is chosen by the analyst. What is new is to require that it gives the same answer for every value of $z$, which is what determines the generator.

Second, the condition on the derivative of the generator at one is not new. In frailty models it is the finite-mean condition of \citet{elbersridder1982}, and it appears in other settings in \citet{schwarz2013} and \citet{lowilke2022}.

Third, two papers use arguments close to ours in more restrictive models. \citet{akhmedov2026} uses the same invariance, with two exclusions and a copula family known up to a parameter. \citet{wang2015} compare groups with different covariate values in the way we do in the first step of the proof of Theorem~\ref{thm:categorical}, within a parametric frailty family and with proportional effects of the covariate on both risks.

Here there is no parametric family and no model for the effect of the covariate. To our knowledge the following are new: the identification of the whole generator from a single exclusion; the condition for categorical covariates, with its counterexample; the Cox representation; and the estimator. Table~\ref{tab:compare} sets the paper beside the closest results. Compared with those based on exclusion restrictions, there are three differences. The generator is a function to be identified, not a member of a parametric family. One exclusion is enough, where the earlier results that identify the dependence need two. And the same framework covers continuous and categorical covariates, although identification comes from different sources in the two cases. Appendix~\ref{app:lit} discusses the connections in detail.

\begin{table}[!htbp]\centering\small
\caption{What is assumed and what is identified in the closest results. Under finite follow-up, in this paper the generator is identified on the observed range of the overall survival and the margins on the observation horizon. Parametric: a family known up to a finite-dimensional parameter. Nonparametric: no family is assumed.}\label{tab:compare}
\setlength{\tabcolsep}{4pt}
\begin{tabular}{@{}>{\raggedright\arraybackslash}p{2.6cm}>{\raggedright\arraybackslash}p{2.8cm}>{\raggedright\arraybackslash}p{3.2cm}>{\raggedright\arraybackslash}p{2.9cm}>{\raggedright\arraybackslash}p{3.1cm}@{}}
\toprule
 & Excluded covariates & Copula & Margins & What is identified\\
\midrule
\citet{czado2023} & none & parametric family & parametric & the copula parameter and the margins\\
\addlinespace[5pt]
\citet{deresa2024} & none & parametric family & Cox model for $T$, parametric for $C$ & the copula parameter and the margins\\
\addlinespace[5pt]
\citet{deresa2025} & one continuous for each time & parametric Archimedean family & semiparametric transformation models & the copula parameter and the margins\\
\addlinespace[5pt]
\citet{hiabu2025} & two continuous, one for each risk & parametric: a known Archimedean family, one unknown parameter & nonparametric & the copula parameter, then both margins\\
\addlinespace[5pt]
\citet{akhmedov2026} & two categorical, one for each risk & parametric: a known Archimedean family, one unknown parameter & nonparametric & the copula parameter and both margins\\
\addlinespace[5pt]
\citet{shih2026} & two continuous, both for the same risk & nonparametric & nonparametric & ratios of covariate effects; not the copula, not the margins\\
\addlinespace[5pt]
This paper & one, continuous or categorical & nonparametric within the Archimedean class & nonparametric & the generator, up to scale, and both margins\\
\bottomrule
\end{tabular}
\end{table}

\paragraph{Outline.} Section~\ref{sec:model} states the model and the identity on which everything rests, Section~\ref{sec:identification} the identification results, Section~\ref{sec:estimation} the Cox representation and the estimator, and Section~\ref{sec:theory} the asymptotic theory. Sections~\ref{sec:simulation} and \ref{sec:application} contain the simulations and the application, and Section~\ref{sec:discussion} the limitations. Proofs and further results are in the Appendix.

\FloatBarrier
\section{Model and the basic identity}
\label{sec:model}
Let $T$ be the time to the event of interest, $C$ the time to the event that censors it, which may depend on $T$, and $Z$ a covariate with values in a set $\cZ$. The times $T$ and $C$ are latent: only the first of them is seen. Before administrative censoring, which is added in Section~\ref{sec:admin}, we observe $(Y,\Delta,Z)$, where $Y=\min(T,C)$ is the time of the first event and $\Delta=\ind\{T\le C\}$ indicates whether it is the event of interest.

\begin{assumption}[Strict bivariate Archimedean model with exclusion]\label{ass:model}
For all $t,c\ge0$ and $z\in\cZ$,
\begin{equation}\label{eq:model}
 H(t,c\mid z):=\Prb(T>t,C>c\mid Z=z)
 =\phi^{-1}\{\phi(S_T(t))+\phi(S_C(c\mid z))\}.
\end{equation}
The generator $\phi:(0,1]\to[0,\infty)$ is continuous, strictly decreasing and convex, $C^1$ on $(0,1)$, with $\phi(1)=0$ and $\lim_{u\downarrow0}\phi(u)=\infty$. Here $S_T(t)=\Prb(T>t)$ and $S_C(c\mid z)=\Prb(C>c\mid Z=z)$ are the marginal survival functions of the event time and of the censoring time, the margins for short; the first does not depend on $z$. The margins are continuous on $[0,\infty)$, $C^1$ on $(0,\infty)$ with strictly negative derivatives, equal to one at zero, positive at every finite time, and tend to zero at infinity. For a continuous covariate, $S_C(t\mid z)$ and its time derivative are jointly continuous for $t>0$.
\end{assumption}
The assumption contains two invariances: neither $S_T$ nor the copula depends on $z$. Exclusion from the margin alone would not suffice.

Write $G(t,z)=\Prb(Y>t\mid Z=z)$ and let $p_1(t,z)$, $p_2(t,z)$ be the densities of the subdistributions $\Prb(Y\le t,\Delta=1\mid Z=z)$ and $\Prb(Y\le t,\Delta=0\mid Z=z)$, so that $-\partial_tG=p_1+p_2$. Define
\begin{equation}\label{eq:qAB}
 q(u)=-\phi'(u),\qquad A(t)=\phi(S_T(t)),\qquad B(t,z)=\phi(S_C(t\mid z)).
\end{equation}
Then $q$ is continuous, positive and nonincreasing on $(0,1)$, $\phi(u)=\int_u^1q(v)\dd v$, and multiplying $q$ by a positive constant leaves the copula unchanged.

\begin{lemma}[Observable factorization]\label{lem:factor}
Under Assumption~\ref{ass:model}, for all $t>0$ and $z\in\cZ$,
\begin{equation}\label{eq:factor}
 \phi(G(t,z))=A(t)+B(t,z),\qquad
 p_1(t,z)\,q(G(t,z))=A'(t),\qquad
 p_2(t,z)\,q(G(t,z))=\partial_tB(t,z).
\end{equation}
In particular $A'(t)>0$ and $p_1(t,z)q(G(t,z))$ does not depend on $z$.
\end{lemma}
In integrated form the lemma says that
\begin{equation}\label{eq:Aint}
 A(t)=\int_0^t q(G(s,z))\,p_1(s,z)\dd s\qquad\text{is the same for every }z .
\end{equation}
For a known generator this is the copula-graphic formula of \citet{rivestwells2001}. For $q(u)=1/u$ the right-hand side is the cumulative cause-specific hazard of $T$, so \eqref{eq:Aint} can be read as: \emph{the right generator is the one that makes a $q$-weighted Nelson--Aalen curve of the event of interest free of the excluded covariate}. Section~\ref{sec:estimation} exploits the same restriction in the form of a regression model for the cause-specific hazard.

\section{Identification}
\label{sec:identification}
\subsection{Continuous excluded covariate}
\begin{assumption}[Continuous variation]\label{ass:variation}
The support of $Z$ is a compact nondegenerate interval. For every $t>0$, $z\mapsto S_C(t\mid z)$ is continuous and strictly monotone.
\end{assumption}

\begin{theorem}[Functional identification]\label{thm:continuous}
Suppose a model satisfies Assumptions~\ref{ass:model} and \ref{ass:variation}. If another model satisfying Assumption~\ref{ass:model}, with generator $\widetilde\phi$, induces the same law of $(Y,\Delta,Z)$, then $\widetilde\phi=a\phi$ for some $a>0$, $\widetilde S_T=S_T$ and $\widetilde S_C(\cdot\mid z)=S_C(\cdot\mid z)$ for all $z$.
\end{theorem}
The proof, in Appendix~\ref{app:ident}, shows that the ratio $\widetilde q/q$ is constant on each range $I_t=\{G(t,z):z\in\cZ\}$, and that these ranges overlap as $t$ varies.
Strict monotonicity in $z$ is sufficient, not necessary: the proof uses only that the ranges $I_t$ are nondegenerate intervals that move continuously with $t$ and together cover $(0,1)$. If moreover $S_C(t\mid z)=\exp\{-\Lambda(t)e^{\gamma z}\}$ with $\gamma\ne0$, then $\Lambda$ and $\gamma$ are identified as well, since $S_C$ is.

\subsection{Categorical covariate on a finite horizon}
With finitely many covariate values the ranges $I_t$ are finite sets and the overlap argument is unavailable. Identification then comes from the behaviour of the generator at one. We state the result on a finite horizon $\tau$ and for competitors that are merely monotone, because this is the form needed for estimation. For a nonincreasing $q\ge0$ write
\begin{equation}\label{eq:Ak}
 A_k(t;q)=\int_0^tq(G_k(s))\,p_{1k}(s)\dd s,\qquad G_k=G(\cdot,k),\ p_{1k}=p_1(\cdot,k).
\end{equation}

\begin{assumption}[Categorical variation]\label{ass:categorical}
$Z$ takes values in $\{1,\dots,K\}$, each with positive probability. There are two values $k\ne l$ with $G_k(t)\ne G_l(t)$ for every $t\in(0,\tau]$. The generator satisfies $q(1-):=\lim_{u\uparrow1}q(u)>0$.
\end{assumption}

\begin{theorem}[Categorical identification]\label{thm:categorical}
Let Assumptions~\ref{ass:model} and \ref{ass:categorical} hold with generator derivative $q_0$, and let $g=\min_kG_k(\tau)$. If $q:[g,1)\to[0,\infty)$ is nonincreasing and $A_k(t;q)=A_l(t;q)$ for all $k,l$ and all $t\in[0,\tau]$, then $q=aq_0$ almost everywhere on $[g,1)$ for some $a\ge0$. Consequently $q_0$ is identified up to scale on $[g,1)$, and $S_T$ and $S_C(\cdot\mid k)$ are identified on $[0,\tau]$. If the assumption holds for every finite horizon and $q$ is defined and nonincreasing on $(0,1)$, the conclusion holds on $(0,1)$.
\end{theorem}
The proof is in Appendix~\ref{app:ident}. Its core is short. Label the two separated groups so that $G_1<G_0$ and let $\Psi=G_1\circ G_0^{-1}$, an increasing map with $\Psi(x)<x$. Equality of the transformed curves gives $R(\Psi(x))=R(x)$ for $R=q/q_0$. Iterating $\Psi^{-1}$ drives $x$ to one, where $R$ has the limit $q(1-)/q_0(1-)$ because $q_0(1-)>0$. So $R$ is constant.

\begin{remark}[Frailty interpretation]\label{rem:frailty}
If $\phi^{-1}$ is the Laplace transform of a positive random variable $W$, model \eqref{eq:model} is a shared frailty model with $\Prb(T>t,C>c\mid W,z)=\exp[-W\{A(t)+B(c,z)\}]$, and $q(1-)=1/\E(W)$. The slope condition is therefore $\E(W)<\infty$, the condition of \citet{elbersridder1982}. It holds for independence, Clayton with $\theta>0$ (gamma frailty) and Frank with positive dependence; it fails for Gumbel and Joe with parameter above one. The condition $q(1-)>0$ does not need a frailty representation: it also holds for the Frank copula with negative dependence, which has none.
\end{remark}

\begin{proposition}[Failure without the slope condition]\label{prop:counter}
There are two observationally equivalent models with a binary covariate that satisfy Assumption~\ref{ass:model}, with generators that are not proportional. In the first the copula is Gumbel with parameter two. In both the censoring margin is proportional hazards with the same coefficient $\gamma=\log4$.
\end{proposition}
The construction, in Appendix~\ref{app:ident}, multiplies the Gumbel generator derivative by a log-periodic factor. The alternative generator lies outside the Gumbel family, so the example does not contradict identification of the Gumbel parameter within its family. It shows that, with a binary covariate, the nonparametric class is too large unless the behaviour of the generator at one is restricted. The slope condition is sufficient, not necessary. The counterexample needs a perturbation that is periodic in the logarithm of the cumulative hazard, with a period fixed by the two groups. A third group whose period is incommensurable with the first leaves no room for it, while commensurable periods, such as $\log2$ and $\log4$, still do. Proposition~\ref{prop:multiscale} in Appendix~\ref{app:ident} makes this precise for overall survival functions of the form $\exp\{-c_kh(t)\}$, and it covers the Gumbel copula with Weibull margins when three groups satisfy that condition, as in the four-group design of Section~\ref{sec:simulation}.

\subsection{A diagnostic}
Before any estimation, the data can show whether independent censoring is tenable. If $T$ and $C$ are independent given $Z$, the cause-specific hazard of $T$, which is observable, equals the hazard of $T$, and by the exclusion the latter does not depend on $z$. It must therefore be the same in every group.
\begin{corollary}[A log-rank diagnostic]\label{cor:logrank}
Under Assumption~\ref{ass:model}, if $T$ and $C$ are independent given $Z$, the cause-specific hazard of $T$ does not depend on $Z$. A log-rank test of the event of interest across the values of $Z$, treating the competing event as censoring, is therefore a test of the joint hypothesis of exclusion and independent censoring.
\end{corollary}
A rejection does not say which of the two fails, and a non-rejection is compatible with dependence that the test has no power against.

The direction of the differences is informative as well. When the dependence is positive, in the sense that $uq(u)$ is nonincreasing (a cross-ratio of at least one, Section~\ref{sec:estimation}), a group in which subjects leave faster overall cannot have a higher cause-specific hazard of $T$ (Proposition~\ref{prop:hazard} in Appendix~\ref{app:ident}): where exits are faster, those who remain are more strongly selected. More generally, the model does not fit every law of the observables, so the data can contradict it; Proposition~\ref{prop:compat} in Appendix~\ref{app:ident} characterises the laws it can generate.

\subsection{Administrative censoring}
\label{sec:admin}
Let $D$ be an administrative censoring time, independent of $(T,C)$ given $Z$, and suppose we observe $X=\min(Y,D)$ and the cause $\epsilon\in\{0,1,2\}$, with $\epsilon=0$ when $D$ comes first. If $\Prb(D\ge t\mid Z=z)>0$ for $t\le\tau$, the cause-specific hazards $\lambda_j=p_j/G$ are identified on $[0,\tau]$, and so are $G(t,z)=\exp\{-\int_0^t(\lambda_1+\lambda_2)\}$ and $p_j=G\lambda_j$. The identification results then apply on the horizon $[0,\tau]$: the generator is identified up to scale on $(g_\tau,1)$ with $g_\tau=\inf_{t<\tau,z}G(t,z)$, and the margins on $[0,\tau)$, because $S_T(t)\ge G(t,z)$ and $S_C(t\mid z)\ge G(t,z)$. For a categorical covariate $g_\tau=\min_kG_k(\tau)$ is the $g$ of Theorem~\ref{thm:categorical}, whose statement includes the endpoints $g$ and $\tau$. The generator is not point identified below $g_\tau$: for $\eta>0$ the generator $\phi(u)+\eta(g_\tau-u)_+^4$ is admissible and yields the same observable law before $\tau$. More generally, any continuation below $g_\tau$ that matches the identified part and satisfies the conditions on the generator in Assumption~\ref{ass:model} is observationally equivalent on the observation horizon. Functionals that depend on the whole generator, such as Kendall's tau, are therefore not identified under finite follow-up.

\section{Estimation}
\label{sec:estimation}
\subsection{A Cox model with an unknown link}
The identity $p_1q(G)=A'$ of Lemma~\ref{lem:factor} can be read as a regression model for the cause-specific hazard of the event of interest.
\begin{proposition}[Cox representation]\label{prop:cox}
Under Assumption~\ref{ass:model}, with or without the administrative censoring of Section~\ref{sec:admin}, the cause-specific hazard of the event of interest is
\begin{equation}\label{eq:cox}
 \lambda_1(t\mid z)=a(t)\exp\{\psi(G(t,z))\},\qquad a(t)=A'(t),\qquad\psi(u)=-\log\{u\,q(u)\}.
\end{equation}
Moreover:
\begin{enumerate}[label=(\roman*),nosep]
\item $q$ is nonincreasing if and only if $s\mapsto\psi(e^s)+s$ is nondecreasing on $(-\infty,0)$.
\item $T$ and $C$ are independent given $Z$ if and only if $\psi$ is constant. For the Clayton copula $\psi(u)=\theta\log u$; for Frank $\psi(u)=\log\{(e^{\theta u}-1)/(\theta u)\}$; for Gumbel $\psi(u)=-(\theta-1)\log(-\log u)-\log\theta$.
\item Multiplying $q$ by a constant adds a constant to $\psi$, which is absorbed by $a$.
\end{enumerate}
\end{proposition}

Model \eqref{eq:cox} is a Cox model \citep{cox1972} with three special features. The regressor is $G(t,z)$, the overall survival in the group of subjects with covariate value $z$. It varies with time and is not observed, but when $Z$ is categorical and each of its values has positive probability it is estimable at rate $\sqrt n$ by the product-limit estimator computed in each group. The link $\psi$ is unknown, subject to the shape constraint in (i). And the excluded covariate acts on the hazard only through $G(t,z)$: at a given time, groups with different overall survival have different cause-specific hazards of $T$ exactly to the extent that $\psi$ is not constant. This is the variation that identifies the generator in Theorems~\ref{thm:continuous} and \ref{thm:categorical}. The slope of $\psi$ has a direct meaning. The cross-ratio of \citet{oakes1989}, $-u\phi''(u)/\phi'(u)$, is the ratio between the hazard of one time when the other occurs at that moment and its hazard when the other has not yet occurred. It is one under independence and constant for the Clayton copula. Where $\psi$ is differentiable, it equals one plus the slope of $\psi$ in $\log u$ (Appendix~\ref{app:theory}). Estimating $\psi$ therefore amounts to estimating how the local dependence between $T$ and $C$ changes with the level of survival, and the Clayton family is the linear model in $\log G$.

\subsection{Partial likelihood on a shape-constrained sieve}
The sample consists of $n$ independent copies $(X_i,\epsilon_i,Z_i)$ of $(X,\epsilon,Z)$ from Section~\ref{sec:admin}. We first take $Z\in\{1,\dots,K\}$ and call its values cells; continuous covariates are treated in Section~\ref{sec:contz}. For cell $k$ and cause $j\in\{1,2\}$ let
\[
 N_{jk}(s)=\#\{i:Z_i=k,\ X_i\le s,\ \epsilon_i=j\},\qquad R_k(s)=\#\{i:Z_i=k,\ X_i\ge s\},
\]
the number of exits of cause $j$ up to time $s$ and the number of subjects at risk just before $s$. We write $\mathrm dN_{jk}(s)=N_{jk}(s)-N_{jk}(s-)$ for the number of exits of cause $j$ at time $s$, and $N_1=\sum_kN_{1k}$. The product-limit estimator of the overall survival is
\[
 \hG_k(t)=\prod_{s\le t}\Bigl\{1-\frac{\mathrm dN_{1k}(s)+\mathrm dN_{2k}(s)}{R_k(s)}\Bigr\}.
\]
Replacing $G(t,k)$ in \eqref{eq:cox} by the left limit $\hG_k(t-)$, which is predictable, the log partial likelihood of a candidate link is
\begin{equation}\label{eq:pl}
 \ell_n(\psi)=\sum_{k=1}^K\int_0^\tau\psi\bigl(\hG_k(s-)\bigr)\dd N_{1k}(s)
 -\int_0^\tau\log\Bigl[\sum_{l=1}^KR_l(s)\exp\bigl\{\psi\bigl(\hG_l(s-)\bigr)\bigr\}\Bigr]\dd N_1(s).
\end{equation}
With $K$ cells each risk-set sum has $K$ terms, so the criterion is cheap to evaluate. The baseline $a$ is profiled out, there is no smoothing in time, and each event is weighted by its risk set.

\paragraph{Sieve and shape constraint.} Let $\widehat u$ be the smallest value of $\hG_k(s-)$ over the event times $s\le\tau$ and the cells at risk, or $0.01$ if that value is smaller, and let $\log\widehat u=s_1<\dots<s_J=0$ be knots, the interior ones at equally spaced quantiles of the values $\hG_k(s-)$ at the events of interest. Knots that coincide, up to a tolerance of $10^{-6}$ on the survival scale, are merged. With $B_1,\dots,B_J$ the piecewise linear hat functions on these knots, we take
\begin{equation}\label{eq:sieve}
 \psi_\beta(u)=\sum_{j=1}^J\beta_jB_j(\log u),\qquad\beta_1=0,
\end{equation}
extended as a constant below $\widehat u$; $\beta_1=0$ fixes the scale of the generator. A link that is linear in $\log u$ on an interval has a constant cross-ratio there, so \eqref{eq:sieve} is a copula with a piecewise constant cross-ratio, in the same way as a piecewise exponential model has a piecewise constant hazard. With $J=2$ the link has the Clayton form on $[\widehat u,1]$,
\begin{equation}\label{eq:claytoncox}
 \lambda_1(t\mid k)=a(t)\,\bigl[\max\{\hG_k(t-),\widehat u\}\bigr]^{\theta},\qquad\theta\ge-1,
\end{equation}
an ordinary Cox regression on the single time-dependent covariate $\log\max\{\hG_k(t-),\widehat u\}$, which differs from $\log\hG_k(t-)$ only when some $\hG_k(t-)$ is below $0.01$. The generator is proportional to the Clayton generator on $[\widehat u,1]$, and its extension below $\widehat u$ has cross-ratio one; except at independence, this extension is not globally Clayton. We call this two-knot procedure the Clayton fit. By Proposition~\ref{prop:cox}(i), $q$ is nonincreasing exactly when
\begin{equation}\label{eq:cons}
 \beta_{j+1}-\beta_j\ \ge\ -(s_{j+1}-s_j),\qquad j=1,\dots,J-1,
\end{equation}
that is, when the cross-ratio is nonnegative on every piece. No sign is imposed on the dependence.

\paragraph{Estimator.} For a given number of knots, the estimator of the link is
\begin{equation}\label{eq:ppl}
 \widehat\beta=\arg\max_\beta\ \ell_n(\psi_\beta)\qquad\text{subject to \eqref{eq:cons}.}
\end{equation}
The objective is concave and the constraints are linear, so this is a convex program. We solve it by Newton iterations in which each step is a quadratic program. There is no penalty and no smoothing parameter. Existence of a maximiser in small samples and the role of an optional upper bound on the slopes are discussed in Appendix~\ref{app:theory}.

\paragraph{Number of knots.} The only tuning choice is the number of knots, and we average over it instead of selecting one value. For $J=2,\dots,6$ let $\widehat\psi_J$ be the link fitted by \eqref{eq:ppl} with $J$ knots, and let
\[
 \mathrm{HQ}(J)=-2\ell_n(\widehat\psi_J)+2\log\log\{N_1(\tau)\}\,(J-1)
\]
be the criterion of \citet{hannanquinn1979}, with $N_1(\tau)$ the number of events of interest up to $\tau$. The estimator of the link is the weighted average \citep{buckland1997}
\begin{equation}\label{eq:avg}
 \widehat\psi=\sum_{J=2}^6w_J\,\widehat\psi_J,\qquad w_J=\frac{\exp\{-\mathrm{HQ}(J)/2\}}{\sum_{J'=2}^6\exp\{-\mathrm{HQ}(J')/2\}} .
\end{equation}
An average of links that satisfy \eqref{eq:cons} satisfies it as well, so $\widehat\psi$ is the link of a generator; it is piecewise linear on the union of the knots. When the Clayton fit does as well as the richer ones it receives most of the weight, and the weight moves gradually to links with more knots as the evidence against it grows. Selecting a single $J$ by a criterion such as AIC is the obvious alternative; it switches between models from one sample to the next, and loses precision when the copula is Clayton (Appendix~\ref{app:sim}). The weights are a tuning rule: the count $J-1$ does not account for active shape constraints or for the estimation of the regressor. The results are insensitive to the largest $J$ allowed.

\paragraph{Why the link.} A generator can be represented in other ways: by a basis expansion of $\phi$ itself, through the Kendall distribution, or as the Laplace transform of a frailty distribution. Here the data inform on the generator only through $q=-\phi'$ evaluated at the overall survival (Lemma~\ref{lem:factor}), and pairs $(T,C)$ are never observed, so there is no empirical copula or Kendall distribution to start from. Modelling $\psi=-\log(uq)$ linearly in the parameters keeps the partial likelihood concave and the generator constraint linear, and it allows negative dependence, which a frailty representation does not.

\subsection{Latent survival function and other outputs}
The cumulative baseline $A=\phi(S_T)$ is estimated by the \citet{breslow1972} estimator, and the generator by integrating the link:
\begin{equation}\label{eq:breslow}
 \hA(t)=\int_0^t\frac{\mathrm dN_1(s)}{\sum_lR_l(s)\exp\{\widehat\psi(\hG_l(s-))\}},\qquad
 \widehat\phi(u)=\int_{\log u}^0\exp\{-\widehat\psi(e^s)\}\dd s,\qquad
 \hS_T(t)=\widehat\phi^{-1}\bigl(\hA(t)\bigr).
\end{equation}
Adding a constant to $\widehat\psi$ rescales $\hA$ and $\widehat\phi$ by the same factor and leaves $\hS_T$ unchanged. For the censoring margins, the third identity of Lemma~\ref{lem:factor} gives $\partial_tB(t,k)=e^{-\psi(G_k(t))}\lambda_2(t\mid k)$, with $\lambda_2$ the cause-specific hazard of censoring, so we take
\begin{equation}\label{eq:censor-est}
 \widehat B_k(t)=\int_0^t\exp\{-\widehat\psi(\hG_k(s-))\}\frac{\mathrm dN_{2k}(s)}{R_k(s)},\qquad
 \hS_C(t\mid k)=\widehat\phi^{-1}\bigl(\widehat B_k(t)\bigr).
\end{equation}
$\widehat B_k$ is nondecreasing in $t$ and starts at zero, so $\hS_C(\cdot\mid k)$ is nonincreasing and starts at one.

Two special cases locate the estimator. If $\widehat\psi$ is constant, $\hA$ is the Nelson--Aalen estimator of the cause-specific cumulative hazard from the pooled sample and $\hS_T=\exp(-\hA)$, the Fleming--Harrington form of Kaplan--Meier: when the fitted link is constant, the estimator returns the standard analysis. If $\widehat\psi$ is replaced by a known $\psi_0$, \eqref{eq:breslow} is a pooled version of the copula-graphic estimator of \citet{zhengklein1995} and \citet{rivestwells2001} in which the cells are combined with risk-set weights.

The fitted link is itself of interest: a plot of $\widehat\psi$ against $u$ shows the direction of the dependence (increasing for positive dependence) and its departure from the Clayton shape. Two simple tests of independent censoring are available. The first is the log-rank test of Corollary~\ref{cor:logrank} across cells. The second is the likelihood ratio test of $\theta=0$ in \eqref{eq:claytoncox}, with one degree of freedom. Like the log-rank test, it tests exclusion and independent censoring jointly. Because $\hG_k(s-)$ is predictable, under this null hypothesis the score of \eqref{eq:claytoncox} at $\theta=0$ is a martingale. The clipping does not disturb this argument. Every value $\hG_k(s-)$ that enters the partial likelihood is at least the minimum that defines $\widehat u$, so clipping at $\widehat u$ is the same as clipping at $0.01$, and the partial likelihood of \eqref{eq:claytoncox} is that of the fixed basis $b(u)=\log\max(u,0.01)$, up to an additive constant that does not matter. Under the standing assumptions of Section~\ref{sec:theory} and Assumption~\ref{ass:fd} for this basis, Corollary~\ref{cor:tests}(i) gives the $\chi^2_1$ limit of the score and likelihood ratio statistics, although the covariate is estimated. The information comes from the differences between the $b(G_k(t))$: differences between the $G_k$ that are confined below $0.01$ contribute nothing.

\subsection{Continuous excluded covariate}
\label{sec:contz}
For a continuous $Z$ we cut its range at the empirical quantiles into $L$ bins and treat the bins as cells, with default $L$ equal to $1.5\,n^{1/5}$ rounded (5 bins for $n=500$, 7 for $n=2000$). Within a bin the overall survival is a mixture over $z$, for which \eqref{eq:cox} does not hold exactly; the approximation improves as the bins shrink. Few, large bins are nevertheless preferable in samples of moderate size, because the product-limit estimator of a small cell is noisy and this noise enters the link as measurement error in the regressor (Table~\ref{tab:simsens}). We do not provide theory for this case.

\subsection{Covariates that affect the event time}
\label{sec:strata}
The exclusion restriction is often more plausible given other covariates. Let $W$ be a covariate with values $w\in\{1,\dots,m\}$ and $\rho_w=\Prb(W=w)>0$, and suppose that Assumption~\ref{ass:model} holds given $W=w$ for every $w$, with margins $S_T(t\mid w)$ and $S_C(c\mid z,w)$ and generator $\phi_w$. The covariate $W$ may now affect the event time, the censoring time and the distribution of $Z$; what is required is that $Z$ is excluded within each stratum. Administrative censoring, when present, is assumed independent of $(T,C)$ given $(Z,W)$. Write $G(t,z,w)$ for the overall survival of the cell $(z,w)$, $A_w=\phi_w(S_T(\cdot\mid w))$ and $g_w=\inf_{t<\tau,z}G(t,z,w)$.
\begin{corollary}[Stratified model]\label{cor:strata}
Suppose that Assumption~\ref{ass:model} holds given $W=w$ for every $w$.
\begin{enumerate}[label=(\roman*),nosep]
\item If the conditions of Theorem~\ref{thm:continuous} or of Theorem~\ref{thm:categorical} hold given $W=w$, then $\phi_w$ is identified up to scale on $(g_w,1)$, and $S_T(\cdot\mid w)$ and $S_C(\cdot\mid z,w)$ are identified on $[0,\tau)$.
\item The cause-specific hazard of the event of interest is $\lambda_1(t\mid z,w)=a_w(t)\exp\{\psi_w(G(t,z,w))\}$, with $a_w=A_w'$ and $\psi_w(u)=-\log\{-u\phi_w'(u)\}$.
\item If the strata have the same copula, that is $\phi_w=c_w\phi$ for constants $c_w>0$, then
\begin{equation}\label{eq:coxstrat}
 \lambda_1(t\mid z,w)=a_w(t)\exp\{\psi(G(t,z,w))\},\qquad\psi(u)=-\log\{-u\phi'(u)\},
\end{equation}
where the baselines are now $a_w/c_w$, which we again denote by $a_w$. If, in addition, the conditions in (i) hold in every stratum, $\psi$ is identified up to one additive constant on $(\min_wg_w,1)$.
\end{enumerate}
\end{corollary}
Parts (i) and (ii) are Theorems~\ref{thm:continuous} and \ref{thm:categorical}, Section~\ref{sec:admin} and Proposition~\ref{prop:cox} applied given $W=w$. In (iii), each stratum identifies $\psi$ up to an additive constant on $(g_w,1)$; these intervals all end at one, so they are nested and the constant is the same for all of them. Model \eqref{eq:coxstrat} is a stratified Cox model with a common link. A common generator is a restriction across strata, and it can be assessed by comparing the fit of \eqref{eq:coxstrat} with separate fits by stratum.

Estimation changes little. Let $N_{1kw}$, $R_{kw}$ and $\hG_{kw}$ be the counting process, the risk set and the product-limit estimator of cell $k$ in stratum $w$. The log partial likelihood is the sum over the strata,
\begin{equation}\label{eq:plstrat}
 \ell_n(\psi)=\sum_{w=1}^m\biggl[\sum_{k}\int_0^\tau\psi(\hG_{kw}(s-))\dd N_{1kw}(s)
 -\int_0^\tau\log\Bigl\{\sum_{l}R_{lw}(s)e^{\psi(\hG_{lw}(s-))}\Bigr\}\dd N_{1w}(s)\biggr],
\end{equation}
with $N_{1w}=\sum_kN_{1kw}$, and the link is estimated as in \eqref{eq:ppl} and \eqref{eq:avg}, with the knots at the quantiles of $\hG_{kw}(s-)$ over all strata. Each stratum has its own Breslow estimator, and
\[
 \hA_w(t)=\int_0^t\frac{\mathrm dN_{1w}(s)}{\sum_lR_{lw}(s)\exp\{\widehat\psi(\hG_{lw}(s-))\}},\qquad
 \hS_T(t\mid w)=\widehat\phi^{-1}\bigl(\hA_w(t)\bigr),
\]
and the marginal survival function is estimated by $\hS_T(t)=\sum_w\widehat\rho_w\,\hS_T(t\mid w)$,
where $\widehat\rho_w$ is the sample proportion of stratum $w$. The last quantity estimates the marginal survival function of $T$ under an exclusion that is required only within the strata. With one stratum the estimator is that of Section~\ref{sec:estimation}.

\subsection{Inference}
We use the nonparametric bootstrap, resampling individuals and repeating every step, including the weights over the number of knots and, for a continuous covariate, the bins. Percentile intervals are reported. Section~\ref{sec:theory} gives the limit distribution for a correctly specified finite-dimensional link with inactive constraints, with a variance estimator; the behaviour of the averaged estimator is assessed by simulation in Section~\ref{sec:simulation}.

\section{Asymptotic theory}
\label{sec:theory}
Throughout this section $Z$ is categorical with $p_k=\Prb(Z=k)>0$, $y_k(t)=\Prb(X\ge t\mid Z=k)$ satisfies $y_k(\tau)>0$ for all $k$, and Assumptions~\ref{ass:model} and \ref{ass:categorical} hold with generator derivative $q_0$ and link $\psi_0$. Let $g=\min_kG_k(\tau)$ and fix $g_*\in(0,g)$. In this section the scale is fixed by $\psi(1)=0$ instead of $\beta_1=0$; the two normalisations give the same $\hS_T$.

\subsection{Consistency}
Let $\Psi_\Theta$ be the set of functions $\psi$ on $[g_*,1]$ with $\psi(1)=0$ such that $s\mapsto\psi(e^s)$ is Lipschitz with derivative in $[-1,\Theta]$ almost everywhere, for a fixed $\Theta\ge0$. The lower bound is the generator constraint; the upper bound says that the cross-ratio is at most $1+\Theta$ on $[g_*,1]$. $\Psi_\Theta$ is compact for the supremum norm.

\begin{assumption}[Sieve]\label{ass:sieve}
(a) $\psi_0-\psi_0(1)\in\Psi_\Theta$. (b) The sieve $\Psi_n$ consists of the elements of $\Psi_\Theta$ that are piecewise linear in $\log u$ with knots $\log g_*=s_1<\dots<s_{J_n}=0$, possibly data-dependent, whose largest gap tends to zero in probability.
\end{assumption}
Part (a) requires $\psi_0(1)<\infty$, that is $q_0(1-)>0$, the slope condition of Theorem~\ref{thm:categorical}; it excludes the Gumbel copula. No rate is imposed on $J_n$: the shape constraint makes the class compact, so the sieve only needs to be dense.

\begin{theorem}[Consistency]\label{thm:consistency}
Let $\widehat\psi_n$ maximise $\ell_n(\psi)$ over $\Psi_n$, and let $\hA$, $\widehat\phi$ and $\hS_T$ be defined from $\widehat\psi_n$ by \eqref{eq:breslow}. Under Assumption~\ref{ass:sieve}, with the scale $\psi_0(1)=0$, that is $q_0(1-)=1$,
\[
 \sup_{u\in[g,1]}|\widehat\psi_n(u)-\psi_0(u)|\to0,\qquad
 \sup_{t\le\tau}|\hA(t)-A(t)|\to0,\qquad
 \sup_{t\le\tau}|\hS_T(t)-S_T(t)|\to0
\]
in probability.
\end{theorem}
The proof (Appendix~\ref{app:theory}) is a standard argument for M-estimators on a compact class \citep[Theorem~5.7]{vdv1998}: uniform convergence of $n^{-1}\ell_n$ to $M$ over $\Psi_\Theta$, which uses the uniform consistency of $\hG_k$ and the equicontinuity of the class, and a Kullback--Leibler identity for the limit of $n^{-1}\ell_n$ (Lemma~\ref{lem:unique}), which is where identification enters through Corollary~\ref{cor:ae}.

The censoring margins are estimated consistently under the same conditions, and the theorem extends to the stratified model of Section~\ref{sec:strata} (Corollaries~\ref{cor:censorconsistency} and \ref{cor:strataconsistency} in Appendix~\ref{app:theory}).

\emph{Theorem and implementation.} The estimator of Theorem~\ref{thm:consistency} is implemented, with knots equally spaced in $\log u$ on $[\log g_*,0]$, fixed in advance, whose number grows with $n$. The default estimator of Section~\ref{sec:estimation} differs from it in three ways: it imposes no upper bound on the slopes, its knots are at sample quantiles of the regressor, and it averages over two to six knots with data-dependent weights. Theorem~\ref{thm:consistency} does not cover it. In the categorical designs of Section~\ref{sec:simulation}, with five to seven knots and $\Theta=10$, the two estimators have similar accuracy under the copulas that the theorem covers: the ratio of their RMSEs, averaged over the time points, is between 0.83 and 1.16. Under the Gumbel copula, which the theorem does not cover, the estimator of the theorem is worse, with up to 2.5 times the RMSE at $n=4000$ (Table~\ref{tab:simbounded}, Appendix~\ref{app:sim}). Table~\ref{tab:scope} summarises which procedure is covered by which result.

\begin{table}[!htbp]\centering\small
\caption{Procedures and the results that cover them. Simulation: assessed by simulation only.}\label{tab:scope}
\setlength{\tabcolsep}{5pt}
\begin{tabular}{@{}>{\raggedright\arraybackslash}p{7.2cm}>{\raggedright\arraybackslash}p{3.3cm}>{\raggedright\arraybackslash}p{4.3cm}@{}}
\toprule
Procedure & Consistency & Limit distribution and variance\\
\midrule
Bounded slopes, knots on $[\log g_*,0]$ with largest gap tending to zero & Theorem~\ref{thm:consistency}, Corollaries~\ref{cor:censorconsistency} and \ref{cor:strataconsistency} & not available\\
\addlinespace
Knots fixed in advance, link in the sieve, inactive constraints & Theorem~\ref{thm:normal} & Theorems~\ref{thm:normal}, \ref{thm:Snormal} and \ref{thm:stratanormal}, Corollaries~\ref{cor:var} and \ref{cor:stratavar}\\
\addlinespace
Default: knots at sample quantiles, average over the number of knots, no upper bound on the slopes & simulation & simulation (bootstrap)\\
\addlinespace
Bootstrap intervals, continuous covariate in bins & simulation & simulation\\
\bottomrule
\end{tabular}
\end{table}

\subsection{Inference for a finite-dimensional link}
For fixed knots and a link in the sieve the problem is a finite-dimensional Cox-type regression with an estimated regressor. In this subsection $\lambda_{jk}$ is the cause-specific hazard of cause $j\in\{1,2\}$ in cell $k$, so that $\lambda_{1k}(t)=a(t)e^{\psi_0(G_k(t))}$ and $\lambda_{1k}+\lambda_{2k}=-G_k'/G_k$, and for subject $i$
\[
 M_{ji}(t)=\ind\{X_i\le t,\epsilon_i=j\}-\int_0^t\ind\{X_i\ge s\}\lambda_{jZ_i}(s)\dd s,\qquad M_i=M_{1i}+M_{2i},
\]
are the martingales of the two causes. We write $\otw$ for the outer product of a vector with itself.
\begin{assumption}[Finite-dimensional link]\label{ass:fd}
\begin{enumerate}[label=(\alph*),nosep]
\item The hazards $\lambda_{jk}$ are bounded on $[0,\tau]$.
\item $b=(b_1,\dots,b_d)^\top:(0,1]\to\mathbb R^d$ is bounded, $s\mapsto b(e^s)$ is Lipschitz, and there are finitely many points $g_*<\kappa_1<\dots<\kappa_m<1$ such that $b$ is twice continuously differentiable with bounded derivatives on each of the intervals into which they divide $[g_*,1]$. The functions $1,b_1,\dots,b_d$ are linearly independent on $[g,1]$.
\item The link is $\psi_\beta(u)=\beta^\top b(u)$ and $\psi_0=\psi_{\beta_0}+\text{constant}$ on $[g_*,1]$; nothing is required below $g_*$.
\item $\widehat\beta$ is a maximiser, when one exists, of $\ell_n(\psi_\beta)$ over a closed convex set $\mathcal C\subseteq\mathbb R^d$ that contains a neighbourhood of $\beta_0$.
\end{enumerate}
\end{assumption}
The link of Clayton form on the observed range is $d=1$, $b(u)=\log\max(u,g_*)$ for some $g_*<g$, $\mathcal C=[-1,\infty)$. The sieve \eqref{eq:sieve} with \emph{fixed} knots $s_1<\dots<s_J$ and $s_2>\log g$, so that only the lowest knot lies at or below the observed range, is $b=(B_2(\log u),\dots,B_J(\log u))^\top$, with the $\kappa$'s at the interior knots and $\mathcal C$ given by \eqref{eq:cons}; if $s_2\le\log g$, then $B_1\equiv0$ on $[g,1]$ and $1=B_2+\dots+B_J$ there. Part (d) requires the shape constraints to be inactive at $\beta_0$. A maximiser exists with probability tending to one. The derivative $\psi_0'$ below is the derivative from the left at the points $\kappa_j$.

Let $b_k(t)=b(G_k(t))$, $s^{(0)}(t)=\sum_kp_ky_k(t)e^{\psi_0(G_k(t))}$, $\pi_k(t)=p_ky_k(t)e^{\psi_0(G_k(t))}/s^{(0)}(t)$, $\bar b(t)=\sum_k\pi_k(t)b_k(t)$, and
\begin{align}
 \Sigma&=\sum_kp_k\int_0^\tau y_k(t)\{b_k(t)-\bar b(t)\}\otw\lambda_{1k}(t)\dd t,\label{eq:Sigma}\\
 \Gamma_k(v)&=\frac1{y_k(v)}\int_v^\tau y_k(s)\{b_k(s)-\bar b(s)\}\,\psi_0'(G_k(s))\,G_k(s)\,\lambda_{1k}(s)\dd s,\label{eq:Gam}\\
 \Omega&=\sum_kp_k\int_0^\tau y_k(t)\Bigl[\{b_k(t)-\bar b(t)+\Gamma_k(t)\}\otw\lambda_{1k}(t)+\Gamma_k(t)\otw\lambda_{2k}(t)\Bigr]\dd t.\label{eq:Om}
\end{align}
The matrix $\Sigma$ is the information of the partial likelihood when the regressor is known; it is positive definite, again a consequence of identification (Proposition~\ref{prop:normal}, Appendix~\ref{app:theory}).

\begin{theorem}[Link parameter]\label{thm:normal}
Under Assumption~\ref{ass:fd},
\[
 \sqrt n(\widehat\beta-\beta_0)=\Sigma^{-1}\frac1{\sqrt n}\sum_{i=1}^n\eta_i+o_P(1),\qquad
 \eta_i=\int_0^\tau\{b_{Z_i}(s)-\bar b(s)\}\dd M_{1i}(s)+\int_0^\tau\Gamma_{Z_i}(s)\dd M_i(s),
\]
where the $\eta_i$ are independent and identically distributed with mean zero and variance $\Omega$. Hence $\sqrt n(\widehat\beta-\beta_0)\to N(0,\Sigma^{-1}\Omega\Sigma^{-1})$ in distribution.
\end{theorem}
The first term of $\eta_i$ is the usual score of a Cox model. The second is the effect of estimating the regressor: an error in $\hG_k$ at time $v$ moves the regressor of cell $k$ at all later times, and $\Gamma_k(v)$ accumulates these effects. Under independent censoring $\psi_0'=0$, so $\Gamma_k=0$, $\Omega=\Sigma$ and the limit variance is the inverse information $\Sigma^{-1}$; for the Clayton link $\psi_0'(u)u=\theta_0$ and the correction is proportional to the dependence parameter.

\emph{Further results.} Appendix~\ref{app:theory} contains the remaining results for a finite-dimensional link. The estimator $\hS_T$ is asymptotically linear, and $\sqrt n(\hS_T-S_T)$ converges weakly in $\ell^\infty[0,\tau]$ to a centred Gaussian process whose covariance has, besides the usual Breslow term, a term for the estimated regressor and a term for $\widehat\beta$ (Theorem~\ref{thm:Snormal}). Replacing the population quantities in $\Sigma$, $\Gamma_k$, $\Omega$ and in that covariance by their sample counterparts gives consistent variance estimators (Corollary~\ref{cor:var}). Under independence the likelihood ratio statistic for $\beta_0=0$ is asymptotically $\chi^2_d$. When $\psi_0$ is not constant, $\Omega\ne\Sigma$ in general and likelihood ratio statistics are not asymptotically chi-squared; Wald statistics based on $\widehat\Sigma^{-1}\widehat\Omega\widehat\Sigma^{-1}$ should then be used, and one of them tests whether strata share the link parameter (Corollary~\ref{cor:tests}). In the stratified model of Section~\ref{sec:strata} the link is common to the strata and the baselines are not, so the estimators of different strata are correlated through $\widehat\beta$. Theorem~\ref{thm:stratanormal} gives their joint limit and that of the standardised estimator, and Corollary~\ref{cor:stratavar} the variance estimators.

\emph{Scope.} Appendix~\ref{app:sim} checks the variance formulas by simulation, without and with strata and for a link outside the Clayton family (Tables~\ref{tab:simavar}, \ref{tab:simavarstrat} and \ref{tab:simavarnl}): the standard errors that ignore the estimated regressor are about one third too small under dependence. The application uses the bootstrap, and the Wald test of Corollary~\ref{cor:tests}(iii). The theorems assume fixed knots, a link in the family and shape constraints that are inactive at the truth. They do not cover constraints that bind, where the bootstrap can fail \citep{andrews2000}, knots placed at sample quantiles, the average over the number of knots, or a misspecified family. We do not prove the consistency of the bootstrap. The theorems give the asymptotic linearity on which it rests, and Corollary~\ref{cor:var} gives Wald intervals that do not need it; the percentile intervals of Section~\ref{sec:simulation}, which recompute the weights in each resample, are assessed by simulation.

\section{Simulation study}
\label{sec:simulation}
\emph{Design.} The main design mimics a waiting list for organ transplantation: the excluded covariate has four equiprobable groups, like the ABO blood groups, which change the rate of the competing event and nothing else. The event time has survival $S_T(t)=\exp(-t^{1.5})$ and the censoring time $S_C(t\mid z)=\exp\{-\rho(z)t^{1.5}\}$, with $\rho\in\{0.3,0.7,1.4,2.8\}$. The copula is independence, Clayton with Kendall's $\tau_K\in\{0.25,0.5\}$, Frank with $\tau_K\in\{0.5,-0.25\}$, or Gumbel with $\tau_K=0.5$. Administrative censoring is $U(0,3)$ and the horizon is $\tau=1$, where $S_T(1)=0.37$; about 40\% of the observations are events of interest and 40\% are dependently censored. Sample sizes are $n\in\{500,1000,2000,4000\}$, with 1000 replications. Every scenario is repeated with non-Weibull margins: a log-normal $T$, with $\log T\sim N(-0.27,0.8^2)$ so that again $S_T(1)=0.37$, and a log-logistic $C$, $S_C(t\mid z)=[1+\{t/m(z)\}^{\beta(z)}]^{-1}$, with medians $m(z)=1.1\{\log2/\rho(z)\}^{2/3}$, that is 1.1 times those of the Weibull design, and shapes $\beta(z)\in\{1,5/3,7/3,3\}$, so that the hazards are neither monotone nor proportional across groups. The Gumbel scenarios violate the slope condition of Theorem~\ref{thm:categorical} and Assumption~\ref{ass:sieve}(a); the four-group Weibull design is nevertheless identified, by Proposition~\ref{prop:multiscale}. With the non-Weibull margins the overall survivals are not of the form required there, and identification of the Gumbel scenario is not covered by our results. In every scenario the proposed estimator is the default one of Section~\ref{sec:estimation}, which the theorems of Section~\ref{sec:theory} do not cover (Table~\ref{tab:scope}). We compare the proposed estimator \eqref{eq:avg} with Kaplan--Meier, the Clayton fit \eqref{eq:claytoncox}, and a fully parametric fit in the spirit of \citet{czado2023}. The parametric fit has Weibull margins and a Clayton, Frank or Gumbel copula chosen by the likelihood, so it is correctly specified with Weibull margins. Appendix~\ref{app:sim} adds the semiparametric estimator of \citet{deresa2024} and the neural estimator of \citet{zhang2024}, binary and continuous covariates, copulas outside the theory, violations of the exclusion restriction, heavier censoring, tests, tuning constants and the tables.

\begin{figure}[!htbp]
\centering\includegraphics[width=\textwidth]{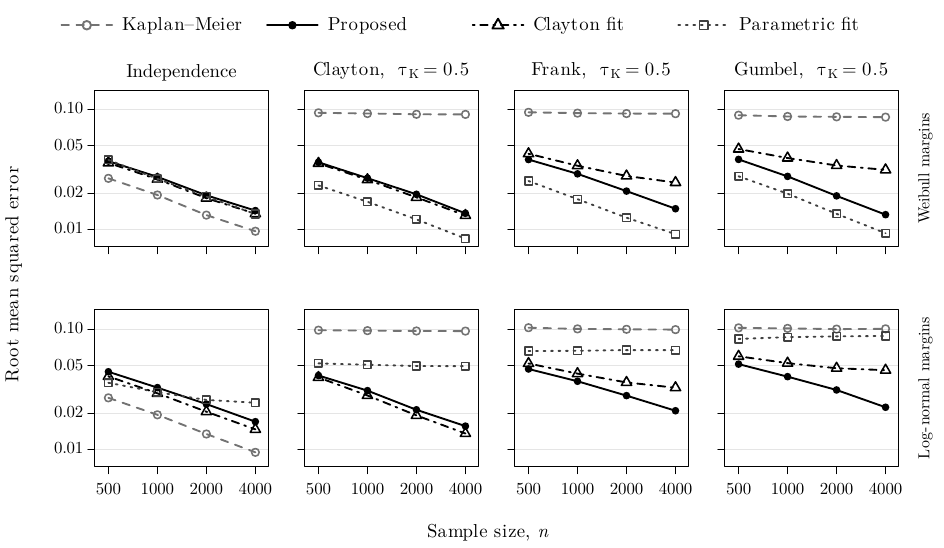}
\caption{Root mean squared error of estimators of $S_T$ against the sample size, four groups (logarithmic axes): independent censoring and three copulas with Kendall's $\tau_K=0.5$. Top row: Weibull margins, under which the parametric fit is correctly specified. Bottom row: log-normal $T$ and log-logistic $C$, under which it is misspecified.}\label{fig:simrmse}
\end{figure}

\emph{Point estimation.} Figure~\ref{fig:simrmse} shows the root mean squared error (RMSE), averaged over $t\in\{0.25,0.5,0.75,1\}$, under independence and in the three scenarios with $\tau_K=0.5$; the other two scenarios are in Appendix~\ref{app:sim}. Under dependence Kaplan--Meier has a bias between 0.07 and 0.14 that does not decrease with the sample size. The bias of the proposed estimator is small by comparison and decreases with the sample size: at $n=4000$ it is at most 0.03 in every scenario. It is largest under negative Frank dependence, where the average moves away from the Clayton link slowly. Three comparisons show what the flexibility costs and what it buys; the figures behind them are in Appendix~\ref{app:sim}.

\emph{Against the Clayton fit.} When the copula is Clayton or independence, the Clayton fit is correctly specified and the proposed estimator loses little: a few per cent in RMSE with Weibull margins, and up to 16\% with log-normal margins. Under the Frank copula with $\tau_K=0.5$ and the Gumbel copula the Clayton fit has a bias that does not vanish, and at $n=4000$ the RMSE of the proposed estimator is clearly smaller, by 40\% and 58\% with Weibull margins and by 36\% and 51\% with log-normal margins. Under negative Frank dependence the gain is smaller, 17\% and 11\%. With Weibull margins the weights in \eqref{eq:avg} behave accordingly: the Clayton fit has a mean weight of about 0.7 when it is correct, and of 0.09 and 0.00 at $n=4000$ under the Frank copula with $\tau_K=0.5$ and the Gumbel copula. The average leaves the Clayton fit more slowly under negative Frank dependence, where that weight is still 0.56, and with log-normal margins, where it is between 0.12 and 0.68 under the Frank and Gumbel copulas.

\emph{Against the parametric fit.} When the Weibull margins are correct, the parametric fit is more precise: under positive dependence the RMSE of the proposed estimator is about one and a half times larger. This is the price of leaving both margins and the generator unspecified. With log-normal margins the parametric fit is biased at every sample size, and at $n=4000$ the proposed estimator is the more accurate of the two in every scenario.

\emph{Against Kaplan--Meier under independence.} Here Kaplan--Meier is efficient (first column of Figure~\ref{fig:simrmse}), and the RMSE of the proposed estimator is 1.4 to 1.8 times that of Kaplan--Meier. The Clayton fit, with a single dependence parameter, loses almost as much, so most of the price is that of not assuming independence, not that of the flexible link.

The semiparametric competitor is nearly unbiased when its copula family and its model for $C$ are right, with an RMSE 1.8 to 2.7 times that of the proposed estimator; otherwise its error depends on how the two misspecifications interact, and ranges from a bias of up to 0.15 to an RMSE close to that of the proposed estimator. The neural competitor, as implemented and trained here, is biased in all scenarios (Table~\ref{tab:simcomp}).

\emph{Intervals.} The percentile bootstrap intervals have nominal level 95\%, and the weights over the number of knots are computed again in every resample. Under independence and the Clayton and Frank copulas their coverage is close to nominal, between 0.92 and 0.97. Under the Gumbel copula, where the slope condition fails, they undercover at the earliest time point, with coverage down to 0.86, and are close to nominal later (Table~\ref{tab:simbootmain}). The intervals of the Clayton fit are valid when the Clayton model holds and fail badly when it does not. For a correctly specified link with fixed knots, the Wald intervals of Corollary~\ref{cor:var} are close to nominal without strata. In the stratified design they undercover for the Clayton parameter when the smallest stratum has only about 300 subjects. Standard errors that ignore the estimated regressor are too small under dependence, by about one third (Tables~\ref{tab:simavar}, \ref{tab:simavarstrat} and \ref{tab:simavarnl}).

\emph{Strength of the excluded covariate.} Identification does not say how much information the covariate carries. Table~\ref{tab:simstrength} in Appendix~\ref{app:sim} takes a binary covariate and lets the ratio $\kappa$ of the censoring rates of the two groups fall from 5 to 1.1, so that the difference $\delta_G$ between the overall survival of the two groups at $\tau$ falls from 0.215 to 0.013. Three regimes appear. When the two rates differ by a factor of two or more ($\delta_G\ge0.09$), the estimator works well at $n=1000$ and clearly improves on Kaplan--Meier under dependence. For ratios of 1.25 and 1.5 it is imprecise at $n=1000$ and useful at $n=4000$, so a weaker covariate can be compensated by a larger sample. At $\kappa=1.1$ the precision hardly improves with the sample size: the estimator gains little on Kaplan--Meier under dependence and is far worse under independence. Having only 15\% of the sample in one group costs little when $\kappa\ge2$. As the covariate weakens, the bootstrap intervals become wider and generally conservative; this was checked at $n=1000$ in these binary Weibull designs only. Two observable quantities move with the strength, $\delta_G$ and the standard error of the Clayton parameter from Corollary~\ref{cor:var}, and we recommend reporting both. The table does not support a threshold that would be valid across designs.
\FloatBarrier
\section{Application: the US liver waiting list before MELD}
\label{sec:application}
\paragraph{Data.} We use the Standard Transplant Analysis and Research file of the Organ Procurement and Transplantation Network (OPTN). The cohort consists of adults first listed for a liver transplant between 1 January 1990 and 26 February 2002, the day before livers began to be allocated by the MELD score \citep{wiesner2003}. The event of interest $T$ is death on the list, including removal as too sick to transplant, and the competing event $C$ is a deceased-donor transplant. Follow-up ends on 26 February 2002: the 14,500 candidates still on the list on that day are administratively censored there, so that the whole observation period is under the allocation rules that preceded MELD. Living-donor transplants and other removals from the list are also treated as independent censoring, an assumption that we do not test. The main analysis uses the 55,027 candidates with a reported primary diagnosis, with 10,784 deaths, 25,791 transplants and 18,452 censored episodes; the 11,378 candidates without one, almost all listed before 1997, return in the sensitivity analysis. The horizon is $\tau=730$ days. Appendix~\ref{app:application} gives the details of the cohort.

\paragraph{The excluded covariate and the strata.} The covariate $Z$ is the ABO blood group. Before MELD, livers were allocated within blood-group-compatible candidates, and a group O candidate can receive only a group O organ, so the blood group shifts the time to transplant. Among the candidates with a reported diagnosis, the median time to transplant is 755 days in group O and 213 days in group AB, and a log-rank test of transplant across groups gives $\chi^2=996$ on 3 degrees of freedom. We know of no direct effect of the blood group on the mortality of a given liver disease. The blood group varies with ethnicity, however, and ethnicity with the cause of liver disease, so the exclusion is more credible within diagnoses than in the whole cohort. We therefore use the stratified model of Section~\ref{sec:strata}, with the primary diagnosis at listing as the stratifying covariate $W$: acute liver failure, hepatitis C, alcoholic liver disease, cholestatic disease (primary biliary cirrhosis and sclerosing cholangitis) and other diagnoses (Table~\ref{tab:stratdesc}). The diagnosis may change the mortality on the list, the time to transplant and the distribution of the blood group. What we assume is that, within a diagnosis, the blood group changes neither the distribution of $T$ nor the copula. The second part holds if organs are directed towards sicker candidates in the same way in every blood group, which is harder to argue (Section~\ref{sec:discussion}). Within diagnoses the blood groups are similar in age, sex, urgency status at listing and period of listing: the largest difference between two groups is 0.18 standard deviations (Table~\ref{tab:stratbalance} in Appendix~\ref{app:application}). This supports the first part of the assumption for these covariates only; ethnicity is not in our extract.

\paragraph{Diagnostic.} The log-rank test of death across blood groups, with transplant treated as censoring and stratified by diagnosis, gives $\chi^2=31.4$ on 3 degrees of freedom ($p=7\times10^{-7}$); without stratification it gives 34.1. Within the strata the statistic is between 6.0 and 8.6, with $p<0.05$ in three of the five (Table~\ref{tab:stratdesc}). By Corollary~\ref{cor:logrank} applied within diagnoses, the joint hypothesis of exclusion and independent censoring is rejected. Among all candidates, group O has the highest overall survival on the list and a higher death hazard than group A: in a Cox model for death with age, sex and year of listing, the hazard ratio of group A against group O is 0.88 (0.85 to 0.92). This is the direction that Proposition~\ref{prop:hazard} allows when the cross-ratio is at least one. Groups B and AB do not differ significantly from group O (hazard ratios 0.98 and 0.97). The same pattern would arise if group O candidates were sicker within diagnoses for reasons that the available covariates do not capture, that is, if the exclusion failed.

\begin{figure}[!htbp]
\centering\includegraphics[width=\textwidth]{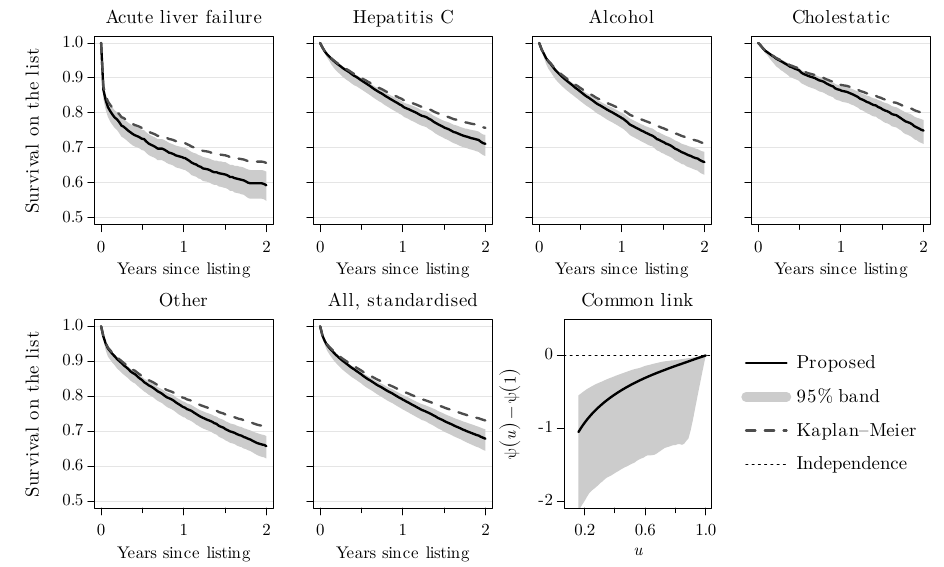}
\caption{Liver waiting list, 1990--2002, candidates with a reported diagnosis: latent survival on the list by primary diagnosis and standardised to the diagnosis mix of the cohort. Proposed estimator with a common generator and pointwise 95\% percentile bootstrap intervals (1000 samples), and Kaplan--Meier with transplant treated as censoring. Last panel: the common link $\psi(u)-\psi(1)$ with its pointwise 95\% bootstrap intervals; the dotted line is the constant link of independent censoring. Based on OPTN data as of October 2, 2026.}\label{fig:app}
\end{figure}

\paragraph{Estimates.} We fit model \eqref{eq:coxstrat} with a generator common to the five strata, and for comparison a separate generator in each stratum. Table~\ref{tab:strat} and Figure~\ref{fig:app} report the latent survival on the list by diagnosis, that is $S_T(t\mid w)$, the survival that the model attributes to death alone. With the common generator, the likelihood ratio statistic of independence against the Clayton link is 16.3 ($p=5\times10^{-5}$), and the Clayton parameter is $\widehat\theta=0.56$ (95\% bootstrap interval 0.27 to 0.89). In the average \eqref{eq:avg} the Clayton fit has weight 0.86, so the fitted link is close to the Clayton link. In the bootstrap samples its mean weight is 0.63, so the intervals of the link are wider than intervals computed within the Clayton family. The link excludes the constant link of independent censoring over most of its range (Figure~\ref{fig:app}, last panel).

In each of the five diagnostic groups, under the maintained model Kaplan--Meier overstates the two-year latent survival on the list by between 0.046 and 0.064, and the bootstrap intervals of the differences exclude zero (Table~\ref{tab:stratfull} in Appendix~\ref{app:application}). In terms of the latent probability of dying on the list within two years, Kaplan--Meier gives 0.34 for acute liver failure, 0.24 for hepatitis C, 0.29 for alcoholic liver disease and 0.20 for cholestatic disease, against 0.41, 0.29, 0.34 and 0.25 for the proposed estimator. These are probabilities for the latent death-time distribution specified by the model; they are not the observable probabilities of dying before a transplant. The latent distribution describes mortality on the list if no candidate were transplanted, a hypothetical quantity whose interpretation in competing risks has long been debated \citep{prentice1978,andersenkeiding2012}. The order of the diagnoses is the same with the two estimators. Standardised to the diagnosis mix of the cohort, the two-year latent survival is 0.731 for Kaplan--Meier and 0.679 (0.644 to 0.706) for the proposed estimator, a difference of 0.052 (0.026 to 0.086).

\paragraph{Sensitivity.} The model with a common generator is a restriction across diagnoses. Separate fits by diagnosis need only the exclusion within each stratum and are less precise. They give a standardised two-year survival of 0.677 (0.642 to 0.699), within 0.01 of the common fit. Within the Clayton specification, the Wald test of Corollary~\ref{cor:tests}(iii) does not reject a common dependence parameter ($Q=1.1$ on 4 degrees of freedom), although with little power. We also changed the stratifying covariate, fixed the number of knots at four or eight, and added the candidates without a reported diagnosis as a sixth stratum. In these analyses the one-year latent survival is between 0.769 and 0.799, against 0.803 to 0.816 for Kaplan--Meier, and the common Clayton parameter is between 0.44 and 0.56. A parametric fit with Weibull margins on all candidates, without strata, selects the Frank copula and gives a larger correction: a two-year survival of 0.556, against 0.673 for the proposed estimator and 0.724 for Kaplan--Meier. The two analyses agree on the direction of the correction and not on its size. Appendix~\ref{app:application} reports these analyses.

As for the strength of the excluded covariate, among the candidates with a reported diagnosis the overall survival at two years is 0.364 in group O, 0.295 in group A, 0.294 in group B and 0.198 in group AB. The two largest groups thus differ by 0.07 and the extreme ones by 0.17. These pooled contrasts document the variation across blood groups; they do not calibrate the strength of the within-diagnosis design against the binary simulations of Table~\ref{tab:simstrength}. The application illustrates the method on a period with a coherent allocation rule. It is not an estimate for current practice.

\begin{table}[!htbp]\centering\small
\caption{Latent survival on the liver waiting list by diagnosis: Kaplan--Meier, which treats transplantation as independent censoring, and the proposed estimator with the blood group excluded within diagnoses, with 95\% bootstrap intervals. The last row weights the diagnoses by their share of the cohort. Table~\ref{tab:stratfull} in Appendix~\ref{app:application} gives the full results. Based on OPTN data as of October 2, 2026.}\label{tab:strat}
\begin{tabular}{l cc cc}
\toprule
 & \multicolumn{2}{c}{One year} & \multicolumn{2}{c}{Two years}\\
\cmidrule(lr){2-3}\cmidrule(lr){4-5}
Diagnosis & Kaplan--Meier & Proposed & Kaplan--Meier & Proposed\\
\midrule
Acute liver failure & 0.71 & 0.67 (0.64, 0.70) & 0.66 & 0.59 (0.55, 0.63)\\
Hepatitis C & 0.84 & 0.82 (0.79, 0.83) & 0.76 & 0.71 (0.68, 0.74)\\
Alcohol & 0.81 & 0.78 (0.76, 0.80) & 0.71 & 0.66 (0.62, 0.69)\\
Cholestatic & 0.88 & 0.86 (0.83, 0.88) & 0.80 & 0.75 (0.71, 0.78)\\
Other & 0.80 & 0.77 (0.74, 0.78) & 0.71 & 0.66 (0.62, 0.69)\\
\addlinespace
All (standardised) & 0.81 & 0.79 (0.76, 0.80) & 0.73 & 0.68 (0.64, 0.71)\\
\bottomrule
\end{tabular}
\end{table}

\FloatBarrier
\section{Discussion}
\label{sec:discussion}
Under the variation conditions of Section~\ref{sec:identification}, one covariate that shifts censoring, and nothing else, identifies the dependence between an event time and its censoring time within the Archimedean class. Neither the generator nor the margins need to be specified. The model is then a Cox model for the cause-specific hazard of the event, in which the regressor is the overall survival of the subject's covariate group and the link is a transform of the generator. This makes estimation a convex partial-likelihood problem, gives the Clayton copula the role of the linear model, and keeps the standard analysis as the special case of a constant link.

Several limitations should be kept in mind. The Archimedean assumption is restrictive: it imposes exchangeable dependence governed by a function of one variable. The exclusion restriction covers the copula as well as the margin, and the second part is hard to defend from subject-matter knowledge alone. The compatibility conditions of Proposition~\ref{prop:compat} are testable, and a formal specification test is a natural next step. The categorical theorem needs $q_0(1-)>0$, a finite frailty mean when the model has a frailty representation, and the consistency result also assumes a link with bounded slopes. Both conditions rule out the Gumbel copula; when they fail, identification depends on the design (Propositions~\ref{prop:counter} and \ref{prop:multiscale}). Under finite follow-up the generator is identified only above the smallest observed overall survival, so Kendall's tau is not identified.

Giving up independent censoring is also expensive. Under independence the proposed estimator has 1.4 to 1.8 times the RMSE of Kaplan--Meier, and with a weak excluded covariate it can be far worse than Kaplan--Meier (Table~\ref{tab:simstrength}). When the analyst is willing to trust parametric margins and a named copula family, full maximum likelihood in the style of \citet{czado2023} is more efficient. With the misspecified log-normal margins of Section~\ref{sec:simulation}, the proposed estimator had the smaller RMSE in every scenario at $n=4000$; at $n=500$ the parametric fit was still better under independence and weak Clayton dependence.

The asymptotic theory covers a sieve with bounded slopes (consistency) and a finite-dimensional link with inactive constraints (limit distribution). Several problems are open: rates of convergence for a growing sieve; the consistency of the bootstrap; inference when shape constraints bind, when the knots are data-dependent, or for the average over the number of knots; the efficiency of the partial likelihood when the regressor is estimated; a theory for continuous excluded covariates that controls the bias of binning; and covariates affecting both risks that are continuous or too many to stratify on.

\paragraph{Acknowledgements.} This work was partially funded by the European Union under the Horizon Europe programme, project EARTH-AID (grant agreement No.~101291194). Views and opinions expressed are however those of the author only and do not necessarily reflect those of the European Union or the European Research Executive Agency (REA). Neither the European Union nor the granting authority can be held responsible for them. The author also acknowledges the support of the INdAM group ``Gruppo Nazionale per il Calcolo Scientifico'' (GNCS), of which he is a member. The data reported here have been supplied by the United Network for Organ Sharing as the contractor for the Organ Procurement and Transplantation Network. The interpretation and reporting of these data are the responsibility of the author(s) and in no way should be seen as an official policy of or interpretation by the OPTN or the U.S. Government. Based on OPTN data as of October 2, 2026.

\paragraph{Use of generative AI.} The author used generative AI tools to help derive and check the proofs, to write the code and to edit the text. The application was carried out in compliance with the OPTN data use agreement, and no patient-level data were shared with any AI tool: the data were stored and analysed on computers under the author's control, and the AI tools had access to the analysis code and to aggregated results only. The author has verified all results and takes full responsibility for the content of the paper.

\paragraph{Reproducibility.} All results except those of the neural estimator are produced by the R scripts of the replication package at \url{https://github.com/tedescolor/dependent-censoring-replication}, whose README describes each script; the fits of the neural estimator are computed with the authors' code, as described under ``Estimators'' in Appendix~\ref{app:sim}. The OPTN data cannot be redistributed and must be requested from the OPTN; the replication package contains neither the data nor any output of the application.

\appendix
\section{Proofs and further results for Sections~\ref{sec:model} and \ref{sec:identification}}
\label{app:ident}
We use repeatedly that $q=-\phi'$ is positive on $(0,1)$. It is nonnegative and nonincreasing because $\phi$ is decreasing and convex, and if $q(u_0)=0$ for some $u_0<1$, then $q=0$ on $[u_0,1)$ and $\phi$ would be constant there, which contradicts strict monotonicity.

\begin{proof}[Proof of Lemma~\ref{lem:factor}]
Fix $z$ and write $H(t,c)=H(t,c\mid z)$. By \eqref{eq:model} and the smoothness of $\phi$ and of the margins, $H$ has continuous first partial derivatives on $(0,\infty)^2$. By \eqref{eq:model},
\begin{equation}\label{eq:phiH}
 \phi\{H(t,c)\}=A(t)+B(c,z),\qquad t,c\ge0 .
\end{equation}
\emph{First identity.} Since $G(t,z)=\Prb(T>t,C>t\mid Z=z)=H(t,t)$, setting $c=t$ in \eqref{eq:phiH} gives $\phi(G(t,z))=A(t)+B(t,z)$.

\emph{Second identity.} The event that $Y\in(t,t+h]$ and $\Delta=1$ is $\{t<T\le t+h,\ C\ge T\}$. It contains $\{t<T\le t+h,\ C>t+h\}$ and is contained in $\{t<T\le t+h,\ C>t\}$, and the two differ by a subset of the square $\{t<T\le t+h,\ t<C\le t+h\}$, whose probability is $\{H(t,t)-H(t+h,t)\}-\{H(t,t+h)-H(t+h,t+h)\}=o(h)$ by the mean value theorem and the continuity of $\partial_tH$. So $\Prb(t<Y\le t+h,\Delta=1\mid z)=H(t,t)-H(t+h,t)+o(h)$ and $p_1(t,z)=-\partial_tH(t,c)|_{c=t}$. In particular no joint density is needed, and ties $T=C$ have probability zero. Differentiating \eqref{eq:phiH} in $t$ gives $\phi'\{H(t,c)\}\,\partial_tH(t,c)=A'(t)$. At $c=t$, $H(t,t)=G(t,z)$, so
\[
 p_1(t,z)=-\frac{A'(t)}{\phi'(G(t,z))}=\frac{A'(t)}{q(G(t,z))} .
\]
\emph{Third identity.} In the same way $p_2(t,z)=-\partial_cH(t,c)|_{t=c}$ and $\phi'\{H(t,c)\}\,\partial_cH(t,c)=\partial_cB(c,z)$.

Finally $A'(t)=\phi'(S_T(t))S_T'(t)$ is the product of two negative numbers, so it is positive, and $p_1q(G)=A'$ does not depend on $z$.
\end{proof}

\begin{proof}[Proof of Theorem~\ref{thm:continuous}]
Let $\widetilde\phi$, $\widetilde S_T$ and $\widetilde S_C$ be the second model, $\widetilde q=-\widetilde\phi'$ and $\widetilde A=\widetilde\phi(\widetilde S_T)$. The two models have the same $G(\cdot,z)$ and $p_1(\cdot,z)$ for almost every $z$, hence for every $z$ in the support of $Z$, because these functions are continuous in $z$ in both models (Assumption~\ref{ass:model} and Lemma~\ref{lem:factor}).

\emph{Step 1: a ratio that depends on $t$ only.} Lemma~\ref{lem:factor}, applied to each model, gives $p_1q(G)=A'$ and $p_1\widetilde q(G)=\widetilde A'$. Dividing the second identity by the first, which is legitimate because all terms are positive,
\begin{equation}\label{eq:R}
 R(G(t,z))=k(t)\quad\text{for all }t>0,\ z\in\cZ,\qquad R(u):=\frac{\widetilde q(u)}{q(u)},\qquad k(t):=\frac{\widetilde A'(t)}{A'(t)} .
\end{equation}

\emph{Step 2: $R$ is constant on the range of each $G(t,\cdot)$.} Fix $t>0$. By Assumption~\ref{ass:variation}, $z\mapsto G(t,z)=\phi^{-1}\{A(t)+\phi(S_C(t\mid z))\}$ is continuous and strictly monotone on the compact interval $\cZ$, so its range is a nondegenerate interval $I_t=[\ell(t),\bar\ell(t)]\subset(0,1)$. By \eqref{eq:R}, $R=k(t)$ on $I_t$. Since $G$ is jointly continuous by Assumption~\ref{ass:model} and $\cZ$ is compact, $\ell(t)=\min_zG(t,z)$ and $\bar\ell(t)=\max_zG(t,z)$ are continuous in $t$.

\emph{Step 3: $k$ is constant.} Fix $t_0>0$ and $v\in(\ell(t_0),\bar\ell(t_0))$. By continuity of the endpoints, $v\in I_t$ for all $t$ in a neighbourhood of $t_0$, so $k(t)=R(v)=k(t_0)$ there by Step~2. Thus $k$ is locally constant on the connected set $(0,\infty)$, hence equal to a constant $a$, and $a>0$ because $q$ and $\widetilde q$ are positive.

\emph{Step 4: conclusion.} Fix $z_0\in\cZ$. The function $t\mapsto G(t,z_0)$ is continuous and strictly decreasing, equals one at zero and tends to zero, so every $u\in(0,1)$ equals $G(t,z_0)$ for some $t>0$, and then $u\in I_t$. By Steps~2 and 3, $\widetilde q(u)=a\,q(u)$ for every $u\in(0,1)$. Integrating from $u$ to one gives $\widetilde\phi=a\phi$. Next, $\widetilde A'=k A'=aA'$ and $\widetilde A(0)=A(0)=0$, so $\widetilde A=aA$ and
\[
 \phi(\widetilde S_T)=\widetilde\phi(\widetilde S_T)/a=\widetilde A/a=A=\phi(S_T),
\]
which gives $\widetilde S_T=S_T$ because $\phi$ is strictly decreasing. Finally, the first identity in \eqref{eq:factor} gives $\widetilde B=\widetilde\phi(G)-\widetilde A=a\{\phi(G)-A\}=aB$, and $\widetilde S_C(\cdot\mid z)=S_C(\cdot\mid z)$ in the same way.
\end{proof}

\begin{proof}[Proof of Theorem~\ref{thm:categorical}]
\emph{Step 0: reductions.} Since $q$ is nonincreasing, it is bounded on $[g,1)$ by $q(g)$, so every $A_k(t;q)$ is finite, and it has at most countably many discontinuities. Its right-continuous version $u\mapsto q(u+)$ differs from $q$ only on a countable set $D$, and because each $G_k$ is strictly monotone, $\{s:G_k(s)\in D\}$ is countable, so the $A_k(t;q)$ do not change. We may therefore assume that $q$ is right-continuous and prove $q=aq_0$ everywhere on $[g,1)$; for the original $q$ this gives equality almost everywhere. Label $0$ and $1$ the two groups of Assumption~\ref{ass:categorical}. The function $G_1-G_0$ is continuous and does not vanish on $(0,\tau]$, so it has a constant sign there; we take $G_1<G_0$.

\emph{Step 1: from integrals to a pointwise identity.} Each $A_k(\cdot;q)$ is the integral of the function $s\mapsto q(G_k(s))p_{1k}(s)$, which is integrable on $[0,\tau]$ because $q\le q(g)$ and $p_{1k}$ is a subdensity. By the Lebesgue differentiation theorem, $A_1(\cdot;q)=A_0(\cdot;q)$ implies
\begin{equation}\label{eq:pointwise}
 q(G_1(t))\,p_{11}(t)=q(G_0(t))\,p_{10}(t)
\end{equation}
for almost every $t\in(0,\tau]$. Both sides are left-continuous in $t$: if $s\uparrow t$ then $G_k(s)\downarrow G_k(t)$, because $G_k$ is continuous and strictly decreasing, so $q(G_k(s))\to q(G_k(t))$ by right-continuity of $q$; and $p_{1k}$ is continuous. Two left-continuous functions that agree almost everywhere agree everywhere, since each point can be approached from the left by points where they agree. So \eqref{eq:pointwise} holds for every $t\in(0,\tau]$. Lemma~\ref{lem:factor} gives the same identity for $q_0$, $q_0(G_1)p_{11}=A'=q_0(G_0)p_{10}$, with positive sides. Dividing, and writing $R=q/q_0$,
\begin{equation}\label{eq:RR}
 R(G_1(t))=R(G_0(t)),\qquad t\in(0,\tau] .
\end{equation}

\emph{Step 2: a map that moves points down.} Since $G_k$ is continuous and strictly decreasing with $G_k(0)=1$, it maps $(0,\tau]$ onto $[G_k(\tau),1)$. Hence $\Psi=G_1\circ G_0^{-1}$ is a continuous increasing bijection from $[G_0(\tau),1)$ onto $[G_1(\tau),1)$, with $\Psi(x)<x$ because $G_1<G_0$. With $x=G_0(t)$, \eqref{eq:RR} reads
\begin{equation}\label{eq:RPsi}
 R(\Psi(x))=R(x),\qquad x\in[G_0(\tau),1) .
\end{equation}

\emph{Step 3: iterating towards one.} Fix $x\in[G_0(\tau),1)$ and let $x_0=x$, $x_{n+1}=\Psi^{-1}(x_n)$. This is well defined, because $\Psi^{-1}$ maps $[G_1(\tau),1)\supset[G_0(\tau),1)$ into $[G_0(\tau),1)$. The sequence is increasing, since $\Psi^{-1}(y)>y$, and bounded by one, so it has a limit $L\le1$. If $L<1$, continuity of $\Psi$ would give $\Psi(L)=\lim_n\Psi(x_{n+1})=\lim_nx_n=L$, which contradicts $\Psi(L)<L$. Hence $x_n\uparrow1$. By \eqref{eq:RPsi}, $R(x_n)=R(x_{n+1})$, so $R(x_n)=R(x)$ for all $n$. Since $q$ and $q_0$ are nonincreasing, they have limits $q(1-)\ge0$ and $q_0(1-)>0$ at one, the latter by Assumption~\ref{ass:categorical}. Therefore
\[
 R(x)=\lim_{n\to\infty}R(x_n)=\frac{q(1-)}{q_0(1-)}=:a\ \ge0 .
\]

\emph{Step 4: all of $[g,1)$.} By Step~3, $R=a$ on $[G_0(\tau),1)$. Every $y\in[G_1(\tau),G_0(\tau))$ equals $\Psi(x')$ for some $x'\in[G_0(\tau),1)$, so $R(y)=R(x')=a$ by \eqref{eq:RPsi}. For any other group $m$, Step~1 applied to the pair $(m,0)$ gives $R(G_m(t))=R(G_0(t))=a$ for $t\in(0,\tau]$, so $R=a$ on $[G_m(\tau),1)$. As $g=\min_kG_k(\tau)$, $R=a$ on $[g,1)$, that is $q=aq_0$ there.

\emph{Step 5: identification.} Let $(\widetilde\phi,\widetilde S_T,\widetilde S_C)$ be another model that satisfies Assumption~\ref{ass:model} and induces the same law of the observables, with $\widetilde q=-\widetilde\phi'$ and $\widetilde A=\widetilde\phi(\widetilde S_T)$. By Lemma~\ref{lem:factor} for that model, $\widetilde q(G_k)p_{1k}=\widetilde A'$ for every $k$, so $A_k(t;\widetilde q)=\widetilde A(t)$ is the same for all $k$. Steps~0 to 4 applied to the restriction of $\widetilde q$ to $[g,1)$, which is continuous, give $\widetilde q=aq_0$ on $[g,1)$, and $a>0$ because $\widetilde q>0$. Integrating, $\widetilde\phi=a\phi$ on $[g,1]$. By \eqref{eq:Aint}, $\widetilde A(t)=A_k(t;\widetilde q)=aA_k(t;q_0)=aA(t)$ for $t\le\tau$. Since $S_T(t)\ge G_k(t)\ge g$ for $t\le\tau$,
\[
 \widetilde\phi(\widetilde S_T(t))=\widetilde A(t)=aA(t)=a\phi(S_T(t))=\widetilde\phi(S_T(t)),
\]
and $\widetilde S_T(t)=S_T(t)$ because $\widetilde\phi$ is strictly decreasing. In the same way, the first identity in \eqref{eq:factor} gives $\widetilde\phi(\widetilde S_C(t\mid k))=\widetilde\phi(G_k(t))-\widetilde A(t)=a\phi(S_C(t\mid k))=\widetilde\phi(S_C(t\mid k))$, using $S_C(t\mid k)\ge G_k(t)\ge g$. For an infinite horizon, apply the result on every finite horizon $\tau'$: the constants obtained are all equal to $q(1-)/q_0(1-)$, and the intervals $[\min_kG_k(\tau'),1)$ increase to $(0,1)$ as $\tau'\to\infty$.
\end{proof}

Steps~1 to 4 use $q$ only through three properties: right-continuity, the equality \eqref{eq:RR} for every pair of groups, and the existence of a limit of $R$ at one. This yields a pointwise version, which is the form needed for the likelihood theory of Section~\ref{sec:theory}.
\begin{corollary}[Pointwise form]\label{cor:ae}
Let Assumptions~\ref{ass:model} and \ref{ass:categorical} hold and let $R:[g,1)\to\mathbb R$ be right-continuous with a finite limit at one. If, for almost every $t\in(0,\tau]$, $R(G_k(t))$ takes the same value for all $k$, then $R$ is constant on $[g,1)$.
\end{corollary}
\begin{proof}[Proof of Corollary~\ref{cor:ae}]
Label the two separated groups $0$ and $1$ with $G_1<G_0$ on $(0,\tau]$. For each $m$, $t\mapsto R(G_m(t))$ is left-continuous by the argument of Step~1 of the proof of Theorem~\ref{thm:categorical}, so the almost everywhere equality $R(G_m(t))=R(G_0(t))$ holds for every $t\in(0,\tau]$. This is \eqref{eq:RR} for every pair of groups. Steps~2 to 4 of that proof use nothing else besides the limit of $R$ at one, which exists by assumption; they give that $R$ is constant on $[g,1)$.
\end{proof}

\subsection*{The counterexample}
\begin{proof}[Proof of Proposition~\ref{prop:counter}]
\emph{The Gumbel model.} Let $\phi_0(u)=(-\log u)^2$, the Gumbel generator with parameter two, $S_{T,0}(t)=e^{-2t/\sqrt5}$ and $S_{C,0}(t\mid z)=e^{-4^zt/\sqrt5}$ for $z\in\{0,1\}$. Then $A_0(t)=4t^2/5$, $B_0(t,0)=t^2/5$, $B_0(t,1)=16t^2/5$ and $q_0(u)=2(-\log u)/u$. The sums $A_0+B_0$ are $t^2$ and $4t^2$, so $G_z=\phi_0^{-1}(A_0+B_0)$, and Lemma~\ref{lem:factor} gives $p_1=A_0'/q_0(G)$:
\begin{equation}\label{eq:counterobs}
 G_0(t)=e^{-t},\quad G_1(t)=e^{-2t},\quad p_1(t,0)=\frac{8t/5}{2te^{t}}=\tfrac45e^{-t},\quad p_1(t,1)=\frac{8t/5}{4te^{2t}}=\tfrac25e^{-2t}.
\end{equation}
Note that $q_0(1-)=0$, so the slope condition fails.

\emph{A log-periodic perturbation.} Put $\omega=2\pi/\log2$, fix $0<\varepsilon<(1+\omega)^{-1}$, and for $v>0$ let $\varrho(v)=1+\varepsilon\sin(\omega\log v)$, so that $\varrho(2v)=\varrho(v)$ and $1-\varepsilon\le\varrho\le1+\varepsilon$. Let
\[
 F(v)=\int_0^v2s\varrho(s)\dd s=v^2\Bigl[1+\varepsilon\frac{4\sin(\omega\log v)-2\omega\cos(\omega\log v)}{4+\omega^2}\Bigr],
\]
where the closed form follows from the substitution $s=e^x$ and $\int e^{2x}\sin(\omega x)\dd x=e^{2x}\{2\sin(\omega x)-\omega\cos(\omega x)\}/(4+\omega^2)$. $F$ is strictly increasing with $F(0)=0$ and $F(\infty)=\infty$, and the substitution $s=2s'$ together with $\varrho(2s')=\varrho(s')$ gives $F(2v)=4F(v)$, hence $F(4v)=16F(v)$.

\emph{The alternative generator.} Define $\widetilde\phi(u)=F(-\log u)$. Then $\widetilde\phi(1)=0$, $\widetilde\phi(0+)=\infty$, $\widetilde\phi$ is $C^1$ and strictly decreasing, and $\widetilde q(u)=-\widetilde\phi'(u)=2(-\log u)\varrho(-\log u)/u$. It is convex if $\widetilde q$ is nonincreasing in $u$, that is, since $v=-\log u$ decreases in $u$, if $v\mapsto\widetilde q(e^{-v})=2ve^v\varrho(v)$ is nondecreasing. Using $v\varrho'(v)=\varepsilon\omega\cos(\omega\log v)$,
\[
 \frac{\mathrm d}{\mathrm dv}\bigl\{2ve^v\varrho(v)\bigr\}=2e^v\bigl\{(v+1)\varrho(v)+\varepsilon\omega\cos(\omega\log v)\bigr\}\ \ge\ 2e^v(1-\varepsilon-\varepsilon\omega)\ >\ 0 .
\]
The ratio $\widetilde q(u)/q_0(u)=\varrho(-\log u)$ is not constant, so $\widetilde\phi$ is not proportional to $\phi_0$.

\emph{The alternative margins.} Let $\widetilde S_T(t)=\exp\{-F^{-1}(\tfrac45F(t))\}$, $\widetilde\Lambda(t)=F^{-1}(\tfrac15F(t))$ and $\widetilde S_C(t\mid z)=\exp\{-4^z\widetilde\Lambda(t)\}$. They are continuous, equal to one at zero, tend to zero, and are $C^1$ on $(0,\infty)$ with negative derivatives, because $F'(v)=2v\varrho(v)>0$ for $v>0$. The censoring margin is proportional hazards in $z$ with coefficient $\log4$. By construction and $F(4v)=16F(v)$,
\[
 \widetilde A(t)=\widetilde\phi(\widetilde S_T(t))=\tfrac45F(t),\qquad\widetilde\phi(\widetilde S_C(t\mid0))=\tfrac15F(t),\qquad\widetilde\phi(\widetilde S_C(t\mid1))=F(4\widetilde\Lambda(t))=\tfrac{16}5F(t).
\]

\emph{Same observables.} The sums are $F(t)$ and $4F(t)=F(2t)$, and $\widetilde\phi^{-1}(F(v))=e^{-v}$, so the overall survivals are $e^{-t}$ and $e^{-2t}$, as in \eqref{eq:counterobs}. By Lemma~\ref{lem:factor}, with $\widetilde A'(t)=\tfrac85t\varrho(t)$ and $\varrho(2t)=\varrho(t)$,
\[
 \frac{\widetilde A'(t)}{\widetilde q(e^{-t})}=\frac{\tfrac85t\varrho(t)}{2t\varrho(t)e^{t}}=\tfrac45e^{-t},\qquad
 \frac{\widetilde A'(t)}{\widetilde q(e^{-2t})}=\frac{\tfrac85t\varrho(t)}{4t\varrho(2t)e^{2t}}=\tfrac25e^{-2t},
\]
so the cause-one subdensities agree with \eqref{eq:counterobs}. The cause-two subdensities agree because $p_2=-\partial_tG-p_1$.
\end{proof}

\subsection*{Identification without the slope condition}
The slope condition of Theorem~\ref{thm:categorical} is sufficient, not necessary. The next result replaces it by a condition on three groups.
\begin{proposition}[Incommensurable scales]\label{prop:multiscale}
Let a model satisfy Assumption~\ref{ass:model} with a categorical covariate, and let $\tau<\infty$. Suppose that three groups, labelled $1,2,3$, have overall survival functions
\[
 G_j(t)=\exp\{-c_jh(t)\},\qquad0\le t\le\tau,\quad j=1,2,3,
\]
where $h$ is continuous and strictly increasing with $h(0)=0$, and $c_1<c_2$, $c_1<c_3$. If $\log(c_2/c_1)/\log(c_3/c_1)$ is irrational, then every model that satisfies Assumption~\ref{ass:model} and induces the same law of $(Y,\Delta,Z)$ has $\widetilde\phi=a\phi$ on $[g,1]$ for some $a>0$, with $g=\min_kG_k(\tau)$, and the same margins on $[0,\tau]$. No condition on $q(1-)$ is needed.
\end{proposition}
\begin{proof}
Let $\widetilde q=-\widetilde\phi'$ and $R=\widetilde q/q$, which is continuous and positive on $(0,1)$. By Lemma~\ref{lem:factor} for the two models, $R(G_k(t))=\widetilde A'(t)/A'(t)$ for every group $k$ and every $t\in(0,\tau]$, so
\begin{equation}\label{eq:RRmulti}
 R(G_k(t))=R(G_1(t)),\qquad t\in(0,\tau],\ \text{for every group }k .
\end{equation}
\emph{Step 1: two periods.} Put $L=\log h(\tau)$, $a_2=\log(c_2/c_1)>0$, $a_3=\log(c_3/c_1)>0$ and
\[
 F(x)=R\bigl(\exp\{-c_1e^x\}\bigr),\qquad x\le L+\max(a_2,a_3),
\]
which is well defined and continuous because $\exp\{-c_1e^x\}\ge\min\{G_2(\tau),G_3(\tau)\}\ge g$ on that range. As $t$ runs over $(0,\tau]$, $x=\log h(t)$ runs over $(-\infty,L]$, and $G_1(t)=\exp\{-c_1e^x\}$, $G_j(t)=\exp\{-c_1e^{x+a_j}\}$. So \eqref{eq:RRmulti} for $k=2,3$ reads
\[
 F(x+a_2)=F(x),\qquad F(x+a_3)=F(x),\qquad x\le L .
\]
\emph{Step 2: $F$ is constant on $(-\infty,L]$.} For $x\in\mathbb R$ let $\overline F(x)=F(x-na_2)$, where $n\ge0$ is an integer with $x-na_2\le L$. By the first equality the value does not depend on the choice of $n$, so $\overline F$ is a continuous function on $\mathbb R$ with period $a_2$ that equals $F$ on $(-\infty,L]$. It also has period $a_3$: given $x$, take $n$ with $x-na_2\le L-a_3$, so that $x-na_2$ and $x-na_2+a_3$ are both at most $L$; then $\overline F(x+a_3)=\overline F(x-na_2+a_3)=F(x-na_2+a_3)=F(x-na_2)=\overline F(x)$, by the period $a_2$, the equality of $\overline F$ and $F$ on $(-\infty,L]$, and the second equality at the point $x-na_2$. Hence $\overline F(x+ma_2+m'a_3)=\overline F(x)$ for all integers $m,m'$. Since $a_2/a_3$ is irrational, the numbers $ma_2+m'a_3$ are dense in $\mathbb R$, and a continuous function that is invariant under a dense set of translations is constant.

\emph{Step 3: conclusion.} By Step~2, $R$ equals a constant $a>0$ on $\{\exp(-c_1e^x):x\le L\}=[G_1(\tau),1)$, and by \eqref{eq:RRmulti} it equals $a$ on $[G_k(\tau),1)$ for every $k$, that is on $[g,1)$. So $\widetilde q=aq$ on $[g,1)$ and, integrating, $\widetilde\phi=a\phi$ on $[g,1]$. The margins are then equal on $[0,\tau]$ by the argument of Step~5 of the proof of Theorem~\ref{thm:categorical}, which uses only this proportionality.
\end{proof}
\emph{Example: the Gumbel copula with Weibull margins.} In the main design of Section~\ref{sec:simulation}, $S_T(t)=\exp(-t^{3/2})$, $S_C(t\mid k)=\exp(-\rho_kt^{3/2})$ and, for Kendall's tau $0.5$, the Gumbel generator is $\phi(u)=(-\log u)^2$. Then $\phi(G_k)=(1+\rho_k^2)t^3$, so $G_k(t)=\exp\{-c_kt^{3/2}\}$ with $c_k=(1+\rho_k^2)^{1/2}$. For $\rho\in\{0.3,0.7,1.4\}$, $(c_2/c_1)^2=149/109$ and $(c_3/c_1)^2=296/109$. If the ratio of their logarithms were a rational $m/n$, then $149^n\,109^m=296^m\,109^n$ with positive integers $m,n$, which is impossible because the prime $149$ divides the left side only. So this design is identified, although $q(1-)=0$. With two groups there is one period only, and the counterexample above is a nonconstant $F$ with that period. The proposition says nothing about estimation: the Gumbel link is unbounded at one and stays outside Assumption~\ref{ass:sieve}.

\subsection*{Observable restrictions}
The model restricts the law of the observed data: not every law of $(Y,\Delta,Z)$ can be generated by it. Proposition~\ref{prop:compat} shows that, apart from conditions on the shape of $q$, restriction \eqref{eq:Aint} is the only one: a law is compatible with the model if and only if, for some generator, the $q$-weighted Nelson--Aalen curves of the event of interest coincide across the values of $z$. Proposition~\ref{prop:hazard} derives from it a restriction on the direction of the differences in the cause-specific hazard of $T$ across covariate values, which can be checked without estimating the generator and is used in Section~\ref{sec:application}.
\begin{proposition}[Compatibility]\label{prop:compat}
Consider a law of $(Y,\Delta,Z)$ such that, for every $z$, $G(\cdot,z)$ is continuous and strictly decreasing with $G(0,z)=1$ and $G(t,z)\to0$ as $t\to\infty$, and the subdensities $p_1(\cdot,z)$, $p_2(\cdot,z)$ are continuous and positive; when $Z$ is continuous, $G$, $p_1$ and $p_2$ are also jointly continuous in $(t,z)$. This law is generated by a model that satisfies Assumption~\ref{ass:model} if and only if there is a continuous function $q$ on $(0,1)$ such that
\begin{enumerate}[label=(\roman*),nosep]
\item $q>0$, $q$ is nonincreasing, $\int_u^1q<\infty$ for $u>0$ and $\int_0^1q=\infty$;
\item $p_1(t,z)\,q(G(t,z))=a(t)$ does not depend on $z$, and $a>0$;
\item $\int_0^ta(s)\dd s\to\infty$ and $\int_0^tp_2(s,z)\,q(G(s,z))\dd s\to\infty$ as $t\to\infty$, for every $z$.
\end{enumerate}
\end{proposition}
\begin{proof}
\emph{Necessity.} Take $q=-\phi'$: (i) holds by Assumption~\ref{ass:model}, (ii) is Lemma~\ref{lem:factor}, and the integrals in (iii) are $A(t)=\phi(S_T(t))$ and $B(t,z)=\phi(S_C(t\mid z))$, which tend to infinity because the margins tend to zero.

\emph{Sufficiency.} Set $\phi(u)=\int_u^1q$, $A(t)=\int_0^ta$ and $B(t,z)=\int_0^tp_2(s,z)q(G(s,z))\dd s$. By (i), $\phi$ is a strict generator that satisfies Assumption~\ref{ass:model}. Since $-\partial_tG=p_1+p_2$, $\partial_t\phi(G(t,z))=q(G)(p_1+p_2)=A'(t)+\partial_tB(t,z)$. Integrating from $0$ and using $G(0,z)=1$, $\phi(1)=0$ and $A(0)=B(0,z)=0$ gives $\phi(G)=A+B$. Define $S_T=\phi^{-1}(A)$ and $S_C(\cdot\mid z)=\phi^{-1}(B(\cdot,z))$. They equal one at zero, tend to zero by (iii), and have derivatives $-a/q(S_T)<0$ and $-p_2q(G)/q(S_C)<0$. Model \eqref{eq:model} with these margins gives $H(t,t\mid z)=\phi^{-1}(A+B)=G(t,z)$, and by Lemma~\ref{lem:factor} its cause-one subdensity is $A'/q(G)=p_1$; its cause-two subdensity is then $-\partial_tG-p_1=p_2$.
\end{proof}

\begin{proposition}[Ordering of the cause-specific hazard]\label{prop:hazard}
If $r(u)=uq(u)$ is nonincreasing, then for every $t$ the cause-specific hazard $\lambda_1(t\mid z)=p_1(t,z)/G(t,z)$ is a nondecreasing function of $G(t,z)$: a covariate value that lowers overall survival cannot raise the cause-specific hazard of $T$.
\end{proposition}
\begin{proof}
By Lemma~\ref{lem:factor}, $\lambda_1(t\mid z)=A'(t)/\{G(t,z)q(G(t,z))\}=A'(t)/r(G(t,z))$. For fixed $t$ the numerator is positive and free of $z$, and $1/r$ is nondecreasing.
\end{proof}
The condition holds for Clayton, Gumbel and Frank with positive dependence, for which $r(u)$ is proportional to $u^{-\theta}$, $(-\log u)^{\theta-1}$ and $\theta u/(e^{\theta u}-1)$. Under independence $r$ is constant and $\lambda_1(t\mid z)$ does not depend on $z$ at all, which is Corollary~\ref{cor:logrank}. Where $\phi$ is twice differentiable, $1-ur'(u)/r(u)=-u\phi''(u)/\phi'(u)$ is the cross-ratio function of \citet{oakes1989}, so $r$ is nonincreasing exactly when the cross-ratio is at least one everywhere.

\section{Proofs and further results for Sections~\ref{sec:estimation} and \ref{sec:theory}}
\label{app:theory}
\begin{proof}[Proof of Proposition~\ref{prop:cox}]
By Lemma~\ref{lem:factor}, $\lambda_1(t\mid z)=p_1(t,z)/G(t,z)=A'(t)/\{G\,q(G)\}=a(t)\exp\{\psi(G(t,z))\}$. Administrative censoring that is independent of $(T,C)$ given $Z$ does not change cause-specific hazards, so the same holds for the observed data.

(i) $q$ is nonincreasing in $u$ if and only if $s\mapsto-\log q(e^s)$ is nondecreasing, and $-\log q(e^s)=\psi(e^s)+s$ by the definition of $\psi$.

(ii) $\psi$ is constant if and only if $uq(u)$ is constant, that is $\phi=-c\log u$, the generator of the independence copula. The three formulas follow from $q(u)=u^{-\theta-1}$, $q(u)=\theta/(e^{\theta u}-1)$ and $q(u)=\theta(-\log u)^{\theta-1}/u$, the derivatives of minus the Clayton, Frank and Gumbel generators $(u^{-\theta}-1)/\theta$, $-\log\{(e^{-\theta u}-1)/(e^{-\theta}-1)\}$ and $(-\log u)^\theta$.

(iii) Replacing $q$ by $cq$ replaces $\psi$ by $\psi-\log c$ and $A$ by $cA$, and leaves $\lambda_1$ unchanged.
\end{proof}

\emph{Converse.} Proposition~\ref{prop:cox} goes from the latent model to the hazard. In the other direction, hazards of the form \eqref{eq:cox} with a link that satisfies (i) give back a model that satisfies Assumption~\ref{ass:model} only if the reconstructed generator and margins are proper, which are the integrability and divergence conditions (i) and (iii) of Proposition~\ref{prop:compat} in Appendix~\ref{app:ident}.

\emph{Cross-ratio.} Where $\phi$ is twice differentiable, the cross-ratio of \citet{oakes1989} is $-u\phi''(u)/\phi'(u)$, and it equals one plus the slope of $\psi$ in $\log u$. Indeed $\phi'=-q$ and $\phi''=-q'$ give $-u\phi''(u)/\phi'(u)=-uq'(u)/q(u)$. With $r=uq=e^{-\psi}$, $ur'/r=1+uq'/q$ and $ur'/r=-u\psi'$, hence $-uq'/q=1+u\psi'(u)$, and $\mathrm d\psi(e^s)/\mathrm ds=u\psi'(u)$ at $u=e^s$.

\subsection*{Implementation details}
\emph{Existence of a maximiser.} For $\theta<0$ the Clayton generator is not strict and falls outside Assumption~\ref{ass:model}; this is immaterial here, because the likelihood uses the link of Clayton form on $[\widehat u,1]$ and its constant extension below $\widehat u$, and the extended generator is strict. As in any Cox regression, a finite maximiser of \eqref{eq:ppl} can fail to exist in small samples, when the partial likelihood is monotone along some direction, such as an ever steeper Clayton link. Under the assumptions of Section~\ref{sec:theory} a maximiser exists with probability tending to one (proof of Theorem~\ref{thm:normal}). Our default implementation does not test for this case: in such a sample the iterations stop at a large finite slope, and the stopping rule does not certify that a maximiser exists. An upper bound on the slopes, which is available as an option and is part of the estimator of Section~\ref{sec:theory}, makes the feasible set compact, so that a maximiser always exists.

\emph{Number of knots.} The candidate numbers of knots are $J=2,\dots,6$. When ties in the quantiles of the regressor merge knots, two candidates can give the same set of knots; it is then counted once, with its actual number of knots in $\mathrm{HQ}(J)$. Given the averaged link $\widehat\psi$ of \eqref{eq:avg}, the Breslow estimator and $\hS_T$ are computed from \eqref{eq:breslow}; the survival functions of the single fits are not averaged. Selecting the single $J$ with the smallest AIC gives a less precise estimator when the copula is Clayton or independence, because the selection switches to a richer model in about 30\% of the samples whatever the sample size (Appendix~\ref{app:sim}). A roughness penalty on the second differences of the slopes, with a smoothing parameter chosen by AIC, gives similar results, somewhat worse under independence and the Clayton copula and somewhat better under the Frank copula in large samples (Appendix~\ref{app:sim}); we do not use it, because averaging over the number of knots is simpler and needs no further tuning constant.

\emph{Numerical integration and the censoring margins.} In the implementation the integral in \eqref{eq:breslow} is computed by the trapezoidal rule on a fine grid in $\log u$ and the inverse by linear interpolation; the theory refers to the exact quantities. For the censoring margins we use \eqref{eq:censor-est} and not a plug-in of the first identity of Lemma~\ref{lem:factor}. The plug-in $\widehat\phi^{-1}\{\widehat\phi(\hG_k(t))-\hA(t)\}$ of the first identity does not necessarily define a survival function in finite samples: before the first exit from cell $k$ it is $\widehat\phi^{-1}\{-\hA(t)\}$, which is not defined once an event has occurred in another cell.

\emph{The estimator of the theorem and the default one.} The estimator of Theorem~\ref{thm:consistency} is implemented: the user fixes the lowest knot $g_*$ and the bound $\Theta$, the knots are equally spaced in $\log u$ on $[\log g_*,0]$ and fixed in advance, and their number grows with $n$ so that the largest gap tends to zero. The default estimator of Section~\ref{sec:estimation} differs from it in three ways. It does not impose the upper bound $\Theta$ on the slopes. Its knots are at sample quantiles of the regressor, with first knot the data-dependent $\log\widehat u$, instead of a grid on $[\log g_*,0]$ fixed in advance. And it averages over at most six knots, with data-dependent weights, so Theorem~\ref{thm:consistency} does not cover it: when $\psi_0$ is not in the sieve with six knots, the natural limit is the maximiser of the population criterion $M$ of Appendix~\ref{app:theory} over that sieve, which we do not study. Appendix~\ref{app:sim} compares the two by simulation.

\subsection*{Population criterion}
Recall that $p_k=\Prb(Z=k)$, $y_k(t)=\Prb(X\ge t\mid Z=k)$ and $\lambda_{1k}(t)=a(t)e^{\psi_0(G_k(t))}$. For a bounded $\psi$ on $[g,1]$ let
\[
 S^{(0)}(t;\psi)=\sum_kp_ky_k(t)\exp\{\psi(G_k(t))\},\qquad\pi_k(t;\psi)=\frac{p_ky_k(t)\exp\{\psi(G_k(t))\}}{S^{(0)}(t;\psi)} .
\]
$\pi_k(t;\psi)$ is the probability that an event of interest at time $t$ comes from cell $k$ when the link is $\psi$, and $a(t)S^{(0)}(t;\psi_0)=\sum_kp_ky_k(t)\lambda_{1k}(t)$ is the limiting rate of events of interest. Since $n^{-1}N_{1k}$ and $n^{-1}R_k$ converge to the integrals of $p_ky_k\lambda_{1k}$ and to $p_ky_k$, the limit of $n^{-1}\ell_n(\psi)$, up to a term free of $\psi$, is
\begin{equation}\label{eq:M}
 M(\psi)=\int_0^\tau a(t)\,S^{(0)}(t;\psi_0)\sum_{k=1}^K\pi_k(t;\psi_0)\log\pi_k(t;\psi)\dd t ;
\end{equation}
indeed, $\log\pi_k(t;\psi)=\log\{p_ky_k(t)\}+\psi(G_k(t))-\log S^{(0)}(t;\psi)$, and the first term does not involve $\psi$. The precise statement is Step~1 of the proof of Theorem~\ref{thm:consistency}.
\begin{lemma}[Uniqueness of the maximiser]\label{lem:unique}
For every continuous $\psi$ on $[g,1]$,
\[
 M(\psi_0)-M(\psi)=\int_0^\tau a(t)\,S^{(0)}(t;\psi_0)\,\mathrm{KL}\bigl\{\pi(t;\psi_0)\,\big\|\,\pi(t;\psi)\bigr\}\dd t\ \ge0,
\]
where $\mathrm{KL}(\pi\|\pi')=\sum_k\pi_k\log(\pi_k/\pi_k')$, with equality if and only if $\psi-\psi_0$ is constant on $[g,1]$.
\end{lemma}
The lemma is where identification enters: equality forces $\psi(G_k(t))-\psi_0(G_k(t))$ to be the same for all cells at almost every $t$, and Corollary~\ref{cor:ae} then makes the difference constant.
\begin{proof}[Proof of Lemma~\ref{lem:unique}]
The identity is \eqref{eq:M} written for $\psi_0$ and $\psi$ and subtracted. The Kullback--Leibler divergence between two probability vectors is nonnegative, and zero only if they coincide. The weight $a(t)S^{(0)}(t;\psi_0)$ is positive on $(0,\tau]$, because $a>0$ and $y_k(t)\ge y_k(\tau)>0$. Hence equality holds if and only if $\pi(t;\psi)=\pi(t;\psi_0)$ for almost every $t\le\tau$. Taking logarithms in the definition of $\pi_k$, this means that
\[
 \psi(G_k(t))-\psi_0(G_k(t))=\log\frac{S^{(0)}(t;\psi)}{S^{(0)}(t;\psi_0)}\quad\text{does not depend on }k
\]
for almost every $t$. The function $\psi_0=-\log(uq_0)$ is continuous on $[g,1]$, including at one because $q_0(1-)>0$. So $R=\exp(\psi_0-\psi)$ is continuous on $[g,1]$, and $R(G_k(t))$ does not depend on $k$ for almost every $t$; Corollary~\ref{cor:ae} shows that $R$ is constant. The converse is immediate, because adding a constant to $\psi$ does not change $\pi(t;\psi)$.
\end{proof}

\subsection*{Consistency}
The standing assumptions stated at the beginning of Section~\ref{sec:theory} remain in force for all the asymptotic results of this appendix; in the stratified statements they are imposed given each stratum.

In the proofs below, $\bar N_{1k}=N_{1k}/n$, $\bar N_1=N_1/n$, and for a function $\psi$
\[
 S_n^{(0)}(s;\psi)=\frac1n\sum_{l=1}^KR_l(s)\exp\{\psi(\hG_l(s-))\},
\]
the empirical counterpart of $S^{(0)}(s;\psi)$. Further, $D_n=\max_k\sup_{s\le\tau}|\hG_k(s-)-G_k(s)|$, which tends to zero almost surely because the product-limit estimator is uniformly consistent on $[0,\tau]$ and $G_k$ is continuous, and $\|\cdot\|_g$ is the supremum norm on $[g,1]$.
\begin{proof}[Proof of Theorem~\ref{thm:consistency}]
The proof has four steps: uniform convergence of the criterion over $\Psi_\Theta$ (Step~1), a well-separated maximum of the limit (Step~2), the approximation of $\psi_0$ by the sieve (Step~3), and the passage from $\widehat\psi_n$ to $\hA$ and $\hS_T$ (Step~4).

\emph{Preliminaries.} With the scale $\psi_0(1)=0$, that is $q_0(1-)=1$, we have $\psi_0\in\Psi_\Theta$ by Assumption~\ref{ass:sieve}(a). Write $\bar\Theta=\max(1,\Theta)$. Every $\psi\in\Psi_\Theta$ satisfies, for $u,v\in[g_*,1]$,
\begin{equation}\label{eq:lip}
 |\psi(u)-\psi(v)|\le\bar\Theta\,|\log u-\log v|\le\frac{\bar\Theta}{g_*}|u-v|,\qquad|\psi(u)|\le c_\Theta:=\bar\Theta\log(1/g_*),
\end{equation}
the second bound because $\psi(1)=0$. Thus $\Psi_\Theta$ is uniformly bounded and equicontinuous. It is also closed for the supremum norm, because the bounds $-(\log v-\log u)\le\psi(v)-\psi(u)\le\Theta(\log v-\log u)$ for $u<v$ are preserved under uniform limits. By the Arzel\`a--Ascoli theorem, $\Psi_\Theta$ is compact. Let $E_n=\{\min_k\hG_k(\tau)\ge g_*\}$. Since $D_n\to0$ and $g_*<g$, $\Prb(E_n)\to1$, and we work on $E_n$, where every $\hG_k(s-)$, $s\le\tau$, lies in the domain $[g_*,1]$ of the links. $\Psi_\Theta$ is separable and the criteria below are continuous in $\psi$, so their suprema over $\Psi_\Theta$ are measurable, and $\widehat\psi_n$ is taken to be a measurable maximiser.

\emph{Step 1: uniform convergence.} Let $M_n(\psi)=n^{-1}\ell_n(\psi)+\bar N_1(\tau)\log n$. Since $\log\{\sum_lR_le^{\psi(\hG_l)}\}=\log n+\log S_n^{(0)}(\cdot;\psi)$,
\[
 M_n(\psi)=\sum_k\int_0^\tau\psi(\hG_k(s-))\dd\bar N_{1k}(s)-\int_0^\tau\log S_n^{(0)}(s;\psi)\dd\bar N_1(s),
\]
which differs from $n^{-1}\ell_n(\psi)$ by a term free of $\psi$. Let
\[
 M^*(\psi)=\sum_kp_k\int_0^\tau\psi(G_k)\,y_k\lambda_{1k}\dd t-\int_0^\tau\log S^{(0)}(t;\psi)\,a(t)S^{(0)}(t;\psi_0)\dd t,
\]
which equals $M(\psi)$ plus a constant. We show that $\sup_{\psi\in\Psi_\Theta}|M_n(\psi)-M^*(\psi)|\to0$ in probability, in three replacements.

(a) \emph{Estimated by true regressor.} By \eqref{eq:lip}, $|\psi(\hG_k(s-))-\psi(G_k(s))|\le\bar\Theta D_n/g_*$ for all $\psi\in\Psi_\Theta$, $k$ and $s\le\tau$. Replacing $\hG_k(s-)$ by $G_k(s)$ in $M_n$ therefore changes the first term by at most $\bar\Theta D_n/g_*$, since $\bar N_1(\tau)\le1$. It changes the second term by at most the same amount, because each term of the sum inside the logarithm is multiplied by a factor between $e^{-\bar\Theta D_n/g_*}$ and $e^{\bar\Theta D_n/g_*}$.

(b) \emph{Empirical by population risk sets.} By the Glivenko--Cantelli theorem, $\sup_{s\le\tau}|R_l(s)/n-p_ly_l(s)|\to0$ almost surely. As $e^{\psi}\le e^{c_\Theta}$, $n^{-1}\sum_lR_l(s)e^{\psi(G_l(s))}$ converges to $S^{(0)}(s;\psi)$ uniformly in $s\le\tau$ and $\psi\in\Psi_\Theta$. Since $S^{(0)}(s;\psi)\ge c_0:=e^{-c_\Theta}\sum_lp_ly_l(\tau)>0$ and the logarithm is Lipschitz on $[c_0/2,\infty)$, the logarithms converge uniformly as well.

(c) \emph{Empirical by population integrators.} It remains to show that $\int_0^\tau f\dd\bar N_{1k}\to p_k\int_0^\tau f\,y_k\lambda_{1k}\dd t$ uniformly over $f$ in $\mathcal F_k=\{\psi\circ G_k:\psi\in\Psi_\Theta\}$, and similarly for $\bar N_1$ and $\{\log S^{(0)}(\cdot;\psi):\psi\in\Psi_\Theta\}$. For one fixed bounded measurable $f$, the convergence holds almost surely by the strong law of large numbers, because $\int f\dd\bar N_{1k}$ is an average of independent copies of $f(X)\ind\{X\le\tau,\epsilon=1,Z=k\}$. The families are images of the compact set $\Psi_\Theta$ under maps that are continuous for the supremum norms, hence totally bounded. Given $\varepsilon>0$, take a finite $\varepsilon$-net $f_1,\dots,f_N$ of a family; since $\bar N_{1k}(\tau)\le1$ and the limit measure has mass at most one, every $f$ within $\varepsilon$ of $f_j$ has both integrals within $\varepsilon$ of those of $f_j$. So the supremum over the family is at most $2\varepsilon$ plus the maximum over the $N$ points of the net, which tends to zero.

Combining (a) to (c) proves the claim.

\emph{Step 2: a well-separated maximum.} $M^*$ is continuous for the supremum norm and depends on $\psi$ only through its restriction to $[g,1]$. By Lemma~\ref{lem:unique}, $\psi\in\Psi_\Theta$ maximises $M^*$ if and only if $\psi-\psi_0$ is constant on $[g,1]$; as $\psi(1)=\psi_0(1)=0$, the constant is zero. For $\varepsilon>0$ the set $\{\psi\in\Psi_\Theta:\|\psi-\psi_0\|_g\ge\varepsilon\}$ is compact, so $M^*$ attains its supremum there at some $\bar\psi$, and $\bar\psi\ne\psi_0$ on $[g,1]$. Therefore
\[
 \eta(\varepsilon):=M^*(\psi_0)-\sup\{M^*(\psi):\psi\in\Psi_\Theta,\ \|\psi-\psi_0\|_g\ge\varepsilon\}>0 .
\]

\emph{Step 3: the sieve.} Let $\pi_n\psi_0$ be the function that is piecewise linear in $\log u$ on the knots of $\Psi_n$ and interpolates $\psi_0-\psi_0(1)$ at the knots. It is piecewise linear in $\log u$; on each piece its slope is the average slope of $s\mapsto\psi_0(e^s)$ over that piece, which lies in $[-1,\Theta]$, and it vanishes at $u=1$. So $\pi_n\psi_0\in\Psi_n$. On a piece $[s_j,s_{j+1}]$, both $\psi_0(e^s)$ and its interpolant change by an amount in $[-(s-s_j),\Theta(s-s_j)]$ from their common value at $s_j$, so $\sup|\pi_n\psi_0-\psi_0|\le(1+\Theta)\max_j(s_{j+1}-s_j)\to0$ in probability. Since $\widehat\psi_n$ maximises $\ell_n$, and hence $M_n$, over $\Psi_n$,
\[
 M_n(\widehat\psi_n)\ \ge\ M_n(\pi_n\psi_0).
\]
By Step~1 (applied to both $\widehat\psi_n$ and $\pi_n\psi_0$, which lie in $\Psi_\Theta$) and the continuity of $M^*$, this gives $M^*(\widehat\psi_n)\ge M^*(\psi_0)-o_P(1)$. By Step~2,
\[
 \Prb(\|\widehat\psi_n-\psi_0\|_g\ge\varepsilon)\le\Prb\{M^*(\psi_0)-M^*(\widehat\psi_n)\ge\eta(\varepsilon)\}\to0 .
\]

\emph{Step 4: baseline and survival function.} (a) \emph{The denominator.} For $s\le\tau$, $G_l(s)\in[g,1]$, so by \eqref{eq:lip}
\begin{align*}
 |\widehat\psi_n(\hG_l(s-))-\psi_0(G_l(s))|&\le|\widehat\psi_n(\hG_l(s-))-\widehat\psi_n(G_l(s))|+|\widehat\psi_n(G_l(s))-\psi_0(G_l(s))|\\
 &\le\bar\Theta D_n/g_*+\|\widehat\psi_n-\psi_0\|_g ,
\end{align*}
which tends to zero in probability by Step~3. With Step~1(b), $\sup_{s\le\tau}|S_n^{(0)}(s;\widehat\psi_n)-S^{(0)}(s;\psi_0)|\to0$ in probability, and the limit is at least $c_0>0$.

(b) \emph{The Breslow estimator.} Let $h=1/S^{(0)}(\cdot;\psi_0)$ and $\bar\Lambda(t)=\int_0^ta\,S^{(0)}(s;\psi_0)\dd s$, so that $A=\int h\dd\bar\Lambda$. Then
\[
 \hA(t)-A(t)=\int_0^t\Bigl\{\frac1{S_n^{(0)}(s;\widehat\psi_n)}-h(s)\Bigr\}\dd\bar N_1(s)+\int_0^th(s)\dd\{\bar N_1(s)-\bar\Lambda(s)\}.
\]
The first term is at most $\sup_s|1/S_n^{(0)}(s;\widehat\psi_n)-h(s)|$, which tends to zero by (a). For the second, $h$ is bounded and of bounded variation on $[0,\tau]$: each $y_l$ is monotone, and $\psi_0\circ G_l$ is a Lipschitz function of the monotone function $\log G_l$. Integration by parts bounds the second term by $\sup_{t\le\tau}|\bar N_1(t)-\bar\Lambda(t)|\,\{\sup h+\mathrm{TV}(h)\}$, which tends to zero almost surely by the Glivenko--Cantelli theorem. So $\sup_{t\le\tau}|\hA(t)-A(t)|\to0$ in probability.

(c) \emph{The generator.} $\widehat\phi(u)=\int_{\log u}^0\exp\{-\widehat\psi_n(e^s)\}\dd s$ and $\phi_0(u)=\int_{\log u}^0\exp\{-\psi_0(e^s)\}\dd s$, the latter by the substitution $v=e^s$ in $\phi_0(u)=\int_u^1q_0(v)\dd v$ with $q_0(v)=e^{-\psi_0(v)}/v$. Hence $\sup_{u\in[g,1]}|\widehat\phi(u)-\phi_0(u)|\le\log(1/g)\,e^{c_\Theta}\,\|e^{-\widehat\psi_n+\psi_0}-1\|_g\to0$.

(d) \emph{Inversion.} On $[g_*,1]$, $-\widehat\phi'(u)=e^{-\widehat\psi_n(u)}/u\ge e^{-c_\Theta}$, so $\widehat\phi^{-1}$ is Lipschitz with constant $e^{c_\Theta}$ on $[0,\widehat\phi(g_*)]$. Moreover $\widehat\phi(g_*)\ge\widehat\phi(g)+e^{-c_\Theta}\log(g/g_*)$, where $\widehat\phi(g)\to\phi_0(g)\ge\phi_0(S_T(\tau))=A(\tau)$ because $S_T(\tau)\ge g$. With probability tending to one, therefore, $\hA(\tau)\le\widehat\phi(g_*)$, so that $\hS_T(t)=\widehat\phi^{-1}(\hA(t))$ is well defined for $t\le\tau$. Since $S_T(t)\in[g,1]$ and $A(t)=\phi_0(S_T(t))$,
\[
 |\hS_T(t)-S_T(t)|=\bigl|\widehat\phi^{-1}(\hA(t))-\widehat\phi^{-1}(\widehat\phi(S_T(t)))\bigr|\le e^{c_\Theta}\bigl\{|\hA(t)-A(t)|+|\phi_0(S_T(t))-\widehat\phi(S_T(t))|\bigr\},
\]
which tends to zero uniformly in $t\le\tau$ by (b) and (c).
\end{proof}

\emph{Strata.} The theorem extends to the stratified model of Section~\ref{sec:strata}.
\begin{corollary}[Consistency in the stratified model]\label{cor:strataconsistency}
Let $W$ have finitely many values with $\rho_w>0$. Suppose that, given $W=w$, the conditions stated at the beginning of Section~\ref{sec:theory} hold for every $w$, with a common link $\psi_0$ as in \eqref{eq:coxstrat}, and let $g=\min_{k,w}G(\tau,k,w)$. Let $\widehat\psi_n$ maximise $\ell_n(\psi)$ over $\Psi_n$, with $\ell_n$ given by \eqref{eq:plstrat}. Under Assumption~\ref{ass:sieve}, with the scale $\psi_0(1)=0$,
\[
 \sup_{u\in[g,1]}|\widehat\psi_n(u)-\psi_0(u)|\to0,\qquad
 \max_w\sup_{t\le\tau}|\hS_T(t\mid w)-S_T(t\mid w)|\to0,\qquad
 \sup_{t\le\tau}|\hS_T(t)-S_T(t)|\to0
\]
in probability, where $S_T(t)=\sum_w\rho_wS_T(t\mid w)$.
\end{corollary}

\begin{proof}[Proof of Corollary~\ref{cor:strataconsistency}]
We indicate the changes in the proof of Theorem~\ref{thm:consistency}. Index by $w$ the quantities of stratum $w$: $p_{kw}=\Prb(Z=k\mid W=w)$, $y_{kw}$, $G_{kw}$, $a_w$, $\lambda_{1kw}=a_we^{\psi_0(G_{kw})}$, $S^{(0)}_w(t;\psi)=\sum_kp_{kw}y_{kw}(t)\exp\{\psi(G_{kw}(t))\}$ and $\pi_{kw}(t;\psi)$. Let $M_w$ and $M_w^*$ be the criteria $M$ of \eqref{eq:M} and $M^*$ of stratum $w$, and put $M=\sum_w\rho_wM_w$ and $M^*=\sum_w\rho_wM_w^*$. Given the stratum labels, the observations of different strata are independent, and those of stratum $w$ are a sample of size $n_w$ from the conditional law given $W=w$.

\emph{Step 1.} The criterion \eqref{eq:plstrat} is a sum over the strata of terms of the form \eqref{eq:pl}. Hence $n^{-1}\ell_n(\psi)$ differs from $\sum_w(n_w/n)M_{n,w}(\psi)$ by a term free of $\psi$, where $M_{n,w}$ is the criterion $M_n$ computed in stratum $w$ with $n_w$ in place of $n$. Step~1 applies within each stratum, with $g_*<g\le\min_kG_{kw}(\tau)$, and gives $\sup_{\psi\in\Psi_\Theta}|M_{n,w}(\psi)-M_w^*(\psi)|\to0$. Since $n_w/n\to\rho_w$ almost surely and the $M_w^*$ are bounded on $\Psi_\Theta$, $\sup_{\psi\in\Psi_\Theta}|\sum_w(n_w/n)M_{n,w}(\psi)-M^*(\psi)|\to0$ in probability.

\emph{Step 2.} By Lemma~\ref{lem:unique} applied in each stratum,
\[
 M(\psi_0)-M(\psi)=\sum_w\rho_w\int_0^\tau a_w(t)\,S^{(0)}_w(t;\psi_0)\,\mathrm{KL}\bigl\{\pi_{\cdot w}(t;\psi_0)\,\big\|\,\pi_{\cdot w}(t;\psi)\bigr\}\dd t\ \ge0,
\]
with equality if and only if, for every $w$, $\psi-\psi_0$ is constant on $[g_w,1]$ with $g_w=\min_kG_{kw}(\tau)$. As $\psi(1)=\psi_0(1)=0$, each of these constants is zero, so $\psi=\psi_0$ on $\bigcup_w[g_w,1]=[g,1]$. The separation argument is then unchanged.

\emph{Steps 3 and 4.} Step~3 does not use the form of the criterion. Step~4 applies in each stratum with $\hA_w$, $S^{(0)}_w$ and $a_w$ in place of $\hA$, $S^{(0)}$ and $a$, and gives $\sup_{t\le\tau}|\hS_T(t\mid w)-S_T(t\mid w)|\to0$, because $S_T(t\mid w)\ge G_{kw}(t)\ge g$. The last claim follows from $\widehat\rho_w\to\rho_w$ and $0\le\hS_T(\cdot\mid w)\le1$.
\end{proof}

\emph{Censoring margins.} The estimators \eqref{eq:censor-est} of the censoring margins are consistent under the same conditions.
\begin{corollary}[Censoring margins]\label{cor:censorconsistency}
Under the conditions of Theorem~\ref{thm:consistency}, the estimators \eqref{eq:censor-est} computed from $\widehat\psi_n$ satisfy
\[
 \max_k\sup_{t\le\tau}|\widehat B_k(t)-B(t,k)|\to0,\qquad\max_k\sup_{t\le\tau}|\hS_C(t\mid k)-S_C(t\mid k)|\to0
\]
in probability. Under the conditions of Corollary~\ref{cor:strataconsistency} the same holds for the estimators computed in each cell $(k,w)$.
\end{corollary}

\begin{proof}[Proof of Corollary~\ref{cor:censorconsistency}]
We use the notation and the scale of the proof of Theorem~\ref{thm:consistency}, and work on the event $E_n$. Let $\lambda_{2k}$ be the cause-specific hazard of censoring in cell $k$, $\bar N_{2k}=N_{2k}/n$ and $\Lambda_{2k}(t)=p_k\int_0^ty_k\lambda_{2k}\dd s=\Prb(X\le t,\epsilon=2,Z=k)$.

\emph{The transformed margin.} By Lemma~\ref{lem:factor}, $\partial_tB(t,k)=q_0(G_k)p_{2k}=e^{-\psi_0(G_k)}\lambda_{2k}$, because $q_0(u)=e^{-\psi_0(u)}/u$ and $p_{2k}=G_k\lambda_{2k}$. Hence
\[
 B(t,k)=\int_0^th_k\dd\Lambda_{2k},\qquad\widehat B_k(t)=\int_0^t\widehat h_k\dd\bar N_{2k},\qquad
 h_k=\frac{e^{-\psi_0(G_k)}}{p_ky_k},\quad\widehat h_k(s)=\frac{e^{-\widehat\psi_n(\hG_k(s-))}}{R_k(s)/n}.
\]
By Step~4(a) of the proof of Theorem~\ref{thm:consistency}, $\sup_{s\le\tau}|\widehat\psi_n(\hG_k(s-))-\psi_0(G_k(s))|\to0$ in probability, and $\sup_{s\le\tau}|R_k(s)/n-p_ky_k(s)|\to0$ almost surely with $p_ky_k\ge p_ky_k(\tau)>0$. So $\sup_{s\le\tau}|\widehat h_k(s)-h_k(s)|\to0$ in probability. Write
\[
 \widehat B_k(t)-B(t,k)=\int_0^t(\widehat h_k-h_k)\dd\bar N_{2k}+\int_0^th_k\dd(\bar N_{2k}-\Lambda_{2k}).
\]
The first term is at most $\sup_s|\widehat h_k-h_k|$, because $\bar N_{2k}$ has total mass at most one. The function $h_k$ is bounded and of bounded variation on $[0,\tau]$, as $h$ in Step~4(b), so integration by parts bounds the second term by $\{\sup h_k+\mathrm{TV}(h_k)\}\sup_{t\le\tau}|\bar N_{2k}(t)-\Lambda_{2k}(t)|$, which tends to zero almost surely by the Glivenko--Cantelli theorem. No bound on the hazards near zero is used.

\emph{Inversion.} Since $S_C(t\mid k)\ge G_k(t)\ge g$ for $t\le\tau$, $B(\tau,k)=\phi_0(S_C(\tau\mid k))\le\phi_0(g)$. By Step~4(d), $\widehat\phi(g_*)\ge\widehat\phi(g)+e^{-c_\Theta}\log(g/g_*)$ and $\widehat\phi(g)\to\phi_0(g)$, so with probability tending to one $\widehat B_k(\tau)\le\widehat\phi(g_*)$ for every $k$, and on that event $\hS_C(t\mid k)\in[g_*,1]$ for $t\le\tau$. As $\widehat\phi^{-1}$ is Lipschitz with constant $e^{c_\Theta}$ on $[0,\widehat\phi(g_*)]$ and $B(t,k)=\phi_0(S_C(t\mid k))$,
\[
 |\hS_C(t\mid k)-S_C(t\mid k)|=\bigl|\widehat\phi^{-1}(\widehat B_k(t))-\widehat\phi^{-1}(\widehat\phi(S_C(t\mid k)))\bigr|\le e^{c_\Theta}\bigl\{|\widehat B_k(t)-B(t,k)|+\|\widehat\phi-\phi_0\|_g\bigr\},
\]
which tends to zero uniformly in $t\le\tau$ by the first part and Step~4(c). There are finitely many cells. In the stratified model the same argument applies in each cell $(k,w)$, with $n_w$ in place of $n$ and the uniform consistency of the common link from Corollary~\ref{cor:strataconsistency}.
\end{proof}

\subsection*{Finite-dimensional link}
\begin{proposition}[Information]\label{prop:normal}
Under Assumption~\ref{ass:fd}(b), the matrix $\Sigma$ of \eqref{eq:Sigma} is positive definite.
\end{proposition}
\begin{proof}[Proof of Proposition~\ref{prop:normal}]
With $S^{(0)}$ and $\pi_k$ as in \eqref{eq:M}, $p_ky_k\lambda_{1k}=a\,S^{(0)}(\cdot;\psi_0)\,\pi_k(\cdot;\psi_0)$, so for $c\in\mathbb R^d$ and $h=c^\top b$,
\[
 c^\top\Sigma c=\int_0^\tau a(t)S^{(0)}(t;\psi_0)\sum_k\pi_k(t;\psi_0)\Bigl\{h(G_k(t))-\sum_l\pi_l(t;\psi_0)h(G_l(t))\Bigr\}^2\dd t .
\]
The integrand is $aS^{(0)}$ times the variance of $h(G_k(t))$ when $k$ is drawn with the positive probabilities $\pi_k(t;\psi_0)$. If $c^\top\Sigma c=0$, this variance vanishes for almost every $t\le\tau$, so $h(G_k(t))$ does not depend on $k$. The function $h$ is continuous on $[g,1]$, so by Corollary~\ref{cor:ae} it is constant there, and $c=0$ because $1,b_1,\dots,b_d$ are linearly independent on $[g,1]$.
\end{proof}

\emph{Notation and three facts.} The processes $M_{1i}$ and $M_{2i}$ of Section~\ref{sec:theory} are martingales for the filtration generated by $Z_1,\dots,Z_n$ and by the data up to time $t$. Two such martingales are orthogonal, whether they belong to the same subject (the two causes cannot occur at the same time) or to different subjects (independence). Put $M_{jk}=\sum_{i:Z_i=k}M_{ji}$ and $M_{\cdot k}=M_{1k}+M_{2k}$, the martingale of all exits from cell $k$. Throughout, $\psi_0=\psi_{\beta_0}$ on $[g_*,1]$, which is the only range that matters because $G_k\ge g>g_*$ on $[0,\tau]$ and, by (P2), $\hG_k\ge g_*$ on $[0,\tau]$ with probability tending to one; $a$ is normalised accordingly, so that $\lambda_{1k}=a\,\nu(G_k)$ with $\nu=e^{\psi_0}$, and $C$ denotes a constant that may change from line to line. We use three facts about the regressors.
\begin{enumerate}[label=(P\arabic*),nosep]
\item $\sup_{s\le\tau}|R_k(s)/n-p_ky_k(s)|\to0$ almost surely.
\item $D_n\to0$ almost surely and $D_n=O_P(n^{-1/2})$.
\item With $\mathcal W_{nk}(s)=n^{-1/2}\int_0^s\{p_ky_k(v)\}^{-1}\dd M_{\cdot k}(v)$, in probability,
 \[\sup_{s\le\tau}\bigl|\sqrt n\{\hG_k(s-)-G_k(s)\}+G_k(s)\mathcal W_{nk}(s)\bigr|\to0 .\]
\end{enumerate}
(P1) is the Glivenko--Cantelli theorem, and the first part of (P2) is the uniform consistency of the product-limit estimator. For (P3), we use the identity
\[
 \frac{\hG_k(t)}{G_k(t)}-1=-\int_0^t\frac{\hG_k(v-)}{G_k(v)}\,\frac{\mathrm dM_{\cdot k}(v)}{R_k(v)},\qquad t\le\tau,
\]
valid on the event $\{R_k(\tau)>0\}$, whose probability tends to one \citep[Section IV.3]{abgk1993}. Multiplying by $\sqrt nG_k(t)$,
\[
 \sqrt n\{\hG_k(t)-G_k(t)\}=-G_k(t)\,n^{-1/2}\int_0^tH_n(v)\dd M_{\cdot k}(v),\qquad H_n(v)=\frac{n\hG_k(v-)}{G_k(v)R_k(v)} .
\]
$H_n$ is predictable and, by (P1) and the first part of (P2), $\sup_{v\le\tau}|H_n(v)-\{p_ky_k(v)\}^{-1}|\to0$ in probability. The martingale $n^{-1/2}\int_0^t[H_n-\{p_ky_k\}^{-1}]\dd M_{\cdot k}$ has predictable variation $n^{-1}\int_0^t[H_n-\{p_ky_k\}^{-1}]^2R_k(\lambda_{1k}+\lambda_{2k})\dd v\to0$, so by Lenglart's inequality its supremum over $t\le\tau$ tends to zero in probability. Hence $\sup_t|\sqrt n\{\hG_k(t)-G_k(t)\}+G_k(t)\mathcal W_{nk}(t)|\to0$. Replacing $t$ by $s-$ costs nothing, because $G_k$ is continuous and the jumps of $\mathcal W_{nk}$ are at most $n^{-1/2}/\{p_ky_k(\tau)\}$. This proves (P3). Finally, $\mathcal W_{nk}$ has bounded predictable variation, so $\sup_s|\mathcal W_{nk}(s)|=O_P(1)$ by Lenglart's inequality, and (P3) gives the second part of (P2).

\begin{proof}[Proof of Theorem~\ref{thm:normal}]
The proof follows the usual three steps for Cox regression \citep{andersengill1982}: consistency, an expansion of the score at $\beta_0$, and a Taylor expansion. Only the second step differs, because the regressor is estimated. Write $\widehat b_k(s)=b(\hG_k(s-))$ and
\[
 \bar b_n(s;\beta)=\frac{\sum_lR_l(s)\exp\{\beta^\top\widehat b_l(s)\}\,\widehat b_l(s)}{\sum_lR_l(s)\exp\{\beta^\top\widehat b_l(s)\}},
\]
the average regressor in the risk set at time $s$, weighted by the fitted relative risks. The derivative of $\ell_n(\psi_\beta)$ with respect to $\beta$ is
\begin{equation}\label{eq:Un}
 U_n(\beta)=\sum_k\int_0^\tau\{\widehat b_k(s)-\bar b_n(s;\beta)\}\dd N_{1k}(s).
\end{equation}

\emph{Step 1: consistency.} Let $L_n(\beta)=n^{-1}\{\ell_n(\psi_\beta)-\ell_n(\psi_{\beta_0})\}$ and $L(\beta)=M(\psi_\beta)-M(\psi_{\beta_0})$.
\begin{enumerate}[label=(\alph*),nosep,leftmargin=2em]
\item For each $\beta$, $L_n(\beta)\to L(\beta)$ in probability: Step~1 of the proof of Theorem~\ref{thm:consistency} uses only that the link is bounded and Lipschitz in $\log u$, which holds for $\psi_\beta$ by Assumption~\ref{ass:fd}(b).
\item $L_n$ is concave, because $\ell_n(\psi_\beta)$ is a linear function of $\beta$ minus integrals of log-sum-exp functions of $\beta$. Pointwise convergence in probability of concave functions implies uniform convergence in probability on compact sets \citep[Theorem II.1]{andersengill1982}.
\item $\beta_0$ is the unique maximiser of $L$: by Lemma~\ref{lem:unique}, $L(\beta)=0$ if and only if $(\beta-\beta_0)^\top b$ is constant on $[g,1]$, that is $\beta=\beta_0$ by Assumption~\ref{ass:fd}(b).
\item Let $\delta>0$ be such that the closed ball $B_\delta$ of radius $\delta$ around $\beta_0$ lies in $\mathcal C$. By (c) and continuity, $\varepsilon_0=-\max_{|\beta-\beta_0|=\delta}L(\beta)>0$. By (b), with probability tending to one, $\sup_{B_\delta}|L_n-L|<\varepsilon_0/2$, so that $L_n<-\varepsilon_0/2<L_n(\beta_0)$ on the sphere $|\beta-\beta_0|=\delta$. On this event every maximiser $\widehat\beta$ of $L_n$ over $\mathcal C$ lies in $B_\delta$: otherwise the segment from $\beta_0$ to $\widehat\beta$, which lies in $\mathcal C$, would cross the sphere at a point $\beta'$ with $L_n(\beta')\ge\min\{L_n(\beta_0),L_n(\widehat\beta)\}=L_n(\beta_0)$ by concavity, a contradiction.
\end{enumerate}
On the same event a maximiser exists: $L_n$ is continuous and has a maximum over the compact ball $B_\delta$, attained at a point $\beta^*$ with $L_n(\beta^*)\ge L_n(\beta_0)$, and by the segment argument no point of $\mathcal C$ outside the ball has a larger value than $\beta_0$. As $\delta$ can be arbitrarily small, $\widehat\beta\to\beta_0$ in probability. With probability tending to one $\widehat\beta$ is then an interior point of $\mathcal C$, and it solves the first-order condition
\begin{equation}\label{eq:foc}
 U_n(\widehat\beta)=0 .
\end{equation}

\emph{Step 2: the score at $\beta_0$.} Write $\bar b_n(s)=\bar b_n(s;\beta_0)$. The intensity of $N_{1k}$ is $R_k\lambda_{1k}=R_k\,a\,\nu(G_k)$, so $\mathrm dN_{1k}=\mathrm dM_{1k}+R_k\,a\,\nu(G_k)\dd s$ and $U_n(\beta_0)=U_n^M+U_n^C$ with
\[
 U_n^M=\sum_k\int_0^\tau\{\widehat b_k-\bar b_n\}\dd M_{1k},\qquad
 U_n^C=\sum_k\int_0^\tau R_k\{\widehat b_k-\bar b_n\}\,\nu(G_k)\,a\dd s .
\]
For a known regressor, $U_n^C$ would vanish identically; here it carries the effect of estimating $G_k$. Since $s\mapsto b(e^s)$ is Lipschitz, $b$ is Lipschitz on $[g_*,1]$, and with (P1) and (P2),
\begin{equation}\label{eq:unif}
 \max_k\sup_{s\le\tau}|\widehat b_k(s)-b_k(s)|\le CD_n,\qquad\sup_{s\le\tau}|\bar b_n(s)-\bar b(s)|\to0\quad\text{in probability.}
\end{equation}

\emph{Martingale part.} The integrands of $U_n^M$ are predictable and bounded. The difference $n^{-1/2}U_n^M-n^{-1/2}\sum_k\int_0^\tau\{b_k-\bar b\}\dd M_{1k}$ is a martingale evaluated at $\tau$ with predictable variation $\sum_k\int_0^\tau|\widehat b_k-\bar b_n-b_k+\bar b|^2(R_k/n)\lambda_{1k}\dd s$, which tends to zero in probability by \eqref{eq:unif}. By Lenglart's inequality the difference is $o_P(1)$, so
\[
 n^{-1/2}U_n^M=n^{-1/2}\sum_{i=1}^n\int_0^\tau\{b_{Z_i}(s)-\bar b(s)\}\dd M_{1i}(s)+o_P(1).
\]

\emph{Compensator part.} By the definition of $\bar b_n$, $\sum_kR_k\{\widehat b_k-\bar b_n\}\nu(\hG_k(s-))=0$ for every $s$. Subtracting this zero from $U_n^C$,
\begin{equation}\label{eq:UC}
 n^{-1/2}U_n^C=\sum_k\int_0^\tau\frac{R_k}n\{\widehat b_k-\bar b_n\}\,\sqrt n\bigl\{\nu(G_k(s))-\nu(\hG_k(s-))\bigr\}\,a\dd s .
\end{equation}
We linearise $\nu$. The function $\nu=\exp(\beta_0^\top b)$ is Lipschitz on $[g_*,1]$ and twice continuously differentiable, with bounded derivatives, between consecutive points $\kappa_j$. Let
\[
 e_k(s)=\nu(G_k(s))-\nu(\hG_k(s-))+\nu'(G_k(s))\{\hG_k(s-)-G_k(s)\}.
\]
If no $\kappa_j$ lies between $G_k(s)$ and $\hG_k(s-)$, Taylor's theorem gives $|e_k(s)|\le CD_n^2$; otherwise $|e_k(s)|\le CD_n$. The second case occurs only for $s$ in $T_n=\bigcup_{j,k}\{s\le\tau:|G_k(s)-\kappa_j|\le D_n\}$. Each $G_k$ is continuous and strictly decreasing, so $\{s:|G_k(s)-\kappa_j|\le\varepsilon\}$ is an interval that shrinks to at most one point as $\varepsilon\downarrow0$; since $D_n\to0$, the Lebesgue measure $|T_n|$ tends to zero in probability. The integrand factors other than $e_k$ in \eqref{eq:UC} are bounded, so replacing $\nu(G_k)-\nu(\hG_k)$ by $-\nu'(G_k)\{\hG_k-G_k\}$ in \eqref{eq:UC} costs at most $C\sqrt n(D_n^2+D_n|T_n|)=o_P(1)$ by (P2). Next, by \eqref{eq:unif}, (P1) and $\sqrt nD_n=O_P(1)$, the factor $(R_k/n)\{\widehat b_k-\bar b_n\}$ can be replaced by $p_ky_k\{b_k-\bar b\}$ at the cost of another $o_P(1)$. Finally, by (P3), $-\sqrt n\{\hG_k(s-)-G_k(s)\}=G_k(s)\mathcal W_{nk}(s)+o_P(1)$ uniformly in $s$. Using $\nu'=\psi_0'\nu$ and $a\,\nu(G_k)=\lambda_{1k}$,
\[
 n^{-1/2}U_n^C=\sum_k\int_0^\tau f_k(s)\,\mathcal W_{nk}(s)\dd s+o_P(1),\qquad f_k=p_ky_k\{b_k-\bar b\}\,\psi_0'(G_k)\,G_k\,\lambda_{1k}.
\]
By the definition of $\mathcal W_{nk}$ and Fubini's theorem, applied pathwise since $M_{\cdot k}$ has finite variation,
\[
 \int_0^\tau f_k(s)\mathcal W_{nk}(s)\dd s=n^{-1/2}\int_0^\tau\frac1{p_ky_k(v)}\Bigl\{\int_v^\tau f_k(s)\dd s\Bigr\}\dd M_{\cdot k}(v)=n^{-1/2}\int_0^\tau\Gamma_k(v)\dd M_{\cdot k}(v),
\]
with $\Gamma_k$ as in \eqref{eq:Gam}. Collecting the two parts,
\begin{equation}\label{eq:score}
 n^{-1/2}U_n(\beta_0)=n^{-1/2}\sum_{i=1}^n\eta_i+o_P(1),\qquad\eta_i=\int_0^\tau\{b_{Z_i}-\bar b+\Gamma_{Z_i}\}\dd M_{1i}+\int_0^\tau\Gamma_{Z_i}\dd M_{2i},
\end{equation}
which is the $\eta_i$ of the theorem, since $M_i=M_{1i}+M_{2i}$. The $\eta_i$ are independent, identically distributed, bounded and have mean zero. Since $M_{1i}$ and $M_{2i}$ are orthogonal with predictable variations $\int\ind\{X_i\ge s\}\lambda_{jZ_i}(s)\dd s$, $j=1,2$,
\[
 \E(\eta_i\eta_i^\top)=\E\Bigl[\int_0^\tau\ind\{X_i\ge s\}\bigl\{(b_{Z_i}-\bar b+\Gamma_{Z_i})\otw\lambda_{1Z_i}+\Gamma_{Z_i}\otw\lambda_{2Z_i}\bigr\}\dd s\Bigr]=\Omega .
\]

The matrix $\Omega$ is positive definite, which is needed for the Wald statistics of Corollary~\ref{cor:tests}. If $c^\top\Omega c=0$, both terms of \eqref{eq:Om} vanish. As $p_ky_k\lambda_{2k}>0$ on $(0,\tau]$ (Lemma~\ref{lem:factor}: $p_2q(G)=\partial_tB>0$), the second gives $c^\top\Gamma_k=0$ almost everywhere, and then the first gives $c^\top(b_k-\bar b)=0$ almost everywhere, because $\lambda_{1k}>0$. So $c^\top\Sigma c=0$, and $c=0$ by Proposition~\ref{prop:normal}.

\emph{Step 3: Taylor expansion.} Differentiating \eqref{eq:Un}, $-n^{-1}\partial U_n(\beta)/\partial\beta^\top=\int_0^\tau V_n(s;\beta)\dd\bar N_1(s)$, where $V_n(s;\beta)$ is the covariance matrix of $\widehat b_l(s)$ when $l$ is drawn with probabilities proportional to $R_l(s)\exp\{\beta^\top\widehat b_l(s)\}$. By \eqref{eq:unif} and (P1), $V_n(s;\beta)$ converges in probability, uniformly in $s\le\tau$ and in $\beta$ in a neighbourhood of $\beta_0$, to the corresponding population matrix $V(s;\beta)$, which is continuous in $\beta$. By the argument of Step~1(c) of the proof of Theorem~\ref{thm:consistency}, $\int_0^\tau V_n(s;\beta)\dd\bar N_1(s)\to\int_0^\tau V(s;\beta)\,a\,S^{(0)}(s;\psi_0)\dd s$ uniformly near $\beta_0$, and at $\beta_0$ the limit is $\Sigma$, because $V(s;\beta_0)=\sum_k\pi_k(s)\{b_k(s)-\bar b(s)\}\otw$ and $a\,S^{(0)}\pi_k=p_ky_k\lambda_{1k}$. A mean value expansion of each coordinate of \eqref{eq:foc} around $\beta_0$, with intermediate points that tend to $\beta_0$, gives
\[
 0=n^{-1/2}U_n(\beta_0)-\{\Sigma+o_P(1)\}\sqrt n(\widehat\beta-\beta_0) .
\]
$\Sigma$ is invertible by Proposition~\ref{prop:normal}, so $\sqrt n(\widehat\beta-\beta_0)=\Sigma^{-1}n^{-1/2}U_n(\beta_0)+o_P(1)$, and \eqref{eq:score} and the central limit theorem complete the proof.
\end{proof}

\emph{Latent survival function.} For the survival function, fix the scale of the generator by $\phi_\beta(u)=\int_{\log u}^0\exp\{-\psi_\beta(e^s)\}\dd s$ and let
\[
 c(u)=\int_{\log u}^0b(e^s)\exp\{-\psi_0(e^s)\}\dd s,\qquad
 d(t)=\Sigma^{-1}\Bigl\{c(S_T(t))-\int_0^ta(s)\bar b(s)\dd s\Bigr\},
\]
\[
 \Xi_k(v;t)=\frac{\ind\{v\le t\}}{y_k(v)}\int_v^ty_k(s)\,\psi_0'(G_k(s))\,G_k(s)\,\frac{\lambda_{1k}(s)}{s^{(0)}(s)}\dd s.
\]
Here $\psi_0$ is normalised so that $\psi_0=\psi_{\beta_0}$ on $[g_*,1]$, and $a$, $s^{(0)}$ are the corresponding versions; $\hS_T$ and the product $a\,s^{(0)}$ do not depend on this normalisation.
\begin{theorem}[Latent survival function]\label{thm:Snormal}
Under Assumption~\ref{ass:fd}, uniformly in $t\in[0,\tau]$,
\begin{gather*}
 \sqrt n\{\hS_T(t)-S_T(t)\}=-S_T(t)\,e^{\psi_0(S_T(t))}\frac1{\sqrt n}\sum_{i=1}^n\zeta_i(t)+o_P(1),\\
 \zeta_i(t)=\int_0^t\frac{\mathrm dM_{1i}(s)}{s^{(0)}(s)}+\int_0^\tau\Xi_{Z_i}(v;t)\dd M_i(v)+d(t)^\top\eta_i .
\end{gather*}
Consequently $\sqrt n(\hS_T-S_T)$ converges weakly in $\ell^\infty[0,\tau]$ to a centred Gaussian process with covariance function $S_T(t)S_T(t')e^{\psi_0(S_T(t))+\psi_0(S_T(t'))}\mathcal K(t,t')$,
\[
 \mathcal K(t,t')=\sum_kp_k\int_0^\tau y_k(v)\bigl\{e_{1k}(v;t)e_{1k}(v;t')\lambda_{1k}(v)+e_{2k}(v;t)e_{2k}(v;t')\lambda_{2k}(v)\bigr\}\dd v,
\]
with $e_{2k}(v;t)=\Xi_k(v;t)+d(t)^\top\Gamma_k(v)$ and $e_{1k}(v;t)=\ind\{v\le t\}/s^{(0)}(v)+d(t)^\top\{b_k(v)-\bar b(v)\}+e_{2k}(v;t)$.
\end{theorem}

\begin{proof}[Proof of Theorem~\ref{thm:Snormal}]
We expand $\hA$ (two terms, $I_1$ and $I_2$), then pass from $\hA$ to $\hS_T$ through the inverse generator, and finally prove weak convergence. Let
\[
 S_n^{(0)}(s;\beta,\widetilde G)=\frac1n\sum_kR_k(s)\exp\{\psi_\beta(\widetilde G_k(s))\},
\]
where $\widetilde G$ is either $G$ or the left limit $\hG(\cdot-)$. Then $\hA(t)=\int_0^t\mathrm d\bar N_1/S_n^{(0)}(s;\widehat\beta,\hG)$ and, as the intensity of $\bar N_1$ is $a\,S_n^{(0)}(s;\beta_0,G)$, $\mathrm d\bar N_1=\mathrm d\bar M_1+a\,S_n^{(0)}(s;\beta_0,G)\dd s$ with $\bar M_1=n^{-1}\sum_iM_{1i}$. Since $A(t)=\int_0^ta$,
\[
 \hA(t)-A(t)=\underbrace{\int_0^t\frac{\mathrm d\bar M_1(s)}{S_n^{(0)}(s;\widehat\beta,\hG)}}_{I_1(t)}\ +\ \underbrace{\int_0^ta(s)\Bigl\{\frac{S_n^{(0)}(s;\beta_0,G)}{S_n^{(0)}(s;\widehat\beta,\hG)}-1\Bigr\}\dd s}_{I_2(t)}.
\]
$I_1$ is the usual martingale term of the Breslow estimator; $I_2$ collects the effects of estimating $\beta$ and the regressor.

\emph{Term $I_1$.} With probability tending to one, $\beta\mapsto1/S_n^{(0)}(s;\beta,\hG)$ is twice differentiable with derivatives bounded uniformly in $s\le\tau$ and in $\beta$ near $\beta_0$. Its first derivative at $\beta_0$ is $h_n(s)=-\bar b_n(s)/S_n^{(0)}(s;\beta_0,\hG)$, which is predictable and bounded. A second-order expansion in $\beta$, with $\widehat\beta-\beta_0$ taken outside the integrals, gives
\[
 \sqrt nI_1(t)=\sqrt n\int_0^t\frac{\mathrm d\bar M_1}{S_n^{(0)}(s;\beta_0,\hG)}+\sqrt n(\widehat\beta-\beta_0)^\top\int_0^th_n\dd\bar M_1+O_P\Bigl(\sqrt n|\widehat\beta-\beta_0|^2\int_0^\tau|\mathrm d\bar M_1|\Bigr).
\]
The total variation $\int_0^\tau|\mathrm d\bar M_1|$ is $O_P(1)$ and $\sqrt n(\widehat\beta-\beta_0)=O_P(1)$ by Theorem~\ref{thm:normal}, so the last term is $O_P(n^{-1/2})$. By Lenglart's inequality $\sup_t|\int_0^th_n\dd\bar M_1|=O_P(n^{-1/2})$, so the middle term is $O_P(n^{-1/2})$ as well. In the first term the integrand is predictable and converges uniformly to $1/s^{(0)}$, so, by Lenglart's inequality again,
\[
 \sup_{t\le\tau}\Bigl|\sqrt nI_1(t)-n^{-1/2}\sum_{i=1}^n\int_0^t\frac{\mathrm dM_{1i}(s)}{s^{(0)}(s)}\Bigr|=o_P(1).
\]

\emph{Term $I_2$.} The numerator of $I_2$ with a minus sign is $S_n^{(0)}(s;\widehat\beta,\hG)-S_n^{(0)}(s;\beta_0,G)=D_1(s)+D_2(s)$, with
\[
 D_1=\frac1n\sum_kR_k\bigl\{e^{\psi_{\widehat\beta}(\hG_k)}-e^{\psi_{\beta_0}(\hG_k)}\bigr\},\qquad
 D_2=\frac1n\sum_kR_k\bigl\{\nu(\hG_k)-\nu(G_k)\bigr\}.
\]
The first is the effect of $\widehat\beta$: $D_1(s)=S_n^{(0)}(s;\beta_0,\hG)\,\bar b_n(s)^\top(\widehat\beta-\beta_0)+O_P(n^{-1})$ uniformly in $s$. The second is the effect of the regressor and is treated as $U_n^C$ in the proof of Theorem~\ref{thm:normal}: outside $T_n$ it equals $n^{-1}\sum_kR_k\,\nu'(G_k)\{\hG_k(s-)-G_k(s)\}+O(D_n^2)$, and on $T_n$ it is $O(D_n)$. Divide by $S_n^{(0)}(s;\widehat\beta,\hG)\to s^{(0)}(s)$, integrate over $[0,t]$, and use (P1), (P3), $\nu'=\psi_0'\nu$ and $\pi_k=p_ky_k\nu(G_k)/s^{(0)}$:
\[
 \sqrt nI_2(t)=-\Bigl\{\int_0^ta\,\bar b\dd s\Bigr\}^\top\sqrt n(\widehat\beta-\beta_0)+\sum_k\int_0^ta(s)\,\pi_k(s)\,\psi_0'(G_k(s))\,G_k(s)\,\mathcal W_{nk}(s)\dd s+o_P(1),
\]
uniformly in $t\le\tau$, because all error bounds are integrals over $[0,\tau]$ of nonnegative quantities. The sign of the second term comes from $-\sqrt n\{\hG_k-G_k\}=G_k\mathcal W_{nk}+o_P(1)$. By Fubini's theorem, as in the proof of Theorem~\ref{thm:normal}, and $a\pi_k=p_ky_k\lambda_{1k}/s^{(0)}$, the second term equals $n^{-1/2}\sum_k\int_0^\tau\Xi_k(v;t)\dd M_{\cdot k}(v)=n^{-1/2}\sum_i\int_0^\tau\Xi_{Z_i}(v;t)\dd M_i(v)$.

\emph{From $\hA$ to $\hS_T$.} By the definitions, $\phi_{\widehat\beta}(\hS_T(t))=\hA(t)$ and $\phi_{\beta_0}(S_T(t))=A(t)$; the second uses $S_T(t)\ge g>g_*$ and $\psi_0=\psi_{\beta_0}$ on $[g_*,1]$. Hence
\[
 \phi_{\widehat\beta}(\hS_T(t))-\phi_{\widehat\beta}(S_T(t))=\hA(t)-A(t)-\{\phi_{\widehat\beta}(S_T(t))-\phi_{\beta_0}(S_T(t))\}.
\]
On $[g_*,1]$, $\partial\phi_\beta(u)/\partial u=-e^{-\psi_\beta(u)}/u$ is continuous in $(\beta,u)$ and bounded away from zero, and $\partial\phi_\beta(u)/\partial\beta=-\int_{\log u}^0b(e^s)e^{-\psi_\beta(e^s)}\dd s$ is continuous in $(\beta,u)$ and equals $-c(u)$ at $\beta_0$. As in Step~4 of the proof of Theorem~\ref{thm:consistency}, with probability tending to one $\hS_T(t)\in[g_*,1]$ for all $t\le\tau$, and $\sup_t|\hS_T(t)-S_T(t)|\to0$. The mean value theorem applied to the left side in $u$ and to the bracket on the right side in $\beta$ gives, uniformly in $t\le\tau$,
\[
 -\frac{e^{-\psi_0(S_T(t))}}{S_T(t)}\sqrt n\{\hS_T(t)-S_T(t)\}=\sqrt n\{\hA(t)-A(t)\}+c(S_T(t))^\top\sqrt n(\widehat\beta-\beta_0)+o_P(1).
\]
Insert the expansions of $I_1$ and $I_2$. The terms in $\sqrt n(\widehat\beta-\beta_0)$ combine into $\{c(S_T(t))-\int_0^ta\bar b\dd s\}^\top\sqrt n(\widehat\beta-\beta_0)=d(t)^\top n^{-1/2}\sum_i\eta_i+o_P(1)$ by Theorem~\ref{thm:normal}. This gives the representation with $\zeta_i$.

\emph{Weak convergence.} By the representation, it suffices to show that $\{\zeta(t):t\in[0,\tau]\}$, as a class of functions of one observation, is Donsker; the factor $-S_T(t)e^{\psi_0(S_T(t))}$ is a bounded deterministic function. The class is the sum of three classes. (a) $t\mapsto\int_0^t\mathrm dM_{1i}/s^{(0)}=\ind\{X_i\le t,\epsilon_i=1\}/s^{(0)}(X_i)-\int_0^{t\wedge X_i}\lambda_{1Z_i}/s^{(0)}\dd s$ is the difference of two bounded monotone functions of $t$. (b) By the definition of $\Xi_k$ and Fubini's theorem, $\int_0^\tau\Xi_{Z_i}(v;t)\dd M_i(v)=\int_0^tw_{Z_i}(s)\{\int_0^s\mathrm dM_i(v)/y_{Z_i}(v)\}\dd s$ with $w_k=y_k\psi_0'(G_k)G_k\lambda_{1k}/s^{(0)}$ bounded, so it is Lipschitz in $t$ with a bounded constant. (c) $t\mapsto d(t)^\top\eta_i$ is a bounded deterministic function times a bounded random vector. Bounded monotone classes, classes Lipschitz in the index and finite-dimensional classes are Donsker, and so are their sums \citep[Sections 2.7 and 2.10]{vdvw1996}. For the covariance, write $\zeta_i(t)=\int e_{1Z_i}(v;t)\dd M_{1i}(v)+\int e_{2Z_i}(v;t)\dd M_{2i}(v)$, collecting the integrands against $M_{1i}$ and $M_{2i}$ in $\zeta_i$, $\eta_i$ and $\Xi$; the covariance of $\zeta_i(t)$ and $\zeta_i(t')$ then follows from the orthogonality of $M_{1i}$ and $M_{2i}$, as for $\Omega$ in the proof of Theorem~\ref{thm:normal}.
\end{proof}

\begin{corollary}[Variance estimation]\label{cor:var}
Let $\widehat\psi=\psi_{\widehat\beta}$, $\widehat b_k(s)=b(\hG_k(s-))$, and let $\bar b_n(s)$ be the average regressor in the risk set, weighted by the fitted relative risks,
\begin{gather*}
 \bar b_n(s)=\frac{\sum_lR_l(s)\exp\{\widehat\psi(\hG_l(s-))\}\,\widehat b_l(s)}{\sum_lR_l(s)\exp\{\widehat\psi(\hG_l(s-))\}},\\
 \widehat\Sigma=\frac1n\sum_k\int_0^\tau\{\widehat b_k-\bar b_n\}\otw\dd N_{1k},\\
 \widehat\Gamma_k(v)=\frac1{R_k(v)}\int_{[v,\tau]}\{\widehat b_k(s)-\bar b_n(s)\}\widehat\psi'(\hG_k(s-))\hG_k(s-)\dd N_{1k}(s),\\
 \widehat\Omega=\frac1n\sum_k\Bigl[\int_0^\tau\{\widehat b_k-\bar b_n+\widehat\Gamma_k\}\otw\dd N_{1k}+\int_0^\tau\widehat\Gamma_k\otw\dd N_{2k}\Bigr].
\end{gather*}
Under Assumption~\ref{ass:fd}, $\widehat\Sigma\to\Sigma$ and $\widehat\Omega\to\Omega$ in probability. The same substitutions in $\mathcal K(t,t)$, with $S_n^{(0)}(s;\widehat\psi)$ for $s^{(0)}$ and $\mathrm d\hA$ for $a\dd s$, give a consistent estimator of the variance in Theorem~\ref{thm:Snormal}.
\end{corollary}

\begin{proof}[Proof of Corollary~\ref{cor:var}]
\emph{$\widehat\Sigma$.} By \eqref{eq:unif}, which holds with $\widehat\beta$ in place of $\beta_0$ because $\widehat\beta\to\beta_0$, the integrand $\{\widehat b_k-\bar b_n\}\otw$ converges uniformly to $\{b_k-\bar b\}\otw$, and $\int f\dd\bar N_{1k}\to p_k\int fy_k\lambda_{1k}$ for bounded $f$, as in Step~1(c) of the proof of Theorem~\ref{thm:consistency}. So $\widehat\Sigma\to\Sigma$.

\emph{$\widehat\Gamma_k$.} $R_k/n\to p_ky_k$ uniformly by (P1). The only nonsmooth factor in the integrand is $\widehat\psi'(\hG_k(s-))$, because $b'$ may jump at the points $\kappa_j$. Fix $\varepsilon>0$ and let $T(\varepsilon)=\bigcup_{j,k}\{s\le\tau:|G_k(s)-\kappa_j|\le\varepsilon\}$. Outside $T(\varepsilon)$, and once $D_n<\varepsilon$, $\hG_k(s-)$ and $G_k(s)$ lie between the same two points $\kappa_j$, where $b'$ is uniformly continuous, so $\widehat\psi'(\hG_k(s-))\to\psi_0'(G_k(s))$ uniformly there. On $T(\varepsilon)$ the integrand is bounded and $\bar N_{1k}\{T(\varepsilon)\}\to p_k\int_{T(\varepsilon)}y_k\lambda_{1k}\le C|T(\varepsilon)|$, which is small for small $\varepsilon$. Hence $\sup_{v\le\tau}|\widehat\Gamma_k(v)-\Gamma_k(v)|\to0$ in probability.

\emph{$\widehat\Omega$ and $\mathcal K(t,t)$.} $\widehat\Omega\to\Omega$ follows as for $\widehat\Sigma$, with \eqref{eq:unif}, the uniform convergence of $\widehat\Gamma_k$ and the same argument for $\bar N_{2k}$. The ingredients of $\mathcal K(t,t)$ ($c$, $d$, $\Xi_k$, $e_{1k}$, $e_{2k}$ evaluated at $\hS_T(t)$) are continuous functionals of $\widehat\psi$, $\hS_T$, $R_k/n$ and of integrals against $\bar N_{jk}$ and $\mathrm d\hA$, all of which converge uniformly, so the plug-in estimator of $\mathcal K(t,t)$ is consistent by the same arguments.
\end{proof}

\begin{corollary}[Tests]\label{cor:tests}
Under Assumption~\ref{ass:fd}:
\begin{enumerate}[label=(\roman*),nosep]
\item \emph{Independence.} If $\beta_0=0$, the likelihood ratio statistic $2\{\ell_n(\psi_{\widetilde\beta})-\ell_n(0)\}$, with $\widetilde\beta$ the maximiser over $\mathbb R^d$, converges in distribution to $\chi^2_d$. For the Clayton link this is the $\chi^2_1$ test of Section~\ref{sec:estimation}; for the sieve with fixed knots it is a test of independence against all links of the sieve, with $J-1$ degrees of freedom.
\item \emph{Other hypotheses.} If $\psi_0$ is not constant, $\Omega\ne\Sigma$ in general and likelihood ratio statistics for hypotheses on $\beta$ are not asymptotically chi-squared. Wald statistics based on $\widehat\Sigma^{-1}\widehat\Omega\widehat\Sigma^{-1}$ are: for a hypothesis $h(\beta_0)=0$ with $h:\mathbb R^d\to\mathbb R^r$ continuously differentiable and a Jacobian of rank $r$ at $\beta_0$, the limit is $\chi^2_r$.
\item \emph{A common generator.} Suppose the conditions hold in each of $m$ strata, with parameters $\beta_{0w}$, limit variances $V_w=\Sigma_w^{-1}\Omega_w\Sigma_w^{-1}$ and stratum sizes $n_w$, $n_w/n\to\rho_w>0$. Let $\widehat\beta_w$ be the estimator from stratum $w$ alone, $\widehat V_w$ the estimator of Corollary~\ref{cor:var}, $P_w=n_w\widehat V_w^{-1}$ and $\widetilde\beta=(\sum_wP_w)^{-1}\sum_wP_w\widehat\beta_w$. Under $H_0:\beta_{01}=\dots=\beta_{0m}$,
\[
 Q=\sum_{w=1}^m(\widehat\beta_w-\widetilde\beta)^\top P_w(\widehat\beta_w-\widetilde\beta)\to\chi^2_{d(m-1)}
\]
in distribution. For the Clayton link, $Q=\sum_w(\widehat\theta_w-\widetilde\theta)^2/\widehat{\mathrm{se}}_w^2$ with $m-1$ degrees of freedom.
\end{enumerate}
\end{corollary}

\begin{proof}[Proof of Corollary~\ref{cor:tests}]
(i) If $\beta_0=0$ then $\psi_0$ is constant, so $\Gamma_k=0$ and $\Omega=\Sigma$ (see \eqref{eq:Gam} and \eqref{eq:Om}), and $\sqrt n\widetilde\beta\to N(0,\Sigma^{-1})$ by Theorem~\ref{thm:normal}. At $\beta=0$ the constraint $\theta\ge-1$ of the two-knot link and the constraints of the sieve hold strictly, so $\widetilde\beta$ is interior with probability tending to one and $U_n(\widetilde\beta)=0$. A second-order expansion of $\ell_n(\psi_\beta)$ around $\widetilde\beta$, with the Hessian of Step~3 of that proof, gives
\[
 \ell_n(0)=\ell_n(\psi_{\widetilde\beta})-\tfrac12n\widetilde\beta^\top\{\Sigma+o_P(1)\}\widetilde\beta,
\]
so $2\{\ell_n(\psi_{\widetilde\beta})-\ell_n(0)\}=(\sqrt n\widetilde\beta)^\top\Sigma(\sqrt n\widetilde\beta)+o_P(1)\to\chi^2_d$.

(ii) The same expansion around the restricted and unrestricted estimators gives a quadratic form, with matrix determined by $\Sigma$, in a vector whose limit is $N(0,\Sigma^{-1}\Omega\Sigma^{-1})$. Its limit is a weighted sum of $\chi^2_1$ variables, which is $\chi^2$ only if $\Omega=\Sigma$ on the relevant subspace. A Wald statistic with the consistent variance estimator of Corollary~\ref{cor:var} is asymptotically $\chi^2$ by Theorem~\ref{thm:normal} and Slutsky's lemma.

(iii) Given the stratum labels, the samples of different strata are independent, so the $\widehat\beta_w$ are independent, and by Theorem~\ref{thm:normal} applied in stratum $w$, $x_w=\sqrt{n_w}(\widehat\beta_w-\beta_0)\to N(0,V_w)$ under $H_0$, with $\widehat V_w\to V_w$ by Corollary~\ref{cor:var}. Let $\Lambda_w=V_w^{-1}$. Since $\widehat\beta_w-\widetilde\beta$ does not change when $\beta_0$ is subtracted from every $\widehat\beta_w$, algebra gives
\[
 Q=\sum_wx_w^\top\Lambda_wx_w-\Bigl(\sum_w\rho_w^{1/2}\Lambda_wx_w\Bigr)^\top\Bigl(\sum_w\rho_w\Lambda_w\Bigr)^{-1}\Bigl(\sum_w\rho_w^{1/2}\Lambda_wx_w\Bigr)+o_P(1).
\]
With $\xi_w=\Lambda_w^{1/2}x_w$, which are independent $N(0,I_d)$ in the limit, this is $\xi^\top(I-\Pi)\xi$, where $\Pi$ is the orthogonal projection onto the $d$-dimensional column space of the stacked matrix $(\rho_1^{1/2}\Lambda_1^{1/2};\dots;\rho_m^{1/2}\Lambda_m^{1/2})$. Hence $Q\to\chi^2_{md-d}$.
\end{proof}

\emph{Strata.} For the estimator of Section~\ref{sec:strata} the link is common to the strata and the baselines are not, so the two sources of error use different samples. For the law given $W=w$ let $p_{kw}$, $y_{kw}$, $G_{kw}$, $\lambda_{jkw}$, $a_w$, $s^{(0)}_w$, $b_{kw}=b(G_{kw})$, $\bar b_w$, $\Sigma_w$, $\Gamma_{kw}$, $\Omega_w$ and $\Xi_{kw}$ be the quantities defined above, and write $S_w=S_T(\cdot\mid w)$, $S_T=\sum_w\rho_wS_w$ and $g=\min_{k,w}G_{kw}(\tau)$. The martingales $M_{ji}$ are now defined with the hazards $\lambda_{jZ_iW_i}$ of the cell of subject $i$. Let
\begin{gather*}
 \Sigma=\sum_w\rho_w\Sigma_w,\qquad\Omega=\sum_w\rho_w\Omega_w,\\
 \eta_i=\int_0^\tau\{b_{Z_iW_i}(s)-\bar b_{W_i}(s)\}\dd M_{1i}(s)+\int_0^\tau\Gamma_{Z_iW_i}(s)\dd M_i(s),\\
 d_w(t)=\Sigma^{-1}\Bigl\{c(S_w(t))-\int_0^ta_w(s)\bar b_w(s)\dd s\Bigr\},\\
 \zeta_{iw}(t)=\frac{\ind\{W_i=w\}}{\rho_w}\Bigl\{\int_0^t\frac{\mathrm dM_{1i}(s)}{s^{(0)}_w(s)}+\int_0^\tau\Xi_{Z_iw}(v;t)\dd M_i(v)\Bigr\}+d_w(t)^\top\eta_i .
\end{gather*}
\begin{theorem}[Stratified model with a common link]\label{thm:stratanormal}
Let $W$ have finitely many values with $\rho_w>0$. Suppose that the conditions stated at the beginning of Section~\ref{sec:theory} and Assumption~\ref{ass:fd}(a)--(c) hold given $W=w$ for every $w$, with the same basis $b$, the same $\beta_0$ and $g_*<g$, and that $\widehat\beta$ is a maximiser of $\ell_n(\psi_\beta)$ as in Assumption~\ref{ass:fd}(d), with $\ell_n$ given by \eqref{eq:plstrat}. Then:
\begin{enumerate}[label=(\roman*),nosep]
\item $\sqrt n(\widehat\beta-\beta_0)=\Sigma^{-1}n^{-1/2}\sum_{i=1}^n\eta_i+o_P(1)$, where the $\eta_i$ are independent and identically distributed with mean zero and variance $\Omega$.
\item For every $w$, uniformly in $t\in[0,\tau]$,
\[
 \sqrt n\{\hS_T(t\mid w)-S_w(t)\}=-f_w(t)\frac1{\sqrt n}\sum_{i=1}^n\zeta_{iw}(t)+o_P(1),\qquad f_w(t)=S_w(t)\,e^{\psi_0(S_w(t))}.
\]
\item For the standardised estimator $\hS_T=\sum_w\widehat\rho_w\hS_T(\cdot\mid w)$, uniformly in $t\in[0,\tau]$,
\[
 \sqrt n\{\hS_T(t)-S_T(t)\}=\frac1{\sqrt n}\sum_{i=1}^n\Bigl\{-\sum_w\rho_wf_w(t)\zeta_{iw}(t)+S_{W_i}(t)-S_T(t)\Bigr\}+o_P(1).
\]
\item The processes $\sqrt n\{\hS_T(\cdot\mid w)-S_w\}$, $w=1,\dots,m$, and $\sqrt n(\hS_T-S_T)$ converge weakly in $\ell^\infty[0,\tau]$, jointly with $\sqrt n(\widehat\beta-\beta_0)$, to centred Gaussian processes. The limits of strata $w$ and $w'$ have covariance $f_w(t)f_{w'}(t')\sigma_{ww'}(t,t')$, with
\[
 \sigma_{ww'}(t,t')=\sum_{r,k}\rho_rp_{kr}\sum_{j=1}^2\int_0^\tau y_{kr}(v)\,e^w_{jkr}(v;t)\,e^{w'}_{jkr}(v;t')\,\lambda_{jkr}(v)\dd v,
\]
$e^w_{2kr}(v;t)=\ind\{r=w\}\Xi_{kr}(v;t)/\rho_w+d_w(t)^\top\Gamma_{kr}(v)$ and $e^w_{1kr}(v;t)=\ind\{r=w\}\ind\{v\le t\}/\{\rho_ws^{(0)}_r(v)\}+d_w(t)^\top\{b_{kr}(v)-\bar b_r(v)\}+e^w_{2kr}(v;t)$. The limit of the standardised estimator has covariance
\[
 \sum_{w,w'}\rho_w\rho_{w'}f_w(t)f_{w'}(t')\sigma_{ww'}(t,t')+\sum_w\rho_w\{S_w(t)-S_T(t)\}\{S_w(t')-S_T(t')\}.
\]
\end{enumerate}
\end{theorem}
Three features differ from the unstratified case. In (ii) the baseline terms carry the factor $\ind\{W_i=w\}/\rho_w$, because the Breslow estimator of stratum $w$ uses the $n_w$ subjects of that stratum only. The term $d_w(t)^\top\eta_i$ carries no indicator: every subject contributes to the survival function of every stratum through the common link, so the estimators of different strata are in general correlated, and $\sigma_{ww'}$ need not vanish for $w\ne w'$. In (iii) the last two terms come from the estimated proportions $\widehat\rho_w$; they are uncorrelated with the others, which have mean zero given $(W_i,Z_i)$. With one stratum the theorem reduces to Theorems~\ref{thm:normal} and \ref{thm:Snormal}. Under independence, $\beta_0=0$, every $\Gamma_{kw}$ vanishes and $\Omega=\Sigma$, so the likelihood ratio statistic of Corollary~\ref{cor:tests}(i), computed from \eqref{eq:plstrat}, is asymptotically $\chi^2_d$ by the expansion used there, with the Hessian of Step~1 of the proof below; this is the test of independence used in Section~\ref{sec:application}.

\begin{proof}[Proof of Theorem~\ref{thm:stratanormal}]
Let $n_w$ be the size of stratum $w$. Given the stratum labels, the strata are independent and stratum $w$ is a sample of size $n_w$ from the law given $W=w$, and $n_w/n\to\rho_w>0$ almost surely. A remainder that is $o_P(1)$ for a sample of deterministic size tending to infinity is therefore $o_P(1)$ in stratum $w$ given the labels, and hence unconditionally. In stratum $w$ the link is $\psi_{\beta_0}$ on $[g_*,1]$, with $a_w$ normalised accordingly, so that $A_w=\int_0^\cdot a_w=\phi_{\beta_0}(S_w)$. Let $U_{n,w}$ be the score \eqref{eq:Un} of stratum $w$; the score of \eqref{eq:plstrat} is $\sum_wU_{n,w}$.

\emph{Step 1: the link parameter.} The criterion $L_n$ of Step~1 of the proof of Theorem~\ref{thm:normal} is now $\sum_w(n_w/n)L_{n,w}$, where $L_{n,w}$ is the criterion of stratum $w$ divided by $n_w$. It is concave and converges pointwise to $L=\sum_w\rho_wL_w$. Each $L_w$ is nonpositive and vanishes only at $\beta_0$, by Step~1(c) in stratum $w$, so $\beta_0$ is the unique maximiser of $L$. Steps~1(b) and (d) then apply without change: with probability tending to one a maximiser exists, $\widehat\beta\to\beta_0$, and $\sum_wU_{n,w}(\widehat\beta)=0$. Step~2 in stratum $w$ gives
\[
 n_w^{-1/2}U_{n,w}(\beta_0)=n_w^{-1/2}\sum_{i:W_i=w}\eta_i+o_P(1),
\]
and Step~3 gives $-n_w^{-1}\partial U_{n,w}(\beta)/\partial\beta^\top\to\Sigma_w$ in probability, uniformly near $\beta_0$. Summing over the strata, with $n_w/n\to\rho_w$, the mean value expansion of the first-order condition is
\[
 0=n^{-1/2}\sum_{i=1}^n\eta_i-\{\Sigma+o_P(1)\}\sqrt n(\widehat\beta-\beta_0)+o_P(1).
\]
The matrix $\Sigma$ is positive definite because every $\Sigma_w$ is (Proposition~\ref{prop:normal}), which gives (i). The $\eta_i$ are functions of the independent observations $(X_i,\epsilon_i,Z_i,W_i)$; given $W_i=w$ they have mean zero and variance $\Omega_w$ by Step~2 in stratum $w$, so their variance is $\sum_w\rho_w\Omega_w=\Omega$.

\emph{Step 2: the survival function of stratum $w$.} The proof of Theorem~\ref{thm:Snormal} uses $\widehat\beta$ only through $\sqrt n(\widehat\beta-\beta_0)=O_P(1)$, until the final substitution of the expansion of $\widehat\beta$. By Step~1 this holds for the common $\widehat\beta$, also with $n_w$ in place of $n$. Applied in stratum $w$, the expansions of $I_1$ and $I_2$ and the inversion step of that proof give, uniformly in $t\le\tau$,
\begin{gather*}
 \sqrt{n_w}\{\hA_w(t)-A_w(t)\}=n_w^{-1/2}\sum_{i:W_i=w}\ell_{iw}(t)-m_w(t)^\top\sqrt{n_w}(\widehat\beta-\beta_0)+o_P(1),\\
 -\frac{\sqrt{n_w}\{\hS_T(t\mid w)-S_w(t)\}}{f_w(t)}=\sqrt{n_w}\{\hA_w(t)-A_w(t)\}+c(S_w(t))^\top\sqrt{n_w}(\widehat\beta-\beta_0)+o_P(1),
\end{gather*}
where $\ell_{iw}(t)=\int_0^t\mathrm dM_{1i}/s^{(0)}_w+\int_0^\tau\Xi_{Z_iw}(v;t)\dd M_i(v)$, $m_w(t)=\int_0^ta_w\bar b_w\dd s$, and $1/f_w=e^{-\psi_0(S_w)}/S_w$. Insert the first line in the second and multiply by $(n/n_w)^{1/2}$:
\[
 -\frac{\sqrt n\{\hS_T(t\mid w)-S_w(t)\}}{f_w(t)}=\frac n{n_w}\,n^{-1/2}\sum_{i:W_i=w}\ell_{iw}(t)+\{c(S_w(t))-m_w(t)\}^\top\sqrt n(\widehat\beta-\beta_0)+o_P(1).
\]
The process $n^{-1/2}\sum_i\ind\{W_i=w\}\ell_{iw}$ is bounded in probability uniformly in $t$, because the class $\{\ind\{W=w\}\ell_w(t):t\le\tau\}$ is Donsker by (a) and (b) of the last step of the proof of Theorem~\ref{thm:Snormal}. So $n/n_w$ can be replaced by $1/\rho_w$ at the cost of an $o_P(1)$ term, and with (i) this is (ii).

\emph{Step 3: the standardised estimator.} Write
\[
 \hS_T-S_T=\sum_w\rho_w\{\hS_T(\cdot\mid w)-S_w\}+\sum_w(\widehat\rho_w-\rho_w)S_w+\sum_w(\widehat\rho_w-\rho_w)\{\hS_T(\cdot\mid w)-S_w\}.
\]
The last sum is $O_P(n^{-1})$ uniformly in $t$, by (ii) and $\widehat\rho_w-\rho_w=O_P(n^{-1/2})$. The second is $n^{-1}\sum_i\sum_w(\ind\{W_i=w\}-\rho_w)S_w=n^{-1}\sum_i\{S_{W_i}-S_T\}$. With (ii) for the first sum this is (iii).

\emph{Step 4: weak convergence and covariances.} The influence functions in (ii) and (iii) are finite sums of the classes $\{\ind\{W=w\}\ell_w(t)\}$, which are Donsker as noted in Step~2, of bounded deterministic functions of $t$ times the coordinates of $\eta$, and of the functions $S_w$ times bounded centred variables. Sums of Donsker classes are Donsker, which gives the joint weak convergence. For the covariances, consider a subject in cell $(k,r)$ and collect the integrands against $M_{1i}$ and $M_{2i}$ in $\zeta_{iw}(t)$: by the definitions of $\zeta_{iw}$ and $\eta_i$,
\[
 \zeta_{iw}(t)=\int_0^\tau e^w_{1kr}(v;t)\dd M_{1i}(v)+\int_0^\tau e^w_{2kr}(v;t)\dd M_{2i}(v).
\]
The two martingales are orthogonal and $\mathrm d\langle M_{ji}\rangle=\ind\{X_i\ge v\}\lambda_{jkr}\dd v$, so the conditional covariance of $\zeta_{iw}(t)$ and $\zeta_{iw'}(t')$ given the cell is $\sum_j\int_0^\tau y_{kr}(v)e^w_{jkr}(v;t)e^{w'}_{jkr}(v;t')\lambda_{jkr}(v)\dd v$. The conditional means are zero, and averaging over the cells, which have probabilities $\rho_rp_{kr}$, gives $\sigma_{ww'}(t,t')$. In (iii), $S_{W_i}(t)-S_T(t)$ is a function of $W_i$, so it is uncorrelated with the $\zeta_{iw}$, and its covariance function is the last sum in (iv).
\end{proof}

\begin{corollary}[Variance estimation in the stratified model]\label{cor:stratavar}
Under the conditions of Theorem~\ref{thm:stratanormal}, define $\widehat b_{kw}$, $\bar b_{nw}$ and $\widehat\Gamma_{kw}$ as in Corollary~\ref{cor:var} from the data of stratum $w$ and the common $\widehat\beta$, let $S^{(0)}_{n,w}(s;\psi)=n_w^{-1}\sum_kR_{kw}(s)\exp\{\psi(\hG_{kw}(s-))\}$ be the analogue of $S_n^{(0)}$ for the $n_w$ subjects of stratum $w$, and let
\begin{gather*}
 \widehat\Sigma=\frac1n\sum_{w,k}\int_0^\tau\{\widehat b_{kw}-\bar b_{nw}\}\otw\dd N_{1kw},\\
 \widehat\Omega=\frac1n\sum_{w,k}\Bigl[\int_0^\tau\{\widehat b_{kw}-\bar b_{nw}+\widehat\Gamma_{kw}\}\otw\dd N_{1kw}+\int_0^\tau\widehat\Gamma_{kw}\otw\dd N_{2kw}\Bigr].
\end{gather*}
Then $\widehat\Sigma\to\Sigma$ and $\widehat\Omega\to\Omega$ in probability. For fixed $t,t'$, replacing in $\sigma_{ww'}(t,t')$ and in the covariances of Theorem~\ref{thm:stratanormal}(iv) the functions $S_w$, $\psi_0$, $s^{(0)}_r$, $a_r\dd s$, $\rho_r$ and $\rho_rp_{kr}y_{kr}\lambda_{jkr}\dd v$ by $\hS_T(\cdot\mid w)$, $\widehat\psi$, $S^{(0)}_{n,r}(\cdot;\widehat\psi)$, $\mathrm d\hA_r$, $n_r/n$ and $\mathrm dN_{jkr}/n$ gives consistent estimators.
\end{corollary}

\begin{proof}[Proof of Corollary~\ref{cor:stratavar}]
Write $\widehat\Sigma=\sum_w(n_w/n)\widehat\Sigma_w$ and $\widehat\Omega=\sum_w(n_w/n)\widehat\Omega_w$, where $\widehat\Sigma_w$ and $\widehat\Omega_w$ are the estimators of Corollary~\ref{cor:var} in stratum $w$, with $n_w$ in place of $n$ and the common $\widehat\beta$. The proof of Corollary~\ref{cor:var} uses $\widehat\beta$ only through its consistency, so $\widehat\Sigma_w\to\Sigma_w$, $\widehat\Omega_w\to\Omega_w$ and $\sup_v|\widehat\Gamma_{kw}(v)-\Gamma_{kw}(v)|\to0$ in probability, and the first claim follows from $n_w/n\to\rho_w$. For the covariances, the fitted versions of $f_w$, $d_w$, $\Xi_{kr}(\cdot;t)$, $e^w_{1kr}(\cdot;t)$ and $e^w_{2kr}(\cdot;t)$ converge uniformly in $v$ for fixed $t$, as in the last part of that proof, and $N_{jkr}/n$ converges uniformly to $\rho_rp_{kr}\int_0^\cdot y_{kr}\lambda_{jkr}\dd v$. The integrals of the fitted kernels against $\mathrm dN_{jkr}/n$ therefore converge to the integrals in $\sigma_{ww'}(t,t')$. The last sum in (iv) is a continuous function of $\widehat\rho_w$ and $\hS_T(t\mid w)$.
\end{proof}

\section{Additional simulation results}
\label{app:sim}
\emph{Estimators.} The six estimators compared in Section~\ref{sec:simulation} are the following.
\begin{enumerate}[label=(\roman*),nosep]
\item Kaplan--Meier (KM), which treats $C$ as independent censoring.
\item The proposed estimator \eqref{eq:avg}, the average over $2,\dots,6$ knots.
\item The Clayton fit \eqref{eq:claytoncox}, the proposed estimator with two knots.
\item A fully parametric fit (Param.) in the spirit of \citet{czado2023}: maximum likelihood with Weibull margins for $T$ and $C$, the log-scale of $C$ depending on $Z$, and a Clayton, Frank or Gumbel copula chosen by the likelihood. With Weibull margins it is correctly specified in every scenario.
\item The semiparametric estimator of \citet{deresa2024} (Semipar.): a Cox model for $T$ given $Z$, a Weibull model for $C$ given $Z$ and a Frank, Gumbel or Gaussian copula chosen by the pseudo-likelihood, fitted with the authors' R package \texttt{SemiPar.depCens}; $S_T$ is the average of the fitted conditional survival functions over the sample. In this model the copula links the distribution functions of $T$ and $C$, while in ours it links the survival functions. The two coincide for the Frank and Gaussian copulas, which are radially symmetric, but the Clayton and Gumbel copulas of the survival functions are not among its families, so these scenarios show the cost of a wrong copula family for this estimator, not a failure of its theory.
\item The neural estimator DCSurvival of \citet{zhang2024} (Neural), in which the Archimedean generator \citep{ling2020} and the two margins are neural networks fitted by maximum likelihood. We use the authors' code and training settings, with early stopping on a 20\% validation split, and make two changes: administratively censored observations contribute the joint survival function, and the network for $T$ receives a constant input, which imposes the exclusion restriction.
\end{enumerate}
Estimators (v) and (vi) are run on the first 200 and 100 data sets of each scenario with $n\in\{500,2000\}$; one fit of (vi) takes about 4 minutes at $n=500$ and 90 minutes at $n=2000$ on one core, against 0.01 to 0.09 seconds for the proposed estimator.

\begin{table}[!htbp]\centering\small
\caption{Four groups: largest absolute bias and RMSE of estimators of $S_T$ ($\times100$), Kendall's $\tau_K=0.5$ under dependence. Semipar.: \citet{deresa2024}; Neural: DCSurvival \citep{zhang2024}. First 200 data sets of each scenario (first 100 for the neural estimator); the bias is the largest in absolute value over $t\in\{0.25,0.5,0.75,1\}$ and RMSE is averaged over the same times.}\label{tab:simcomp}
\setlength{\tabcolsep}{4pt}\resizebox{\textwidth}{!}{%
\begin{tabular}{lr rrrrrr rrrrrr}
\toprule
 & & \multicolumn{6}{c}{Largest absolute bias ($\times100$)} & \multicolumn{6}{c}{RMSE ($\times100$)}\\
\cmidrule(lr){3-8}\cmidrule(lr){9-14}
Case & $n$ & KM & Proposed & Clayton & Param. & Semipar. & Neural & KM & Proposed & Clayton & Param. & Semipar. & Neural\\
\midrule
\multicolumn{14}{l}{\emph{Weibull margins}}\\
Independence & 500 & 0.2 & 0.7 & 0.3 & 1.2 & 6.0 & 15.5 & 2.8 & 3.8 & 3.7 & 3.8 & 10.2 & 9.4\\
 & 2000 & 0.1 & 0.2 & 0.1 & 0.4 & 1.3 & 6.6 & 1.4 & 1.8 & 1.7 & 1.7 & 4.9 & 4.7\\
\midrule
Clayton & 500 & 13.4 & 1.4 & 1.6 & 0.2 & 8.8 & 9.2 & 9.4 & 3.7 & 3.7 & 2.3 & 9.2 & 7.6\\
 & 2000 & 13.4 & 0.3 & 0.4 & 0.0 & 7.6 & 10.1 & 9.2 & 1.9 & 1.8 & 1.2 & 7.7 & 7.3\\
\midrule
Frank & 500 & 11.9 & 1.6 & 3.3 & 0.5 & 5.1 & 10.5 & 9.4 & 3.7 & 4.1 & 2.7 & 7.9 & 8.0\\
 & 2000 & 12.2 & 1.2 & 3.1 & 0.0 & 1.8 & 9.5 & 9.3 & 2.1 & 2.8 & 1.2 & 3.7 & 7.4\\
\midrule
Gumbel & 500 & 11.0 & 2.0 & 4.3 & 0.5 & 12.1 & 11.0 & 9.1 & 3.7 & 4.6 & 2.7 & 11.2 & 8.2\\
 & 2000 & 10.9 & 0.8 & 4.4 & 0.2 & 14.7 & 8.9 & 8.8 & 1.9 & 3.5 & 1.2 & 11.0 & 7.2\\
\midrule
\multicolumn{14}{l}{\emph{Log-normal $T$, log-logistic $C$}}\\
Independence & 500 & 0.3 & 1.2 & 0.4 & 4.6 & 9.8 & 18.7 & 2.8 & 4.4 & 4.1 & 3.7 & 9.3 & 11.5\\
 & 2000 & 0.1 & 0.4 & 0.1 & 4.2 & 8.1 & 4.5 & 1.4 & 2.4 & 2.1 & 2.6 & 6.2 & 3.6\\
\midrule
Clayton & 500 & 14.1 & 2.3 & 2.5 & 6.5 & 4.3 & 10.0 & 9.9 & 4.3 & 4.1 & 5.3 & 4.7 & 8.0\\
 & 2000 & 13.9 & 0.4 & 0.3 & 6.6 & 3.3 & 10.9 & 9.7 & 2.1 & 1.9 & 4.9 & 2.9 & 7.7\\
\midrule
Frank & 500 & 13.2 & 3.5 & 4.8 & 8.2 & 4.3 & 11.4 & 10.3 & 4.7 & 5.3 & 6.7 & 5.5 & 9.0\\
 & 2000 & 13.0 & 2.0 & 4.3 & 9.0 & 2.7 & 10.1 & 10.0 & 2.7 & 3.5 & 6.7 & 3.2 & 8.1\\
\midrule
Gumbel & 500 & 12.1 & 4.2 & 6.5 & 10.1 & 2.9 & 12.1 & 10.3 & 5.2 & 6.0 & 8.3 & 5.1 & 9.2\\
 & 2000 & 11.9 & 2.6 & 6.1 & 11.5 & 1.9 & 9.6 & 10.0 & 3.0 & 4.7 & 8.7 & 2.9 & 8.2\\
\bottomrule
\end{tabular}}
\end{table}

\emph{Main design: detailed results.} Table~\ref{tab:simcomp} compares the six estimators at $n=500$ and $2000$, on 200 data sets, and Tables~\ref{tab:simmain} and \ref{tab:simweak} report the first four at the same sample sizes on 1000 data sets. The statements below that involve $n=1000$ or $n=4000$ are computed from the same runs with 1000 replications, which are not tabulated; they are in the files \texttt{sim\_main\_summary.csv} and \texttt{sim\_lnorm\_summary.csv} that accompany the paper, and are shown in Figure~\ref{fig:simrmse}.

\emph{Kaplan--Meier.} Under dependence its bias is between 0.07 and 0.14 and does not decrease with $n$; its sign follows the sign of the dependence.

\emph{Proposed estimator.} Its largest bias over the four time points is at most 0.033 at $n=500$ and 0.019 at $n=4000$ with Weibull margins, and at most 0.047 and 0.030 with log-normal margins. The largest values are under negative Frank dependence, where the Clayton fit still has a mean weight of 0.56 at $n=4000$, so that the average is slow to leave it; in the other scenarios the largest bias at $n=4000$ is at most 0.006 with Weibull margins and at most 0.023 with log-normal margins, the latter under the Gumbel copula.

\emph{Against the Clayton fit.} When the copula is Clayton or independence the proposed estimator has an RMSE 2\% to 6\% larger; the mean weight of the Clayton fit is then between 0.63 and 0.75. Under the Frank and Gumbel copulas the Clayton fit has a bias of 0.03 to 0.04 that does not vanish, and at $n=4000$ the RMSE of the proposed estimator is 40\% lower under the Frank copula, 58\% lower under the Gumbel copula and 17\% lower under negative Frank dependence; the mean weight of the Clayton fit falls to 0.09 and 0.00 under the first two and is still 0.56 under the third. With log-normal margins the proposed estimator pays 4\% to 16\% in RMSE under the Clayton copula and independence, and the Clayton fit has 1.6 and 2.0 times its RMSE at $n=4000$ under the Frank and Gumbel copulas. Table~\ref{tab:simsens} compares the average with the selection of a single number of knots and with a roughness penalty.

\emph{Against the parametric fit.} With Weibull margins the parametric fit is correctly specified and is the most efficient estimator. The RMSE of the proposed estimator is 1.4 to 1.7 times that of the parametric fit under positive dependence and 1.0 to 1.1 times under independence: this is the price of leaving both margins and the generator unspecified. With log-normal margins the parametric fit has a bias of 0.04 to 0.12 that does not decrease with $n$, even under independence, and its RMSE stays flat while that of the proposed estimator falls (Figure~\ref{fig:simrmse}, bottom row). At $n=500$ the parametric fit is still better under independence and weak Clayton dependence, but at $n=4000$ the RMSE of the parametric fit is 3.2 to 3.9 times that of the proposed estimator under dependence with $\tau_K=0.5$, 1.9 and 2.5 times under the weaker Clayton and negative Frank dependence, and 1.4 times under independence. Table~\ref{tab:simrobust} below reports a third case, a bimodal mixture of Weibull distributions for $T$, with the same conclusion.

\emph{Against the semiparametric and neural fits.} The semiparametric estimator is nearly unbiased when its copula family and its model for $C$ are right, with a larger RMSE than the proposed one. Under the Frank copula it selects the Frank family in 92.5\% of the data sets at $n=2000$, with a bias of 0.018 and an RMSE of 3.7 against 2.1. With Weibull margins and the Clayton and Gumbel copulas it selects a wrong family, and its bias is between 0.08 and 0.15. Under independence it is nearly unbiased at $n=2000$, but its RMSE is 2.7 times that of the proposed estimator. With log-normal margins its Weibull model for $C$ is wrong, and the picture changes. Under independence it selects the Gumbel family in 96.5\% of the data sets at $n=2000$ and has a bias of 0.08, with an RMSE of 6.2 against 2.4. Under dependence it does better than with Weibull margins: at $n=2000$ its bias is between 0.019 and 0.033 and its RMSE between 2.9 and 3.2, against 2.1 to 3.0 for the proposed estimator. Its error thus depends on how the misspecified margin and the copula family interact, and is hard to predict from either alone. The neural estimator is biased in every scenario. With Weibull margins its largest bias is between 0.07 and 0.16, including under independence. With log-normal margins, under independence its largest bias falls from 0.19 at $n=500$ to 0.045 at $n=2000$, against 0.004 for the proposed estimator. Under dependence, with either kind of margins, its bias stays between 0.09 and 0.12 from $n=500$ to $n=2000$, and its RMSE is close to that of Kaplan--Meier. Training for 2000 epochs without early stopping did not reduce the bias in six data sets under independence at $n=500$. With one categorical excluded covariate the identifying information lies in how the cause-specific hazards differ across a few cells, and the implementation and training configuration used here, in which the generator and both margins are neural networks, did not recover it at these sample sizes.

\emph{Cost under independence.} Under independent censoring Kaplan--Meier is efficient, and the RMSE of the proposed estimator is 1.4 to 1.5 times that of Kaplan--Meier with Weibull margins and 1.6 to 1.8 times with log-normal margins. The Clayton fit, with a single dependence parameter, already has 1.3 to 1.6 times, so most of the price is that of not assuming independence.

\begin{figure}[!htbp]
\centering\includegraphics[width=\textwidth]{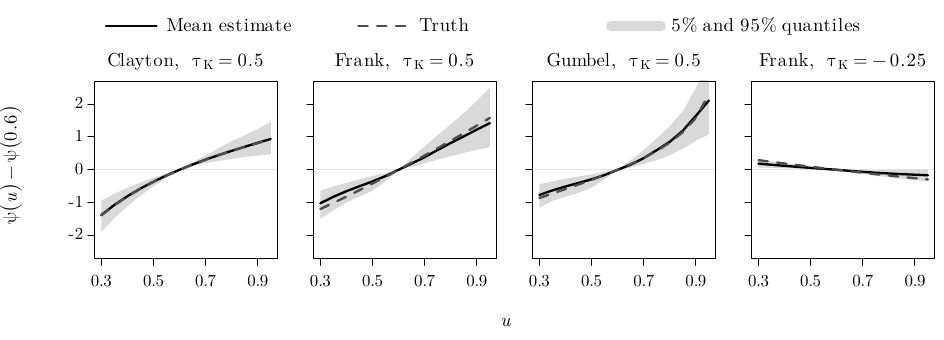}
\caption{Estimated link $\widehat\psi(u)-\widehat\psi(0.6)$ with four groups and $n=2000$: mean over 1000 replications (solid), pointwise 5\% and 95\% quantiles (grey) and truth (dashed).}\label{fig:simpsi}
\end{figure}

\begin{table}[!htbp]\centering\small
\caption{Four groups. Coverage of nominal 95\% percentile bootstrap intervals for $S_T(t)$, for the proposed estimator and for the Clayton fit, and ratio of the mean bootstrap standard error to the Monte Carlo standard deviation for the proposed estimator. 1000 replications, 300 bootstrap samples.}\label{tab:simbootmain}
\setlength{\tabcolsep}{4pt}\resizebox{\textwidth}{!}{%
\begin{tabular}{lr rrrr rrrr rrrr}
\toprule
 & & \multicolumn{4}{c}{Coverage, proposed} & \multicolumn{4}{c}{SE ratio, proposed} & \multicolumn{4}{c}{Coverage, Clayton}\\
\cmidrule(lr){3-6}\cmidrule(lr){7-10}\cmidrule(lr){11-14}
Dependence & $n$ & 0.25 & 0.5 & 0.75 & 1 & 0.25 & 0.5 & 0.75 & 1 & 0.25 & 0.5 & 0.75 & 1\\
\midrule
Independence & 500 & 0.960 & 0.957 & 0.951 & 0.947 & 1.14 & 1.06 & 1.04 & 0.99 & 0.945 & 0.948 & 0.945 & 0.952\\
 & 2000 & 0.949 & 0.942 & 0.943 & 0.930 & 1.15 & 1.07 & 1.06 & 0.98 & 0.942 & 0.940 & 0.936 & 0.931\\
Clayton, $\tau_K=0.5$ & 500 & 0.967 & 0.958 & 0.945 & 0.944 & 1.07 & 1.02 & 1.00 & 1.01 & 0.938 & 0.941 & 0.939 & 0.932\\
 & 2000 & 0.950 & 0.957 & 0.950 & 0.942 & 1.15 & 1.07 & 1.05 & 1.02 & 0.941 & 0.933 & 0.949 & 0.936\\
Frank, $\tau_K=0.5$ & 500 & 0.946 & 0.917 & 0.929 & 0.929 & 0.99 & 0.97 & 0.99 & 0.99 & 0.823 & 0.753 & 0.866 & 0.923\\
 & 2000 & 0.954 & 0.950 & 0.933 & 0.932 & 1.02 & 0.98 & 1.00 & 1.00 & 0.611 & 0.481 & 0.747 & 0.935\\
Gumbel, $\tau_K=0.5$ & 500 & 0.855 & 0.916 & 0.925 & 0.929 & 0.94 & 0.96 & 0.98 & 0.96 & 0.472 & 0.656 & 0.857 & 0.920\\
 & 2000 & 0.914 & 0.938 & 0.939 & 0.920 & 0.93 & 0.99 & 1.00 & 0.98 & 0.033 & 0.247 & 0.751 & 0.922\\
\bottomrule
\end{tabular}}
\end{table}

\emph{Bootstrap intervals.} Table~\ref{tab:simbootmain} reports the coverage of nominal 95\% percentile intervals, with the weights over the number of knots computed again in every resample. The coverage of the proposed estimator is between 0.93 and 0.97 under independence and the Clayton copula and between 0.92 and 0.95 under the Frank copula, and the bootstrap standard error is within 15\% of the Monte Carlo standard deviation. Under the Gumbel copula, where the slope condition fails, the coverage is 0.86 to 0.91 at $t=0.25$, where $u$ is close to one and the Gumbel link diverges, and 0.92 to 0.94 later. The intervals of the Clayton fit are valid when the Clayton model holds and fail when it does not: at $n=2000$ and $t=0.5$ they cover 48\% of the time under the Frank copula and 25\% under the Gumbel copula. This, more than the difference in RMSE, is the case for not fixing the family.

\emph{Other designs.} Besides the four groups of Section~\ref{sec:simulation}, the excluded covariate is a strong binary covariate, $\rho\in\{0.4,2\}$; a weak binary covariate, $\rho\in\{0.7,1.4\}$; or a continuous covariate, $Z\sim U(0,1)$ with $\rho(z)=0.3\times10^{z}$, binned into the default number of quantile bins. Margins, copulas, follow-up and sample sizes are as in the main design. Tables~\ref{tab:simmain} and \ref{tab:simweak} report estimators (i)--(iv) in all four designs.

\begin{table}[!htbp]\centering\small
\caption{Estimation of $S_T$ with a categorical excluded covariate. KM: Kaplan--Meier; Proposed: partial likelihood on the piecewise linear sieve, averaged over the number of knots; Clayton: the same partial likelihood restricted to the Clayton family; Param.: fully parametric maximum likelihood with Weibull margins and a Clayton, Frank or Gumbel copula selected by likelihood, in the spirit of \citet{czado2023}. The bias is the largest in absolute value over $t\in\{0.25,0.5,0.75,1\}$; RMSE is the root of the mean squared error averaged over the same times. 1000 replications.}\label{tab:simmain}
\setlength{\tabcolsep}{4pt}\resizebox{\textwidth}{!}{%
\begin{tabular}{llr rrrr rrrr}
\toprule
 & & & \multicolumn{4}{c}{Largest absolute bias ($\times100$)} & \multicolumn{4}{c}{RMSE ($\times100$)}\\
\cmidrule(lr){4-7}\cmidrule(lr){8-11}
Design & Dependence & $n$ & KM & Proposed & Clayton & Param. & KM & Proposed & Clayton & Param.\\
\midrule
Binary, strong & Independence & 500 & 0.1 & 0.9 & 0.3 & 1.1 & 2.6 & 3.8 & 3.6 & 3.6\\
 &  & 2000 & 0.1 & 0.1 & 0.1 & 0.4 & 1.4 & 1.9 & 1.7 & 1.8\\
 & Clayton, $\tau_K=0.25$ & 500 & 7.1 & 0.7 & 0.2 & 0.6 & 5.2 & 3.9 & 3.7 & 2.7\\
 &  & 2000 & 7.2 & 0.1 & 0.1 & 0.1 & 4.8 & 2.0 & 1.9 & 1.3\\
 & Clayton, $\tau_K=0.5$ & 500 & 13.1 & 0.5 & 0.2 & 0.3 & 9.1 & 3.7 & 3.6 & 2.4\\
 &  & 2000 & 13.1 & 0.1 & 0.1 & 0.1 & 8.9 & 1.8 & 1.7 & 1.1\\
 & Frank, $\tau_K=0.5$ & 500 & 11.8 & 1.0 & 2.8 & 0.2 & 9.3 & 3.6 & 4.0 & 2.4\\
 &  & 2000 & 11.8 & 0.7 & 3.0 & 0.0 & 9.0 & 2.0 & 2.6 & 1.2\\
 & Gumbel, $\tau_K=0.5$ & 500 & 10.4 & 0.9 & 3.9 & 0.4 & 8.7 & 3.5 & 4.3 & 2.7\\
 &  & 2000 & 10.3 & 0.4 & 4.0 & 0.1 & 8.4 & 1.8 & 3.2 & 1.3\\
 & Frank, $\tau_K=-0.25$ & 500 & 7.0 & 3.0 & 3.0 & 1.3 & 5.6 & 4.2 & 4.0 & 3.7\\
 &  & 2000 & 7.0 & 2.1 & 2.8 & 1.0 & 5.1 & 2.4 & 2.7 & 2.1\\
\midrule
Four groups & Independence & 500 & 0.1 & 0.7 & 0.4 & 1.0 & 2.7 & 3.7 & 3.6 & 3.8\\
 &  & 2000 & 0.1 & 0.2 & 0.1 & 0.5 & 1.3 & 1.9 & 1.8 & 1.9\\
 & Clayton, $\tau_K=0.25$ & 500 & 7.4 & 0.4 & 0.5 & 0.6 & 5.5 & 3.8 & 3.7 & 2.8\\
 &  & 2000 & 7.5 & 0.1 & 0.2 & 0.1 & 5.0 & 2.0 & 1.8 & 1.3\\
 & Clayton, $\tau_K=0.5$ & 500 & 13.4 & 1.2 & 1.4 & 0.2 & 9.4 & 3.6 & 3.6 & 2.3\\
 &  & 2000 & 13.4 & 0.3 & 0.3 & 0.0 & 9.1 & 2.0 & 1.9 & 1.2\\
 & Frank, $\tau_K=0.5$ & 500 & 12.1 & 2.0 & 3.4 & 0.2 & 9.5 & 3.8 & 4.3 & 2.5\\
 &  & 2000 & 12.2 & 1.1 & 3.1 & 0.1 & 9.3 & 2.1 & 2.8 & 1.3\\
 & Gumbel, $\tau_K=0.5$ & 500 & 10.8 & 1.7 & 4.3 & 0.4 & 9.0 & 3.8 & 4.7 & 2.8\\
 &  & 2000 & 10.8 & 0.7 & 4.2 & 0.1 & 8.7 & 1.9 & 3.4 & 1.4\\
 & Frank, $\tau_K=-0.25$ & 500 & 7.3 & 3.3 & 3.3 & 0.9 & 5.9 & 4.4 & 4.3 & 3.8\\
 &  & 2000 & 7.3 & 2.3 & 3.0 & 0.2 & 5.3 & 2.6 & 2.8 & 1.7\\
\bottomrule
\end{tabular}}
\end{table}

\begin{table}[!htbp]\centering\small
\caption{Estimation of $S_T$ with a weak binary covariate and with a continuous covariate (quantile bins). KM: Kaplan--Meier; Proposed: partial likelihood on the piecewise linear sieve, averaged over the number of knots; Clayton: the same partial likelihood restricted to the Clayton family; Param.: fully parametric maximum likelihood with Weibull margins and a Clayton, Frank or Gumbel copula selected by likelihood, in the spirit of \citet{czado2023}. The bias is the largest in absolute value over $t\in\{0.25,0.5,0.75,1\}$; RMSE is the root of the mean squared error averaged over the same times. 1000 replications.}\label{tab:simweak}
\setlength{\tabcolsep}{4pt}\resizebox{\textwidth}{!}{%
\begin{tabular}{llr rrrr rrrr}
\toprule
 & & & \multicolumn{4}{c}{Largest absolute bias ($\times100$)} & \multicolumn{4}{c}{RMSE ($\times100$)}\\
\cmidrule(lr){4-7}\cmidrule(lr){8-11}
Design & Dependence & $n$ & KM & Proposed & Clayton & Param. & KM & Proposed & Clayton & Param.\\
\midrule
Binary, weak & Independence & 500 & 0.0 & 2.8 & 1.3 & 3.2 & 2.6 & 6.5 & 6.0 & 5.9\\
 &  & 2000 & 0.0 & 0.7 & 0.3 & 1.4 & 1.4 & 3.4 & 3.2 & 3.0\\
 & Clayton, $\tau_K=0.25$ & 500 & 8.1 & 1.9 & 0.6 & 1.1 & 5.7 & 6.1 & 5.9 & 4.3\\
 &  & 2000 & 8.1 & 0.7 & 0.3 & 0.2 & 5.2 & 3.3 & 3.2 & 1.9\\
 & Clayton, $\tau_K=0.5$ & 500 & 15.0 & 1.2 & 0.8 & 0.3 & 10.0 & 5.3 & 5.2 & 2.9\\
 &  & 2000 & 15.0 & 0.3 & 0.3 & 0.1 & 9.7 & 2.9 & 2.7 & 1.3\\
 & Frank, $\tau_K=0.5$ & 500 & 13.8 & 1.2 & 2.8 & 0.4 & 10.1 & 5.0 & 5.6 & 3.3\\
 &  & 2000 & 13.9 & 1.4 & 3.1 & 0.1 & 10.0 & 3.0 & 3.4 & 1.6\\
 & Gumbel, $\tau_K=0.5$ & 500 & 12.2 & 1.4 & 4.1 & 0.7 & 9.5 & 5.0 & 5.8 & 4.3\\
 &  & 2000 & 12.1 & 1.2 & 4.4 & 0.2 & 9.2 & 2.9 & 4.0 & 2.2\\
 & Frank, $\tau_K=-0.25$ & 500 & 8.8 & 5.7 & 4.7 & 5.4 & 6.5 & 7.4 & 6.8 & 7.1\\
 &  & 2000 & 8.6 & 3.6 & 3.7 & 2.6 & 5.9 & 4.1 & 4.0 & 3.8\\
\midrule
Continuous & Independence & 500 & 0.1 & 1.1 & 0.7 & 1.3 & 2.7 & 4.1 & 3.9 & 4.2\\
 &  & 2000 & 0.1 & 0.2 & 0.1 & 0.5 & 1.3 & 2.1 & 2.0 & 2.0\\
 & Clayton, $\tau_K=0.25$ & 500 & 7.4 & 1.0 & 1.2 & 0.7 & 5.4 & 4.0 & 3.9 & 2.8\\
 &  & 2000 & 7.6 & 0.6 & 0.7 & 0.0 & 5.0 & 2.2 & 2.1 & 1.4\\
 & Clayton, $\tau_K=0.5$ & 500 & 13.6 & 2.0 & 2.2 & 0.2 & 9.4 & 3.9 & 3.9 & 2.3\\
 &  & 2000 & 13.8 & 1.0 & 1.0 & 0.0 & 9.2 & 2.1 & 2.0 & 1.1\\
 & Frank, $\tau_K=0.5$ & 500 & 12.7 & 3.0 & 4.0 & 0.1 & 9.7 & 4.4 & 4.9 & 2.7\\
 &  & 2000 & 12.5 & 2.0 & 3.5 & 0.1 & 9.3 & 2.5 & 3.2 & 1.3\\
 & Gumbel, $\tau_K=0.5$ & 500 & 11.1 & 2.5 & 4.6 & 0.4 & 9.0 & 4.3 & 5.0 & 3.0\\
 &  & 2000 & 11.0 & 1.4 & 4.5 & 0.1 & 8.7 & 2.3 & 3.7 & 1.4\\
 & Frank, $\tau_K=-0.25$ & 500 & 7.6 & 3.9 & 3.8 & 1.5 & 5.9 & 5.0 & 4.8 & 4.3\\
 &  & 2000 & 7.7 & 2.8 & 3.3 & 0.6 & 5.5 & 2.9 & 3.1 & 2.0\\
\bottomrule
\end{tabular}}
\end{table}

\emph{Strength of the covariate.} The largest absolute bias of the proposed estimator over the four time points and all scenarios is 0.057 at $n=500$ and 0.031 at $n=4000$, both with the weak binary covariate under negative Frank dependence; without that design the figures are 0.039 and 0.024. The strength of the excluded covariate is what matters most: the weak design more than halves the spread of the censoring rates and multiplies the RMSE of the proposed estimator by 1.4 to 1.8 relative to the strong binary covariate. With the strong binary and continuous covariates the comparisons with the Clayton and parametric fits are as for four groups; with the weak binary covariate every estimator that allows for dependence pays more, and the RMSE of the proposed estimator is up to 2.3 times that of the parametric fit and 2.4 to 2.6 times that of Kaplan--Meier under independence.

\emph{Link and generator.} Figure~\ref{fig:simpsi} shows that the estimated link recovers the shape of the true one in the four dependent scenarios, including the downward slope under negative dependence; the mean estimate is slightly flattened towards a straight line in $\log u$ near $u=1$ for the Frank and Gumbel copulas, where the sieve has few knots. Table~\ref{tab:simgen} reports an integrated error for the generator. For the proposed estimator it decreases with $n$ in every scenario. For the Clayton fit it levels off under the Frank and Gumbel copulas: between 4.1 and 5.2 at $n=4000$, against 1.3 to 3.2 for the proposed estimator.

\begin{table}[!htbp]\centering\small
\caption{Generator error $\int_{0.3}^1|\widehat\phi-\phi_0|\dd u/0.7$ with both generators scaled to $\phi(0.3)=1$ ($\times100$), for the proposed estimator and for the Clayton fit.}\label{tab:simgen}
\begin{tabular}{ll rrrr rrrr}
\toprule
 & & \multicolumn{4}{c}{Proposed} & \multicolumn{4}{c}{Clayton}\\
\cmidrule(lr){3-6}\cmidrule(lr){7-10}
Design & Dependence & 500 & 1000 & 2000 & 4000 & 500 & 1000 & 2000 & 4000\\
\midrule
Binary, strong & Independence & 2.8 & 1.8 & 1.2 & 0.9 & 2.1 & 1.4 & 1.0 & 0.7\\
 & Clayton, $\tau_K=0.25$ & 3.7 & 2.6 & 1.8 & 1.3 & 3.3 & 2.3 & 1.6 & 1.1\\
 & Clayton, $\tau_K=0.5$ & 4.4 & 3.1 & 2.1 & 1.5 & 4.3 & 3.0 & 2.1 & 1.4\\
 & Frank, $\tau_K=0.5$ & 4.2 & 3.2 & 2.6 & 1.9 & 5.4 & 4.5 & 4.3 & 4.1\\
 & Gumbel, $\tau_K=0.5$ & 3.6 & 2.5 & 1.9 & 1.3 & 5.4 & 4.9 & 4.8 & 4.6\\
 & Frank, $\tau_K=-0.25$ & 3.0 & 2.5 & 2.2 & 1.9 & 2.9 & 2.9 & 2.8 & 2.8\\
\midrule
Binary, weak & Independence & 6.0 & 3.8 & 2.6 & 1.9 & 4.5 & 3.0 & 2.1 & 1.5\\
 & Clayton, $\tau_K=0.25$ & 7.3 & 5.1 & 3.7 & 2.6 & 6.6 & 4.7 & 3.4 & 2.3\\
 & Clayton, $\tau_K=0.5$ & 7.4 & 5.6 & 4.2 & 3.1 & 7.4 & 5.5 & 4.0 & 3.0\\
 & Frank, $\tau_K=0.5$ & 6.8 & 5.2 & 4.2 & 3.2 & 7.8 & 6.0 & 5.0 & 4.3\\
 & Gumbel, $\tau_K=0.5$ & 6.6 & 5.2 & 3.7 & 2.7 & 7.8 & 6.7 & 5.5 & 5.1\\
 & Frank, $\tau_K=-0.25$ & 5.8 & 4.3 & 3.2 & 2.6 & 4.4 & 3.7 & 3.1 & 2.9\\
\midrule
Four groups & Independence & 2.5 & 1.9 & 1.3 & 0.9 & 2.1 & 1.5 & 1.0 & 0.7\\
 & Clayton, $\tau_K=0.25$ & 3.4 & 2.4 & 1.7 & 1.3 & 3.1 & 2.2 & 1.5 & 1.1\\
 & Clayton, $\tau_K=0.5$ & 4.4 & 3.3 & 2.3 & 1.7 & 4.3 & 3.2 & 2.2 & 1.7\\
 & Frank, $\tau_K=0.5$ & 4.9 & 3.9 & 2.9 & 2.1 & 6.1 & 5.1 & 4.5 & 4.2\\
 & Gumbel, $\tau_K=0.5$ & 4.2 & 3.1 & 2.1 & 1.5 & 6.0 & 5.4 & 4.9 & 4.7\\
 & Frank, $\tau_K=-0.25$ & 3.1 & 2.4 & 2.2 & 1.9 & 3.1 & 2.8 & 2.8 & 2.8\\
\midrule
Continuous & Independence & 3.0 & 2.1 & 1.5 & 1.1 & 2.5 & 1.7 & 1.2 & 0.8\\
 & Clayton, $\tau_K=0.25$ & 3.9 & 2.8 & 2.0 & 1.5 & 3.5 & 2.6 & 1.9 & 1.4\\
 & Clayton, $\tau_K=0.5$ & 4.9 & 3.9 & 2.9 & 1.9 & 5.0 & 3.8 & 2.8 & 1.9\\
 & Frank, $\tau_K=0.5$ & 5.9 & 4.9 & 3.9 & 3.1 & 7.0 & 6.2 & 5.5 & 5.1\\
 & Gumbel, $\tau_K=0.5$ & 5.2 & 4.0 & 2.9 & 1.9 & 6.8 & 6.1 & 5.6 & 5.2\\
 & Frank, $\tau_K=-0.25$ & 3.7 & 2.9 & 2.4 & 2.1 & 3.5 & 3.1 & 3.0 & 2.8\\
\bottomrule
\end{tabular}
\end{table}

\emph{Tests of independent censoring.} Table~\ref{tab:simtest} gives the rejection rates of the two tests of Section~\ref{sec:estimation}. Both hold their level (rejection rates between 0.04 and 0.06 under independence). Neither dominates. With four groups and with the continuous covariate, where the log-rank test spreads its power over several degrees of freedom, the one-degree-of-freedom likelihood ratio test is more powerful under the Clayton and Frank copulas (for instance 0.48 against 0.28 for Clayton with $\tau_K=0.25$, four groups and $n=500$) and less powerful under the Gumbel copula. With a binary covariate both tests have one degree of freedom; they are close for the strong covariate and the log-rank test is the more powerful for the weak one in all cases but one.

\begin{table}[!htbp]\centering\small
\caption{Rejection rates of two 5\% tests of independent censoring: the log-rank test of Corollary~\ref{cor:logrank} across cells, and the one-degree-of-freedom likelihood ratio test of $\theta=0$ in the Clayton working model \eqref{eq:claytoncox}.}\label{tab:simtest}
\begin{tabular}{ll rrrr rrrr}
\toprule
 & & \multicolumn{4}{c}{Log-rank across cells} & \multicolumn{4}{c}{Likelihood ratio, Clayton}\\
\cmidrule(lr){3-6}\cmidrule(lr){7-10}
Design & Dependence & 500 & 1000 & 2000 & 4000 & 500 & 1000 & 2000 & 4000\\
\midrule
Binary, strong & Independence & 0.04 & 0.04 & 0.04 & 0.04 & 0.05 & 0.04 & 0.05 & 0.04\\
 & Clayton, $\tau_K=0.25$ & 0.46 & 0.77 & 0.96 & 1.00 & 0.49 & 0.78 & 0.96 & 1.00\\
 & Clayton, $\tau_K=0.5$ & 0.98 & 1.00 & 1.00 & 1.00 & 0.98 & 1.00 & 1.00 & 1.00\\
 & Frank, $\tau_K=0.5$ & 0.97 & 1.00 & 1.00 & 1.00 & 0.96 & 1.00 & 1.00 & 1.00\\
 & Gumbel, $\tau_K=0.5$ & 0.98 & 1.00 & 1.00 & 1.00 & 0.91 & 0.99 & 1.00 & 1.00\\
 & Frank, $\tau_K=-0.25$ & 0.27 & 0.44 & 0.74 & 0.96 & 0.24 & 0.41 & 0.71 & 0.94\\
\midrule
Binary, weak & Independence & 0.06 & 0.04 & 0.06 & 0.05 & 0.05 & 0.06 & 0.05 & 0.04\\
 & Clayton, $\tau_K=0.25$ & 0.17 & 0.31 & 0.54 & 0.84 & 0.18 & 0.29 & 0.48 & 0.74\\
 & Clayton, $\tau_K=0.5$ & 0.72 & 0.95 & 1.00 & 1.00 & 0.59 & 0.87 & 0.98 & 1.00\\
 & Frank, $\tau_K=0.5$ & 0.54 & 0.83 & 0.99 & 1.00 & 0.51 & 0.79 & 0.96 & 1.00\\
 & Gumbel, $\tau_K=0.5$ & 0.62 & 0.87 & 1.00 & 1.00 & 0.44 & 0.66 & 0.92 & 0.99\\
 & Frank, $\tau_K=-0.25$ & 0.10 & 0.16 & 0.24 & 0.42 & 0.08 & 0.12 & 0.20 & 0.40\\
\midrule
Four groups & Independence & 0.06 & 0.06 & 0.05 & 0.04 & 0.05 & 0.06 & 0.05 & 0.05\\
 & Clayton, $\tau_K=0.25$ & 0.28 & 0.53 & 0.89 & 0.99 & 0.48 & 0.74 & 0.98 & 1.00\\
 & Clayton, $\tau_K=0.5$ & 0.88 & 1.00 & 1.00 & 1.00 & 0.98 & 1.00 & 1.00 & 1.00\\
 & Frank, $\tau_K=0.5$ & 0.85 & 0.99 & 1.00 & 1.00 & 0.91 & 1.00 & 1.00 & 1.00\\
 & Gumbel, $\tau_K=0.5$ & 0.94 & 1.00 & 1.00 & 1.00 & 0.85 & 0.99 & 1.00 & 1.00\\
 & Frank, $\tau_K=-0.25$ & 0.17 & 0.35 & 0.58 & 0.88 & 0.21 & 0.45 & 0.72 & 0.94\\
\midrule
Continuous & Independence & 0.04 & 0.05 & 0.05 & 0.05 & 0.06 & 0.05 & 0.06 & 0.05\\
 & Clayton, $\tau_K=0.25$ & 0.19 & 0.36 & 0.59 & 0.92 & 0.30 & 0.56 & 0.85 & 0.99\\
 & Clayton, $\tau_K=0.5$ & 0.76 & 0.97 & 1.00 & 1.00 & 0.87 & 0.99 & 1.00 & 1.00\\
 & Frank, $\tau_K=0.5$ & 0.65 & 0.93 & 1.00 & 1.00 & 0.77 & 0.97 & 1.00 & 1.00\\
 & Gumbel, $\tau_K=0.5$ & 0.79 & 0.99 & 1.00 & 1.00 & 0.72 & 0.95 & 1.00 & 1.00\\
 & Frank, $\tau_K=-0.25$ & 0.12 & 0.20 & 0.34 & 0.61 & 0.13 & 0.27 & 0.53 & 0.83\\
\bottomrule
\end{tabular}
\end{table}

\emph{Bootstrap intervals.} Table~\ref{tab:simboot} extends Table~\ref{tab:simbootmain} to the binary and continuous covariates and reports the coverage of nominal 95\% percentile intervals, with the weights computed again in every resample, for $n\in\{500,2000\}$. With the strong binary covariate and with four groups, under independence and under the Clayton copula the coverage of the proposed estimator is between 0.93 and 0.97 at all four time points. Under the Frank copula it is between 0.94 and 0.96 for the binary covariate and between 0.92 and 0.95 for four groups. Under the Gumbel copula it is between 0.92 and 0.96 for $t\ge0.5$ and between 0.86 and 0.94 at $t=0.25$: early times correspond to $u$ close to one, where the Gumbel link diverges and the piecewise linear sieve is biased; this is also the case that Theorem~\ref{thm:categorical} and the consistency result do not cover. For the weak binary covariate the coverage is between 0.92 and 0.98. For the continuous covariate it is 0.95 to 0.97 under independence, 0.91 to 0.97 under the Clayton copula and 0.86 to 0.94 under the Frank copula, with no improvement from $n=500$ to $n=2000$: the bias from binning, discussed in Section~\ref{sec:contz}, is not reflected by the bootstrap. The bootstrap standard error is between 0.91 and 1.37 times the Monte Carlo standard deviation. With the strong binary covariate and with four groups, the intervals of the Clayton fit are valid when the copula is Clayton or independence (0.93 to 0.96) and fail when it is not: at $n=2000$ their coverage at $t=0.5$ is about 0.5 under the Frank copula and 0.25 under the Gumbel copula, and it worsens with $n$. With the continuous covariate their coverage falls to 0.88 even under the Clayton copula, and under the Frank copula at $n=2000$ and $t=0.5$ it is 0.32; with the weak binary covariate it is 0.65.

\begin{table}[!htbp]\centering\small
\caption{Coverage of nominal 95\% percentile bootstrap intervals for $S_T(t)$, for the proposed estimator and for the Clayton fit, and ratio of the mean bootstrap standard error to the Monte Carlo standard deviation for the proposed estimator. 1000 replications, 300 bootstrap samples.}\label{tab:simboot}
\setlength{\tabcolsep}{4pt}\resizebox{\textwidth}{!}{%
\begin{tabular}{llr rrrr rrrr rrrr}
\toprule
 & & & \multicolumn{4}{c}{Coverage, proposed} & \multicolumn{4}{c}{SE ratio, proposed} & \multicolumn{4}{c}{Coverage, Clayton}\\
\cmidrule(lr){4-7}\cmidrule(lr){8-11}\cmidrule(lr){12-15}
Design & Dependence & $n$ & 0.25 & 0.5 & 0.75 & 1 & 0.25 & 0.5 & 0.75 & 1 & 0.25 & 0.5 & 0.75 & 1\\
\midrule
Binary, strong & Independence & 500 & 0.951 & 0.945 & 0.943 & 0.950 & 1.15 & 1.10 & 1.05 & 0.98 & 0.934 & 0.955 & 0.957 & 0.958\\
 &  & 2000 & 0.950 & 0.943 & 0.943 & 0.945 & 1.20 & 1.10 & 1.04 & 1.00 & 0.952 & 0.943 & 0.935 & 0.938\\
 & Clayton, $\tau_K=0.5$ & 500 & 0.952 & 0.955 & 0.944 & 0.944 & 1.08 & 1.04 & 0.98 & 0.97 & 0.934 & 0.937 & 0.940 & 0.941\\
 &  & 2000 & 0.949 & 0.944 & 0.948 & 0.941 & 1.12 & 1.08 & 1.03 & 0.97 & 0.951 & 0.946 & 0.946 & 0.939\\
 & Frank, $\tau_K=0.5$ & 500 & 0.953 & 0.951 & 0.942 & 0.941 & 1.03 & 0.99 & 0.96 & 0.98 & 0.884 & 0.831 & 0.912 & 0.942\\
 &  & 2000 & 0.957 & 0.952 & 0.944 & 0.951 & 1.04 & 0.97 & 1.03 & 1.01 & 0.655 & 0.517 & 0.819 & 0.948\\
 & Gumbel, $\tau_K=0.5$ & 500 & 0.942 & 0.956 & 0.934 & 0.942 & 0.98 & 0.96 & 0.96 & 0.99 & 0.533 & 0.737 & 0.890 & 0.939\\
 &  & 2000 & 0.928 & 0.944 & 0.937 & 0.935 & 0.91 & 0.96 & 0.95 & 0.98 & 0.054 & 0.259 & 0.770 & 0.938\\
\midrule
Four groups & Independence & 500 & 0.960 & 0.957 & 0.951 & 0.947 & 1.14 & 1.06 & 1.04 & 0.99 & 0.945 & 0.948 & 0.945 & 0.952\\
 &  & 2000 & 0.949 & 0.942 & 0.943 & 0.930 & 1.15 & 1.07 & 1.06 & 0.98 & 0.942 & 0.940 & 0.936 & 0.931\\
 & Clayton, $\tau_K=0.5$ & 500 & 0.967 & 0.958 & 0.945 & 0.944 & 1.07 & 1.02 & 1.00 & 1.01 & 0.938 & 0.941 & 0.939 & 0.932\\
 &  & 2000 & 0.950 & 0.957 & 0.950 & 0.942 & 1.15 & 1.07 & 1.05 & 1.02 & 0.941 & 0.933 & 0.949 & 0.936\\
 & Frank, $\tau_K=0.5$ & 500 & 0.946 & 0.917 & 0.929 & 0.929 & 0.99 & 0.97 & 0.99 & 0.99 & 0.823 & 0.753 & 0.866 & 0.923\\
 &  & 2000 & 0.954 & 0.950 & 0.933 & 0.932 & 1.02 & 0.98 & 1.00 & 1.00 & 0.611 & 0.481 & 0.747 & 0.935\\
 & Gumbel, $\tau_K=0.5$ & 500 & 0.855 & 0.916 & 0.925 & 0.929 & 0.94 & 0.96 & 0.98 & 0.96 & 0.472 & 0.656 & 0.857 & 0.920\\
 &  & 2000 & 0.914 & 0.938 & 0.939 & 0.920 & 0.93 & 0.99 & 1.00 & 0.98 & 0.033 & 0.247 & 0.751 & 0.922\\
\midrule
Binary, weak & Independence & 500 & 0.952 & 0.933 & 0.931 & 0.942 & 1.07 & 1.03 & 0.96 & 0.91 & 0.941 & 0.961 & 0.962 & 0.966\\
 &  & 2000 & 0.954 & 0.924 & 0.935 & 0.929 & 1.37 & 1.17 & 1.06 & 0.95 & 0.947 & 0.932 & 0.945 & 0.941\\
 & Clayton, $\tau_K=0.5$ & 500 & 0.975 & 0.984 & 0.982 & 0.969 & 1.06 & 1.02 & 0.98 & 0.99 & 0.951 & 0.969 & 0.965 & 0.966\\
 &  & 2000 & 0.961 & 0.957 & 0.958 & 0.941 & 1.18 & 1.06 & 1.01 & 0.94 & 0.953 & 0.958 & 0.950 & 0.938\\
 & Frank, $\tau_K=0.5$ & 500 & 0.973 & 0.977 & 0.971 & 0.969 & 1.03 & 0.99 & 0.98 & 0.99 & 0.907 & 0.870 & 0.927 & 0.962\\
 &  & 2000 & 0.983 & 0.968 & 0.950 & 0.941 & 1.12 & 0.99 & 1.00 & 0.95 & 0.731 & 0.649 & 0.852 & 0.933\\
\midrule
Continuous & Independence & 500 & 0.957 & 0.958 & 0.966 & 0.970 & 1.10 & 1.06 & 1.01 & 0.94 & 0.938 & 0.948 & 0.956 & 0.966\\
 &  & 2000 & 0.964 & 0.955 & 0.958 & 0.956 & 1.19 & 1.16 & 1.08 & 0.98 & 0.944 & 0.955 & 0.952 & 0.954\\
 & Clayton, $\tau_K=0.5$ & 500 & 0.965 & 0.947 & 0.911 & 0.919 & 1.04 & 1.00 & 0.98 & 1.02 & 0.937 & 0.905 & 0.879 & 0.898\\
 &  & 2000 & 0.967 & 0.949 & 0.930 & 0.912 & 1.12 & 1.08 & 1.07 & 1.03 & 0.937 & 0.899 & 0.904 & 0.897\\
 & Frank, $\tau_K=0.5$ & 500 & 0.935 & 0.904 & 0.890 & 0.918 & 1.02 & 1.03 & 1.05 & 1.06 & 0.813 & 0.682 & 0.791 & 0.907\\
 &  & 2000 & 0.919 & 0.897 & 0.860 & 0.874 & 1.03 & 0.99 & 1.03 & 1.01 & 0.534 & 0.315 & 0.605 & 0.869\\
\bottomrule
\end{tabular}}
\end{table}

\emph{Asymptotic variance.} Table~\ref{tab:simavar} checks Corollary~\ref{cor:var} for the Clayton link, with Weibull margins, a binary or four-valued covariate and $\tau=1.5$. In this experiment the basis is fixed, $b(u)=\log\max(u,g_*)$ with $g_*=10^{-4}$, which is below the smallest $G_k(\tau)$ of the designs, so that Assumption~\ref{ass:fd}(c) holds; the fit and the plug-in variances use this same basis. The mean estimated standard error is compared with the Monte Carlo standard deviation, and the coverage of 95\% Wald intervals is reported. The naive standard error is the one from $\widehat\Sigma^{-1}$ alone. Under dependence it is about one third too small, and under independence the two are close: they are asymptotically equivalent, because then $\Gamma_k=0$ and $\Omega=\Sigma$.

\begin{table}[!htbp]\centering\small
\caption{Clayton link: Monte Carlo standard deviation, mean estimated standard error from Corollary~\ref{cor:var}, and coverage of 95\% Wald intervals, 1000 replications. Naive: standard error from the inverse information, which ignores the estimation of the regressor.}\label{tab:simavar}
\setlength{\tabcolsep}{4pt}\begin{tabular}{llrlrrrrr}
\toprule
Covariate & Copula & $n$ & Quantity & MC sd & Mean se & Naive se & Cov. & Naive cov.\\
\midrule
binary & Clayton & 1000 & $\theta$ & 0.523 & 0.542 & 0.362 & 0.963 & 0.836\\
 &  & 1000 & $S_T(0.5)$ & 0.023 & 0.022 &  & 0.945 & \\
 &  & 1000 & $S_T(1)$ & 0.029 & 0.029 &  & 0.945 & \\
binary & Clayton & 4000 & $\theta$ & 0.257 & 0.258 & 0.176 & 0.954 & 0.820\\
 &  & 4000 & $S_T(0.5)$ & 0.011 & 0.011 &  & 0.960 & \\
 &  & 4000 & $S_T(1)$ & 0.015 & 0.015 &  & 0.949 & \\
binary & independence & 1000 & $\theta$ & 0.159 & 0.155 & 0.153 & 0.942 & 0.943\\
 &  & 1000 & $S_T(0.5)$ & 0.019 & 0.019 &  & 0.939 & \\
 &  & 1000 & $S_T(1)$ & 0.033 & 0.033 &  & 0.933 & \\
binary & independence & 4000 & $\theta$ & 0.073 & 0.074 & 0.074 & 0.947 & 0.945\\
 &  & 4000 & $S_T(0.5)$ & 0.009 & 0.009 &  & 0.952 & \\
 &  & 4000 & $S_T(1)$ & 0.016 & 0.016 &  & 0.952 & \\
four & Clayton & 1000 & $\theta$ & 0.533 & 0.595 & 0.371 & 0.917 & 0.803\\
 &  & 1000 & $S_T(0.5)$ & 0.022 & 0.023 &  & 0.953 & \\
 &  & 1000 & $S_T(1)$ & 0.029 & 0.032 &  & 0.965 & \\
four & Clayton & 4000 & $\theta$ & 0.293 & 0.301 & 0.190 & 0.947 & 0.810\\
 &  & 4000 & $S_T(0.5)$ & 0.011 & 0.012 &  & 0.951 & \\
 &  & 4000 & $S_T(1)$ & 0.016 & 0.016 &  & 0.941 & \\
four & independence & 1000 & $\theta$ & 0.165 & 0.159 & 0.156 & 0.945 & 0.932\\
 &  & 1000 & $S_T(0.5)$ & 0.020 & 0.019 &  & 0.933 & \\
 &  & 1000 & $S_T(1)$ & 0.035 & 0.034 &  & 0.945 & \\
four & independence & 4000 & $\theta$ & 0.079 & 0.075 & 0.075 & 0.942 & 0.940\\
 &  & 4000 & $S_T(0.5)$ & 0.010 & 0.009 &  & 0.948 & \\
 &  & 4000 & $S_T(1)$ & 0.017 & 0.017 &  & 0.943 & \\
\bottomrule
\end{tabular}
\end{table}

\emph{Asymptotic variance in the stratified model.} Table~\ref{tab:simavarstrat} checks Theorem~\ref{thm:stratanormal} and Corollary~\ref{cor:stratavar} for a common Clayton link. There are three strata with proportions $0.5$, $0.3$ and $0.2$; within each stratum the data follow the four-group Weibull design, with all times multiplied by $1$, $0.8$ and $1.25$, so that $S_T(t\mid w)$ differs across strata, and $\tau=1.2$; the basis is the fixed one of Table~\ref{tab:simavar}. Under independence the estimated standard errors agree with the Monte Carlo standard deviations within 5\% and the coverage is between 0.935 and 0.961. Under the Clayton copula with $\tau_K=0.5$ they are 2\% to 8\% larger at $n=6000$, with coverage between 0.936 and 0.962; at $n=1500$, where the smallest stratum has about 300 subjects, $\widehat\theta$ is biased downwards and its interval covers in 86\% of the samples, while the coverage for the survival functions is between 0.916 and 0.947; this is the small-sample behaviour already seen for the four-group design in Table~\ref{tab:simavar}. The estimators of the first two strata, the only pair for which the correlation was computed, are positively correlated, by 0.14 to 0.31, and the formula reproduces this correlation within 0.02.

\begin{table}[!htbp]\centering\small
\caption{Stratified model with a common Clayton link, three strata: Monte Carlo standard deviation, mean estimated standard error from Corollary~\ref{cor:stratavar}, and coverage of 95\% Wald intervals, 1000 replications. Last row of each block: Monte Carlo correlation between the estimators of strata 1 and 2, and mean estimated correlation.}\label{tab:simavarstrat}
\setlength{\tabcolsep}{3pt}\begin{tabular}{ll rrr rrr}
\toprule
 & & \multicolumn{3}{c}{$n=1500$} & \multicolumn{3}{c}{$n=6000$}\\
\cmidrule(lr){3-5}\cmidrule(lr){6-8}
Copula & Quantity & MC & Estimated & Cov. & MC & Estimated & Cov.\\
\midrule
Clayton & $\theta$ & 0.400 & 0.458 & 0.859 & 0.226 & 0.243 & 0.936\\
 & $S_T(0.5\mid 1)$ & 0.0237 & 0.0245 & 0.935 & 0.0118 & 0.0124 & 0.956\\
 & $S_T(1\mid 1)$ & 0.0322 & 0.0340 & 0.942 & 0.0155 & 0.0165 & 0.962\\
 & $S_T(0.5\mid 2)$ & 0.0333 & 0.0350 & 0.937 & 0.0174 & 0.0178 & 0.952\\
 & $S_T(1\mid 2)$ & 0.0374 & 0.0395 & 0.944 & 0.0182 & 0.0190 & 0.952\\
 & $S_T(0.5\mid 3)$ & 0.0289 & 0.0305 & 0.942 & 0.0151 & 0.0155 & 0.953\\
 & $S_T(1\mid 3)$ & 0.0420 & 0.0471 & 0.947 & 0.0226 & 0.0234 & 0.954\\
 & $S_T(0.5)$, standardised & 0.0178 & 0.0193 & 0.921 & 0.0095 & 0.0099 & 0.954\\
 & $S_T(1)$, standardised & 0.0240 & 0.0257 & 0.916 & 0.0117 & 0.0126 & 0.950\\
 & Correlation, strata 1 and 2, $t=1$ & 0.138 & 0.148 &  & 0.180 & 0.163 & \\
independence & $\theta$ & 0.135 & 0.135 & 0.946 & 0.065 & 0.067 & 0.950\\
 & $S_T(0.5\mid 1)$ & 0.0213 & 0.0209 & 0.945 & 0.0104 & 0.0105 & 0.946\\
 & $S_T(1\mid 1)$ & 0.0347 & 0.0345 & 0.952 & 0.0175 & 0.0174 & 0.947\\
 & $S_T(0.5\mid 2)$ & 0.0313 & 0.0309 & 0.947 & 0.0157 & 0.0155 & 0.948\\
 & $S_T(1\mid 2)$ & 0.0422 & 0.0441 & 0.961 & 0.0229 & 0.0224 & 0.941\\
 & $S_T(0.5\mid 3)$ & 0.0281 & 0.0275 & 0.941 & 0.0134 & 0.0138 & 0.951\\
 & $S_T(1\mid 3)$ & 0.0425 & 0.0431 & 0.948 & 0.0218 & 0.0217 & 0.947\\
 & $S_T(0.5)$, standardised & 0.0162 & 0.0160 & 0.935 & 0.0080 & 0.0080 & 0.954\\
 & $S_T(1)$, standardised & 0.0279 & 0.0281 & 0.956 & 0.0145 & 0.0143 & 0.943\\
 & Correlation, strata 1 and 2, $t=1$ & 0.288 & 0.297 &  & 0.308 & 0.312 & \\
\bottomrule
\end{tabular}
\end{table}

\emph{Asymptotic variance for a link outside the Clayton family.} Table~\ref{tab:simavarnl} checks Corollary~\ref{cor:var} when the link is not linear in $\log u$. The true link is piecewise linear in $\log u$ with a kink at $u=0.5$, with slope $3$ above the kink and $0.5$ below it, so that the dependence is strong for early exits and weak later. The data are generated from the corresponding Archimedean copula with the Weibull margins of the main design, four cells with probabilities $0.4$, $0.3$, $0.2$ and $0.1$, and $\tau=1$. The model has the two slopes as parameters, with the knots fixed in advance at $u=10^{-4}$, $0.5$ and $1$; it is correctly specified and the true parameter is interior to the shape constraints. The estimated standard errors are between 0.98 and 1.07 times the Monte Carlo standard deviations, and the coverage of the Wald intervals is between 0.930 and 0.957. The coverage for the slope above the kink is 0.930 at both sample sizes, below the nominal level by more than Monte Carlo error. The naive standard errors of the slopes are 10\% to 30\% below the Monte Carlo standard deviations, with coverage down to 0.84 for the slope above the kink. At $n=1000$ the estimator of the slope below the kink has a bias of 0.10, which decreases to 0.02 at $n=4000$.

\begin{table}[!htbp]\centering\small
\caption{A link that is not of Clayton form (piecewise linear in $\log u$ with a kink at $u=0.5$, fixed knots, four cells of unequal size): Monte Carlo standard deviation, mean estimated standard error from Corollary~\ref{cor:var}, and coverage of 95\% Wald intervals, 1000 replications. Naive: standard error from the inverse information.}\label{tab:simavarnl}
\setlength{\tabcolsep}{4pt}\begin{tabular}{rlrrrrrrr}
\toprule
$n$ & Quantity & Truth & Mean & MC sd & Mean se & Naive se & Cov. & Naive cov.\\
\midrule
1000 & Slope of $\psi$ in $\log u$, $u<0.5$ & 0.500 & 0.600 & 0.499 & 0.514 & 0.449 & 0.952 & 0.930\\
1000 & Slope of $\psi$ in $\log u$, $u>0.5$ & 3.000 & 2.966 & 1.345 & 1.434 & 1.004 & 0.930 & 0.851\\
1000 & $S_T(0.5)$ & 0.702 & 0.706 & 0.024 & 0.025 &  & 0.946 & \\
1000 & $S_T(1)$ & 0.368 & 0.372 & 0.025 & 0.026 &  & 0.957 & \\
4000 & Slope of $\psi$ in $\log u$, $u<0.5$ & 0.500 & 0.523 & 0.234 & 0.229 & 0.209 & 0.948 & 0.921\\
4000 & Slope of $\psi$ in $\log u$, $u>0.5$ & 3.000 & 2.975 & 0.711 & 0.696 & 0.498 & 0.930 & 0.837\\
4000 & $S_T(0.5)$ & 0.702 & 0.704 & 0.013 & 0.013 &  & 0.948 & \\
4000 & $S_T(1)$ & 0.368 & 0.369 & 0.013 & 0.013 &  & 0.943 & \\
\bottomrule
\end{tabular}
\end{table}

\emph{The estimator of Theorem~\ref{thm:consistency}.} Table~\ref{tab:simbounded} compares the estimator covered by the consistency theorem with the default one, on the same data sets as Table~\ref{tab:simmain}, with a binary and a four-valued covariate. The knots of the former are equally spaced in $\log u$ on $[\log g_*,0]$ and fixed in advance, with $g_*=0.005$, below the smallest $G_k(\tau)$ of every scenario, which is 0.009; their number is $J_n=\lceil n^{1/5}\rceil+1$, between 5 and 7, so the largest gap, $-\log g_*/(J_n-1)$, decreases from 1.32 to 0.88. There is no averaging: the link is the maximiser over the sieve. Under independence and the Clayton and Frank copulas the ratio of the RMSE of the estimator of the theorem to that of the default one is between 0.79 and 1.29 over all time points and sample sizes, and below one in 51\% of the cases: at $t=0.25$ the ratio is 0.80 to 1.02, and at $t=1$ it is 0.86 to 1.13. Averaged over the time points the ratio is between 0.83 and 1.16. The largest bias at $n=4000$ is 0.010 for the estimator of the theorem and 0.019 for the default one. The bound $\Theta=10$ is attained in up to 80\% of the samples, on pieces of the fixed grid that contain almost no event of interest, where the slope is hardly determined by the data: in 200 samples from the four-group Clayton design with $n=2000$, the pieces at the bound contained at most one of about 600 events, and raising the bound to 100 changed $\hS_T$ by at most 0.0013. Under the Gumbel copula, for which Assumption~\ref{ass:sieve}(a) fails, the estimator of the theorem is worse and the gap grows with $n$: the ratio of the RMSEs is at most 1.23 at $n=500$ and reaches 2.49 at $n=4000$, where its largest bias is 0.025 against 0.005. The link of the Gumbel copula diverges at $u=1$, and the grid equally spaced in $\log u$ has few knots there, while the default knots follow the data.

\begin{table}[!htbp]\centering\small
\caption{The estimator of Theorem~\ref{thm:consistency} (slopes at most $\Theta=10$; $J_n=\lceil n^{1/5}\rceil+1$ knots, equally spaced in $\log u$ on $[\log g_*,0]$ with $g_*=0.005$) against the default estimator, on the data sets of Table~\ref{tab:simmain}. Largest RMSE over the four time points ($\times100$); range over time points and sample sizes of the ratio of the two RMSEs; largest mean absolute difference between the two estimates of $S_T$ ($\times100$); largest share of samples in which the slope bound is active (\%). Copulas are labelled by family and Kendall's tau. 1000 replications.}\label{tab:simbounded}
\setlength{\tabcolsep}{4pt}\begin{tabular}{ll rr rr c rr}
\toprule
 & & \multicolumn{2}{c}{RMSE, $n=500$} & \multicolumn{2}{c}{RMSE, $n=4000$} & & & \\
\cmidrule(lr){3-4}\cmidrule(lr){5-6}
Copula & Design & Default & Theorem & Default & Theorem & Ratio & Diff. & Active\\
\midrule
Independence & binary & 5.0 & 5.5 & 1.9 & 2.1 & 0.86--1.29 & 1.92 & 29.9\\
 & four & 5.0 & 5.5 & 2.0 & 2.1 & 0.92--1.26 & 1.94 & 56.6\\
Clayton, 0.25 & binary & 5.0 & 5.3 & 1.8 & 1.8 & 0.80--1.12 & 1.48 & 19.3\\
 & four & 4.9 & 5.4 & 1.9 & 1.9 & 0.90--1.17 & 1.43 & 64.8\\
Clayton, 0.5 & binary & 4.3 & 4.5 & 1.5 & 1.6 & 0.80--1.06 & 0.97 & 16.8\\
 & four & 4.3 & 4.6 & 1.6 & 1.7 & 0.86--1.07 & 0.96 & 80.1\\
Frank, 0.5 & binary & 4.2 & 4.4 & 1.6 & 1.5 & 0.82--1.05 & 1.75 & 32.9\\
 & four & 4.5 & 4.7 & 1.7 & 1.7 & 0.90--1.08 & 1.49 & 61.8\\
Gumbel, 0.5 & binary & 3.9 & 4.5 & 1.3 & 2.4 & 0.96--2.49 & 2.68 & 39.9\\
 & four & 4.3 & 4.8 & 1.5 & 2.6 & 0.96--2.44 & 2.45 & 68.4\\
Frank, $-0.25$ & binary & 5.4 & 5.9 & 2.5 & 2.2 & 0.81--1.09 & 2.86 & 26.6\\
 & four & 5.9 & 6.1 & 2.7 & 2.3 & 0.79--1.04 & 2.56 & 60.6\\
\bottomrule
\end{tabular}
\end{table}

\emph{Strength of the excluded covariate.} Table~\ref{tab:simstrength} studies how the estimator degrades as the variation of censoring across the values of the covariate vanishes. The covariate is binary, $S_T(t)=\exp(-t^{1.5})$ and $S_C(t\mid z)=\exp(-\rho_zt^{1.5})$ with $\rho=0.9\,(\kappa^{-1/2},\kappa^{1/2})$, so that $\kappa$ is the ratio of the censoring rates of the two groups; $\kappa=5$ is close to the strong binary design above and $\kappa=2$ to the weak one. The group with the higher rate has probability 0.5 or 0.15. Administrative censoring is $U(0,3)$ and $\tau=1$. The table reports two observable summaries of strength: the difference $\delta_G$ between the product-limit estimates of the overall survival of the two groups at $\tau$, and the standard error of the Clayton parameter from Corollary~\ref{cor:var}. No fitting error was recorded in the 72,000 data sets; convergence of the individual fits was not audited. The RMSE of the proposed estimator increases steadily as $\kappa$ decreases and, for a given $\kappa$, decreases with $n$; at $\kappa=1.1$ it hardly does, and is 0.10 to 0.13 at both sample sizes. There the estimated Clayton parameter has a standard deviation between 1.8 and 3.5, and the estimate of $S_T$ has a bias of 0.04 to 0.07. Under independence the cost relative to Kaplan--Meier, whose largest RMSE is 0.010 to 0.024, grows from a factor of 1.5 to 1.7 at $\kappa=5$ to a factor of 6 to 11 at $\kappa=1.1$. Under dependence the proposed estimator has a smaller RMSE than Kaplan--Meier in every design with $\kappa\ge1.25$, by about one half at $\kappa=1.25$ and $n=4000$ with balanced groups, and a somewhat smaller one at $\kappa=1.1$, where the ratio of the two is between 0.78 and 0.92. Changing the probability of the fast group also changes the mix of exits, so the comparison between balanced and unbalanced groups is not a pure effect of balance. The design is binary with Weibull margins, and the conclusions should not be extended beyond it without checking. The standard error of the Clayton parameter depends on the copula as well as on the design, so equal values do not mean equal precision for $S_T$: at $n=1000$ it is 0.18 to 0.63 under independence and 0.43 to 1.85 under dependence in the designs with $\kappa\ge2$, and above 1.6 under dependence in the designs with $\kappa\le1.5$. We therefore report it as a description and not as a rule. The percentile bootstrap intervals, computed at $n=1000$, have coverage between 0.91 and 0.97 for $\kappa\ge3$ and between 0.93 and 1.00 for $\kappa\le1.5$, where they are mostly conservative; their largest length over the four time points is 0.09 to 0.14 at $\kappa=5$ and 0.29 to 0.36 at $\kappa=1.1$. No missing bootstrap fit was recorded. These coverages are pointwise, at $n=1000$ only, with a Monte Carlo standard error of about 0.01.

\begin{table}[!htbp]\centering\small
\caption{Strength of the excluded covariate: binary covariate with ratio $\kappa$ between the censoring rates of the two groups. $\delta_G$: mean difference between the estimated overall survival of the two groups at $\tau$ (average over copulas and sample sizes). For each copula: median standard error of the Clayton parameter at $n=1000$ (se); largest RMSE of the proposed estimator over the four time points ($\times100$) at $n=1000$ and $n=4000$; smallest coverage over the four time points of 95\% percentile bootstrap intervals at $n=1000$ (cov.). The largest RMSE of Kaplan--Meier is 1.0 to 2.4 under independence and 6.1 to 13.8 under dependence. 1000 replications; coverage from 500 replications with 200 resamples.}\label{tab:simstrength}
\setlength{\tabcolsep}{3.5pt}\begin{tabular}{rr rrrr rrrr rrrr}
\toprule
 & & \multicolumn{4}{c}{Independence} & \multicolumn{4}{c}{Clayton, 0.5} & \multicolumn{4}{c}{Frank, 0.5}\\
\cmidrule(lr){3-6}\cmidrule(lr){7-10}\cmidrule(lr){11-14}
$\kappa$ & $\delta_G$ & se & 1000 & 4000 & cov. & se & 1000 & 4000 & cov. & se & 1000 & 4000 & cov.\\
\midrule
\multicolumn{14}{l}{\emph{Balanced groups}}\\
1.1 & 0.013 & 1.78 & 13.1 & 12.3 & 0.93 & 2.72 & 11.4 & 10.3 & 0.99 & 2.60 & 10.9 & 9.9 & 0.99\\
1.25 & 0.030 & 1.29 & 12.0 & 8.8 & 0.95 & 2.41 & 9.8 & 6.0 & 0.98 & 2.30 & 8.8 & 5.7 & 0.99\\
1.5 & 0.055 & 0.71 & 9.9 & 5.4 & 0.95 & 1.98 & 6.4 & 3.9 & 0.97 & 1.68 & 6.5 & 3.5 & 0.98\\
2 & 0.095 & 0.40 & 6.7 & 3.7 & 0.91 & 1.21 & 4.5 & 2.5 & 0.96 & 0.98 & 4.6 & 2.6 & 0.96\\
3 & 0.150 & 0.26 & 4.6 & 2.3 & 0.93 & 0.79 & 3.6 & 1.8 & 0.94 & 0.63 & 3.7 & 2.0 & 0.95\\
5 & 0.215 & 0.18 & 3.6 & 1.9 & 0.93 & 0.56 & 3.0 & 1.5 & 0.94 & 0.43 & 3.1 & 1.6 & 0.94\\
\multicolumn{14}{l}{\emph{Fast group 15\% of the sample}}\\
1.1 & 0.013 & 1.89 & 12.7 & 12.7 & 0.95 & 2.92 & 11.8 & 10.6 & 0.99 & 2.59 & 11.1 & 10.5 & 0.99\\
1.25 & 0.030 & 1.70 & 11.8 & 10.0 & 0.94 & 2.79 & 10.2 & 7.2 & 0.99 & 2.65 & 9.6 & 6.9 & 0.99\\
1.5 & 0.056 & 1.07 & 10.1 & 6.4 & 0.93 & 2.57 & 7.2 & 4.3 & 0.98 & 2.33 & 6.9 & 3.8 & 0.98\\
2 & 0.095 & 0.63 & 7.2 & 3.9 & 0.93 & 1.85 & 4.4 & 2.6 & 0.98 & 1.59 & 4.3 & 2.4 & 0.98\\
3 & 0.150 & 0.42 & 4.8 & 2.4 & 0.91 & 1.29 & 3.4 & 1.7 & 0.95 & 1.04 & 3.1 & 1.8 & 0.96\\
5 & 0.215 & 0.30 & 3.3 & 1.7 & 0.91 & 0.98 & 2.6 & 1.3 & 0.93 & 0.77 & 2.4 & 1.4 & 0.93\\
\bottomrule
\end{tabular}
\end{table}

\emph{Tuning constants.} Table~\ref{tab:simsens} varies the rule for the number of knots and the number of bins. Averaging over up to ten knots instead of six changes the RMSE by at most 0.0002. With a fixed number of knots there is no good single choice: two knots, the Clayton fit, are best under independence and the Clayton copula and by far the worst under the Frank and Gumbel copulas, where six or eight knots are best. The average \eqref{eq:avg} is within 0.003 of the best fixed choice in every scenario. Selecting the single number of knots with the smallest AIC is within 0.005; its RMSE is up to 8\% larger than that of the average under independence and the Clayton copula and up to 3\% smaller under the Frank and Gumbel copulas, and under the Clayton copula the difference does not vanish with $n$, because the selection leaves the Clayton fit in about 30\% of the samples at every sample size. The last column uses eight knots and a roughness penalty on the second differences of the slopes, with the smoothing parameter chosen by AIC: the RMSE of the average is between 4\% lower and 4\% higher. In the main design with four sample sizes the same comparison gives between 5\% lower and 12\% higher with Weibull margins and between 11\% lower and 11\% higher with log-normal margins; the average is the better one under independence and the Clayton copula, and the penalised version under the Frank copulas at the larger sample sizes (1000 replications, not reported in the table). We use the average because it has no further tuning constant. Computation is not an issue: one fit, including the five numbers of knots, takes 0.01 to 0.05 seconds for a categorical covariate and up to 0.09 seconds for a binned continuous covariate with $n=4000$, so a bootstrap with 1000 resamples takes about a minute on one core. For the continuous covariate, under dependence 4 bins are best, 8 bins slightly worse and 16 bins clearly worse, because of the noise in the product-limit estimators of small cells; under independence the order is reversed and the differences are small.

\begin{table}[!htbp]\centering\small
\caption{Sensitivity of the proposed estimator: RMSE of $\widehat S_T$ ($\times100$), averaged over $t\in\{0.25,0.5,0.75,1\}$. Categorical designs: average over $J=2,\dots,6$ knots (the default) or $2,\dots,10$; selection of a single $J\le6$ by AIC; a fixed number of knots $J$, where $J=2$ is the Clayton fit; and, for comparison, eight knots with a roughness penalty whose smoothing parameter is chosen by AIC (Pen.). Continuous design: number of bins $L$, with the default rule for the knots. 500 replications.}\label{tab:simsens}
\setlength{\tabcolsep}{4pt}\begin{tabular}{llr rr r rrrrr r}
\toprule
 & & & \multicolumn{2}{c}{Average} & AIC & \multicolumn{5}{c}{Fixed $J$} & \\
\cmidrule(lr){4-5}\cmidrule(lr){7-11}
Design & Dependence & $n$ & $J\le6$ & $J\le10$ & $J\le6$ & 2 & 3 & 4 & 6 & 8 & Pen.\\
\midrule
Binary, strong & Independence & 500 & 3.9 & 3.9 & 4.1 & 3.7 & 4.1 & 4.4 & 4.4 & 4.5 & 4.0\\
 &  & 2000 & 1.9 & 1.9 & 2.0 & 1.8 & 2.1 & 2.2 & 2.2 & 2.3 & 1.9\\
 & Clayton, $\tau_K=0.5$ & 500 & 3.6 & 3.6 & 3.7 & 3.5 & 3.8 & 3.9 & 3.8 & 3.8 & 3.7\\
 &  & 2000 & 1.9 & 1.9 & 2.0 & 1.8 & 2.0 & 2.0 & 2.0 & 2.0 & 1.9\\
 & Frank, $\tau_K=0.5$ & 500 & 3.7 & 3.7 & 3.8 & 4.1 & 3.7 & 3.6 & 3.6 & 3.6 & 3.7\\
 &  & 2000 & 2.0 & 2.0 & 2.0 & 2.7 & 2.0 & 1.9 & 1.9 & 1.9 & 1.9\\
 & Gumbel, $\tau_K=0.5$ & 500 & 3.5 & 3.5 & 3.5 & 4.4 & 3.4 & 3.4 & 3.3 & 3.3 & 3.6\\
 &  & 2000 & 1.7 & 1.7 & 1.7 & 3.1 & 1.8 & 1.7 & 1.6 & 1.6 & 1.7\\
\midrule
Four groups & Independence & 500 & 3.8 & 3.8 & 3.9 & 3.6 & 4.1 & 4.2 & 4.2 & 4.3 & 3.9\\
 &  & 2000 & 1.9 & 1.9 & 2.1 & 1.8 & 2.2 & 2.2 & 2.2 & 2.3 & 2.0\\
 & Clayton, $\tau_K=0.5$ & 500 & 3.7 & 3.7 & 3.8 & 3.6 & 3.9 & 3.9 & 3.9 & 3.9 & 3.8\\
 &  & 2000 & 2.0 & 2.0 & 2.1 & 1.9 & 2.1 & 2.1 & 2.1 & 2.1 & 2.0\\
 & Frank, $\tau_K=0.5$ & 500 & 3.9 & 3.9 & 4.0 & 4.4 & 3.9 & 3.8 & 3.7 & 3.7 & 3.9\\
 &  & 2000 & 2.1 & 2.1 & 2.0 & 2.8 & 2.0 & 1.9 & 1.9 & 1.9 & 2.0\\
 & Gumbel, $\tau_K=0.5$ & 500 & 3.8 & 3.8 & 3.8 & 4.6 & 3.7 & 3.6 & 3.6 & 3.5 & 3.9\\
 &  & 2000 & 1.9 & 1.9 & 1.9 & 3.5 & 2.0 & 1.8 & 1.8 & 1.8 & 1.9\\
\midrule
 & & & $L=4$ & $L=8$ & $L=16$ & & & & & & \\
\cmidrule(lr){4-6}
Continuous & Independence & 500 & 4.3 & 4.0 & 3.7 & & & & & & \\
 &  & 2000 & 2.1 & 2.0 & 1.9 & & & & & & \\
 & Clayton, $\tau_K=0.5$ & 500 & 4.0 & 4.3 & 5.3 & & & & & & \\
 &  & 2000 & 2.1 & 2.1 & 2.5 & & & & & & \\
 & Frank, $\tau_K=0.5$ & 500 & 4.1 & 4.7 & 5.8 & & & & & & \\
 &  & 2000 & 2.5 & 2.7 & 3.2 & & & & & & \\
 & Gumbel, $\tau_K=0.5$ & 500 & 4.1 & 4.8 & 5.9 & & & & & & \\
 &  & 2000 & 2.1 & 2.3 & 2.8 & & & & & & \\
\bottomrule
\end{tabular}
\end{table}

\emph{Robustness.} Table~\ref{tab:simrobust} reports eight further cases, including a third choice of margins besides those of Section~\ref{sec:simulation}, each with the strong binary covariate and with four groups and Kendall's $\tau_K=0.5$. Two use copulas outside the scope of the theory: a Gaussian copula, which is not Archimedean, and a Joe copula, which is Archimedean but has an infinite frailty mean, so that Theorem~\ref{thm:categorical} does not apply. Two keep the Clayton or Frank copula but give $T$ a survival function that is a mixture of two Weibull distributions, with a bimodal hazard, and give $C$ a shape that varies with $Z$ from 0.5 to 2.5, so that the censoring hazards are not proportional across cells. Two violate the exclusion restriction: either the hazard of $T$ varies with $Z$, with a hazard ratio of 1.25 between the extreme cells, or the Clayton parameter varies with $Z$, from $\tau_K=0.4$ to $0.6$; the target is then the marginal survival function of $T$, averaged over $Z$. The last two shorten administrative follow-up to $U(0,1.2)$, so that about half of the observations are administratively censored and only 22\% are events of interest, and include $n=250$. Out of 36\,000 data sets, 4 produced a fitting error and were discarded.

\begin{table}[!htbp]\centering\small
\caption{Robustness. Largest absolute bias and RMSE of estimators of $S_T$ ($\times100$) under misspecification and harder designs; Kendall's $\tau_K=0.5$ throughout (the Clayton parameter ranges from $\tau_K=0.4$ to $0.6$ across cells when $Z$ affects the copula). Columns as in Table~\ref{tab:simmain}. 1000 replications.}\label{tab:simrobust}
\setlength{\tabcolsep}{4pt}\resizebox{\textwidth}{!}{%
\begin{tabular}{llr rrrr rrrr}
\toprule
 & & & \multicolumn{4}{c}{Largest absolute bias ($\times100$)} & \multicolumn{4}{c}{RMSE ($\times100$)}\\
\cmidrule(lr){4-7}\cmidrule(lr){8-11}
Case & Design & $n$ & KM & Proposed & Clayton & Param. & KM & Proposed & Clayton & Param.\\
\midrule
Gaussian copula & Binary, strong & 500 & 11.2 & 1.2 & 3.0 & 1.4 & 8.7 & 3.7 & 4.1 & 3.2\\
 &  & 2000 & 11.2 & 1.0 & 3.1 & 1.8 & 8.5 & 2.1 & 2.7 & 2.3\\
 & Four groups & 500 & 11.6 & 2.0 & 3.4 & 1.2 & 9.1 & 3.9 & 4.3 & 3.0\\
 &  & 2000 & 11.7 & 1.2 & 3.1 & 1.6 & 8.8 & 2.2 & 2.9 & 2.2\\
\midrule
Joe copula & Binary, strong & 500 & 10.2 & 0.6 & 5.5 & 0.9 & 8.7 & 3.2 & 5.1 & 2.5\\
 &  & 2000 & 10.0 & 0.2 & 5.6 & 0.9 & 8.4 & 1.6 & 4.2 & 1.5\\
 & Four groups & 500 & 10.5 & 1.7 & 6.1 & 0.9 & 9.1 & 3.7 & 5.6 & 2.7\\
 &  & 2000 & 10.5 & 0.6 & 5.9 & 0.8 & 8.8 & 1.8 & 4.5 & 1.5\\
\midrule
Flexible margins, Clayton & Binary, strong & 500 & 8.3 & 1.5 & 2.0 & 4.8 & 6.8 & 3.8 & 4.0 & 9.2\\
 &  & 2000 & 8.2 & 0.3 & 0.5 & 4.9 & 6.4 & 1.7 & 1.7 & 7.0\\
 & Four groups & 500 & 8.5 & 3.2 & 3.6 & 9.7 & 6.9 & 4.5 & 4.6 & 6.6\\
 &  & 2000 & 8.5 & 1.1 & 1.3 & 10.4 & 6.6 & 2.2 & 2.2 & 6.7\\
\midrule
Flexible margins, Frank & Binary, strong & 500 & 6.6 & 1.3 & 2.7 & 9.7 & 6.3 & 3.5 & 4.0 & 10.7\\
 &  & 2000 & 6.5 & 1.0 & 2.3 & 9.7 & 5.9 & 1.9 & 2.5 & 10.8\\
 & Four groups & 500 & 6.7 & 3.1 & 3.8 & 8.7 & 6.2 & 4.4 & 4.8 & 6.5\\
 &  & 2000 & 6.7 & 2.6 & 3.3 & 10.4 & 5.9 & 2.9 & 3.3 & 6.5\\
\midrule
$Z$ affects $T$ & Binary, strong & 500 & 15.0 & 5.8 & 5.9 & 3.1 & 10.2 & 5.4 & 5.3 & 3.1\\
 &  & 2000 & 14.9 & 5.6 & 5.5 & 3.0 & 10.0 & 4.6 & 4.3 & 2.4\\
 & Four groups & 500 & 14.9 & 5.0 & 5.1 & 2.3 & 10.3 & 5.0 & 5.0 & 2.9\\
 &  & 2000 & 14.7 & 4.4 & 4.5 & 2.3 & 9.9 & 3.8 & 3.6 & 2.0\\
\midrule
$Z$ affects the copula & Binary, strong & 500 & 15.4 & 2.4 & 2.3 & 0.3 & 10.6 & 4.1 & 3.9 & 2.5\\
 &  & 2000 & 15.3 & 2.6 & 2.6 & 0.1 & 10.4 & 2.8 & 2.7 & 1.2\\
 & Four groups & 500 & 14.4 & 0.7 & 0.5 & 0.5 & 10.1 & 3.7 & 3.6 & 2.5\\
 &  & 2000 & 14.4 & 1.8 & 1.7 & 0.1 & 9.8 & 2.3 & 2.3 & 1.2\\
\midrule
Heavy censoring, Clayton & Binary, strong & 250 & 13.4 & 1.7 & 2.0 & 0.9 & 10.1 & 6.2 & 6.2 & 5.1\\
 &  & 500 & 13.4 & 0.9 & 1.1 & 0.4 & 9.5 & 4.5 & 4.5 & 3.4\\
 &  & 2000 & 13.2 & 0.2 & 0.2 & 0.1 & 9.0 & 2.3 & 2.3 & 1.8\\
 & Four groups & 250 & 13.6 & 3.9 & 4.3 & 0.9 & 10.4 & 6.5 & 6.6 & 5.4\\
 &  & 500 & 13.8 & 2.5 & 2.7 & 0.4 & 9.8 & 4.6 & 4.7 & 3.7\\
 &  & 2000 & 13.5 & 0.6 & 0.6 & 0.1 & 9.2 & 2.4 & 2.3 & 1.8\\
\midrule
Heavy censoring, Frank & Binary, strong & 250 & 11.6 & 1.2 & 2.4 & 0.7 & 10.1 & 6.1 & 6.5 & 5.1\\
 &  & 500 & 11.9 & 0.8 & 2.2 & 0.3 & 9.5 & 4.4 & 4.6 & 3.5\\
 &  & 2000 & 11.8 & 0.8 & 2.4 & 0.1 & 9.1 & 2.4 & 2.7 & 1.7\\
 & Four groups & 250 & 12.1 & 3.2 & 3.9 & 0.7 & 10.4 & 6.4 & 6.7 & 5.3\\
 &  & 500 & 12.6 & 2.3 & 3.0 & 0.1 & 10.0 & 4.7 & 5.0 & 3.6\\
 &  & 2000 & 12.2 & 1.4 & 2.6 & 0.0 & 9.4 & 2.5 & 2.9 & 1.8\\
\bottomrule
\end{tabular}}
\end{table}

\emph{Copulas outside the theory.} Under the Gaussian copula the proposed estimator, which now estimates a misspecified Archimedean model, keeps a bias of 0.010 to 0.020, far below the 0.11 to 0.12 of Kaplan--Meier, and its RMSE is close to that of the parametric fit with a misspecified Archimedean family. Under the Joe copula, outside the identification result for categorical covariates, its bias decreases from at most 0.017 at $n=500$ to at most 0.006 at $n=2000$, while the Clayton fit has a bias near 0.06. Neither case is covered by the theory of Section~\ref{sec:theory}; the slope condition fails for the Joe copula, which does not by itself mean that the design is not identified (Proposition~\ref{prop:multiscale}).

\emph{Violated exclusion.} When the copula parameter varies with $Z$ the proposed estimator has a bias of up to 0.026 that does not vanish; the parametric fit, perhaps surprisingly, is almost unbiased, because a single Clayton parameter averages the dependence well when the margins are right. When instead $Z$ affects the distribution of $T$ the bias of the proposed estimator is about 0.05, a third of that of Kaplan--Meier, and the parametric fit is biased by 0.02 to 0.03 as well, since the target is then a mixture over $Z$. A modest violation of the exclusion restriction thus leaves the proposed estimator much closer to the truth than Kaplan--Meier but not consistent, and the log-rank diagnostic of Corollary~\ref{cor:logrank} cannot detect it, because it rejects whenever the dependence is strong.

\emph{Heavy censoring and small samples.} With only 22\% of events of interest and $n=250$, the proposed estimator has a bias of at most 0.039 and an RMSE between 6.1 and 6.5, against 10.1 to 10.4 for Kaplan--Meier; at $n=2000$ the bias is at most 0.014. The correctly specified parametric fit is again the most efficient.

\FloatBarrier
\section{Additional results for the application}
\label{app:application}
\emph{Cohort.} We exclude candidates with a previous transplant, candidates listed for more than one organ and registrations made in error. Registrations of the same patient at several centres are merged into one episode, from the first listing to the first terminal event. Living-donor transplants and other removals are treated as independent censoring, an assumption that we do not test. Of the 66,405 candidates, 12,326 died, 34,530 were transplanted and 19,549 were censored. The primary diagnosis at listing is not reported for 11,378 of them, of whom 11,303 were listed in 1990--1996 (Table~\ref{tab:stratdesc}); they form a group of early listings and not a clinical group. Of the 55,027 candidates with a reported diagnosis, 31\% were listed in 1990--1996, against 43\% of all candidates, so the main analysis gives more weight to the later years. Table~\ref{tab:appdesc} describes the blood groups among all candidates.

\begin{table}[!htbp]\centering\small
\caption{Adult candidates first listed for a liver transplant in the United States between 1 January 1990 and 26 February 2002, by blood group. Deaths include removals as too sick to transplant; transplants are from deceased donors. The median time to transplant is the Kaplan--Meier median with deaths and other exits treated as censored. $G(365)$ is the product-limit estimate of the probability of being alive, on the list and untransplanted at one year.}\label{tab:appdesc}
\begin{tabular}{lrrrrrr}
\toprule
Group & $n$ & Deaths & Transplants & Censored & Median days to transplant & $G(365)$\\
\midrule
O & 30,534 & 6,383 & 14,296 & 9,855 & 543 & 0.470\\
A & 25,250 & 4,114 & 14,237 & 6,899 & 307 & 0.377\\
B &  7,993 & 1,447 &  4,309 & 2,237 & 331 & 0.382\\
AB &  2,628 &   382 &  1,688 &   558 & 155 & 0.269\\
\bottomrule
\end{tabular}
\end{table}

\begin{table}[!htbp]\centering\small
\caption{The cohort by primary diagnosis at listing. Candidates without a reported diagnosis (last row) are left out of the main analysis. Status 1 is the share of candidates listed in the most urgent status. The median time to transplant is the Kaplan--Meier median with deaths and other exits treated as censored. The last two columns give the log-rank test of death across blood groups within the stratum, with transplant treated as censoring (3 degrees of freedom).}\label{tab:stratdesc}
\setlength{\tabcolsep}{4pt}\resizebox{\textwidth}{!}{%
\begin{tabular}{lrrrrrrrrr}
\toprule
Diagnosis & $n$ & Deaths & Transplants & Censored & Listed 1990--1996 (\%) & Status 1 (\%) & Median days to transplant & $\chi^2$ & $p$\\
\midrule
Acute liver failure &  3,864 &   872 & 1,772 & 1,220 & 29 & 38 & 378 & 6.0 & 0.112\\
Hepatitis C & 15,016 & 2,678 & 6,944 & 5,394 & 25 & 1 & 612 & 8.0 & 0.047\\
Alcohol & 13,783 & 2,950 & 6,159 & 4,674 & 32 & 1 & 614 & 8.6 & 0.035\\
Cholestatic &  6,249 &   926 & 3,417 & 1,906 & 40 & 1 & 511 & 7.9 & 0.048\\
Other & 16,115 & 3,358 & 7,499 & 5,258 & 32 & 5 & 532 & 6.7 & 0.083\\
\addlinespace
Not reported & 11,378 & 1,542 & 8,739 & 1,097 & 99 & 13 & 71 & 13.0 & 0.005\\
\bottomrule
\end{tabular}}
\end{table}

\emph{Balance.} Table~\ref{tab:stratbalance} compares the blood groups within each diagnosis on the covariates available in our extract: age, sex, urgency status at listing and period of listing. The largest difference between two blood groups is 0.18 standard deviations, for age in acute liver failure, where group AB has 162 candidates; in the other diagnoses it is at most 0.15, for the period of listing in cholestatic disease. With these sample sizes some differences are nevertheless significant: age ($p=0.0008$) and sex ($p=0.018$) in hepatitis C, and sex ($p=0.003$) and period of listing ($p=0.014$) in cholestatic disease. The table does not include ethnicity, which is associated with the blood group and is not in our extract, and it says nothing on the second part of the exclusion, the invariance of the copula.

\begin{table}[!htbp]\centering\small
\caption{Balance of the available covariates across the four blood groups, within diagnoses, for the candidates with a reported diagnosis. For each covariate: the range of the group means or shares across blood groups, and the largest difference between two groups in units of the standard deviation within the diagnosis (SMD). Shares based on fewer than 10 candidates are left out of the range. Based on OPTN data as of October 2, 2026.}\label{tab:stratbalance}
\setlength{\tabcolsep}{4pt}\resizebox{\textwidth}{!}{%
\begin{tabular}{l cr cr cr cr}
\toprule
 & \multicolumn{2}{c}{Age (years)} & \multicolumn{2}{c}{Female (\%)} & \multicolumn{2}{c}{Status 1 (\%)} & \multicolumn{2}{c}{Listed 1990--1996 (\%)}\\
\cmidrule(lr){2-3}\cmidrule(lr){4-5}\cmidrule(lr){6-7}\cmidrule(lr){8-9}
Diagnosis & range & SMD & range & SMD & range & SMD & range & SMD\\
\midrule
Acute liver failure & 44.3--46.6 & 0.18 & 49--52 & 0.06 & 35.2--39.5 & 0.09 & 27--31 & 0.08\\
Hepatitis C & 50.0--50.8 & 0.09 & 34--38 & 0.09 & 0.7--0.7 & 0.01 & 25--27 & 0.04\\
Alcohol & 50.1--50.5 & 0.04 & 21--25 & 0.08 & 1.4--1.6 & 0.02 & 31--32 & 0.03\\
Cholestatic & 49.8--50.8 & 0.08 & 57--63 & 0.12 & 0.7--0.8 & 0.01 & 34--42 & 0.15\\
Other & 49.8--50.3 & 0.04 & 47--49 & 0.04 & 4.9--5.4 & 0.02 & 31--33 & 0.04\\
\bottomrule
\end{tabular}}
\end{table}

\emph{Common or separate generators.} The separate fits need only the exclusion within each stratum, and they are less precise. For hepatitis C, alcoholic liver disease and other diagnoses they agree with the common fit within 0.01 at two years. For cholestatic disease the separate estimate, 0.780, is close to Kaplan--Meier, and for acute liver failure it is lower than the common one, 0.542 against 0.593; both have wide intervals that contain the common estimate. The stratum-specific Clayton parameters range from 0.19 to 0.67, with intervals that all contain the common value. The Wald test of Corollary~\ref{cor:tests}(iii), with standard errors that account for the estimated regressor (they are 2\% to 8\% larger than the naive ones), gives $Q=1.1$ on 4 degrees of freedom ($p=0.89$). Within the Clayton specification, the test does not reject a common dependence parameter across diagnoses; it is not a test of a common generator of general form, and with intervals this wide it has little power. The lower knot is fixed in advance at $u=0.01$, below the overall survival of every cell, as Theorem~\ref{thm:normal} requires. The standardised two-year survival from the separate fits is 0.677 (0.642 to 0.699), within 0.01 of the common fit.

Table~\ref{tab:stratfull} gives the estimates with a common generator and with separate generators, their differences from Kaplan--Meier and the Clayton parameter of each diagnosis.

\begin{table}[!htbp]\centering\small
\caption{Latent survival on the liver waiting list by diagnosis, for the 55,027 candidates with a reported diagnosis, with the blood group excluded within each diagnosis. Common: one generator for all diagnoses; separate: one generator per diagnosis. The last row weights the diagnoses by their share of the cohort. $\widehat\theta$ is the Clayton parameter fitted within the diagnosis (common fit in the last row). Percentile bootstrap intervals, 1000 samples. Based on OPTN data as of October 2, 2026.}\label{tab:stratfull}
\setlength{\tabcolsep}{4pt}\resizebox{\textwidth}{!}{%
\begin{tabular}{l l cccc c}
\toprule
Diagnosis & Days & Kaplan--Meier & Proposed, common & Proposed, separate & Kaplan--Meier minus common & $\widehat\theta$\\
\midrule
Acute liver failure & 365 & 0.714 (0.696, 0.731) & 0.671 (0.637, 0.700) & 0.602 (0.501, 0.741) & 0.043 (0.020, 0.071) & 0.58 (-0.74, 2.67)\\
 & 730 & 0.657 (0.636, 0.678) & 0.593 (0.548, 0.632) & 0.542 (0.419, 0.697) & 0.064 (0.031, 0.101) & \\
\addlinespace
Hepatitis C & 365 & 0.838 (0.831, 0.846) & 0.819 (0.792, 0.831) & 0.816 (0.785, 0.837) & 0.020 (0.009, 0.047) & 0.67 (0.17, 1.19)\\
 & 730 & 0.757 (0.747, 0.767) & 0.712 (0.677, 0.737) & 0.703 (0.655, 0.747) & 0.046 (0.023, 0.078) & \\
\addlinespace
Alcohol & 365 & 0.809 (0.801, 0.816) & 0.785 (0.757, 0.800) & 0.784 (0.726, 0.808) & 0.024 (0.011, 0.051) & 0.61 (0.11, 1.25)\\
 & 730 & 0.713 (0.702, 0.723) & 0.659 (0.623, 0.689) & 0.656 (0.586, 0.703) & 0.053 (0.027, 0.087) & \\
\addlinespace
Cholestatic & 365 & 0.880 (0.871, 0.890) & 0.864 (0.833, 0.878) & 0.872 (0.806, 0.893) & 0.016 (0.007, 0.046) & 0.19 (-0.68, 1.15)\\
 & 730 & 0.799 (0.786, 0.813) & 0.749 (0.711, 0.780) & 0.780 (0.687, 0.838) & 0.050 (0.024, 0.086) & \\
\addlinespace
Other & 365 & 0.795 (0.788, 0.803) & 0.769 (0.740, 0.785) & 0.772 (0.726, 0.803) & 0.027 (0.012, 0.055) & 0.53 (0.01, 1.20)\\
 & 730 & 0.712 (0.702, 0.722) & 0.657 (0.622, 0.686) & 0.662 (0.595, 0.716) & 0.055 (0.027, 0.090) & \\
\addlinespace
All (standardised) & 365 & 0.814 (0.811, 0.818) & 0.790 (0.762, 0.804) & 0.786 (0.763, 0.800) & 0.024 (0.011, 0.052) & 0.56 (0.27, 0.89)\\
 & 730 & 0.731 (0.726, 0.736) & 0.679 (0.644, 0.706) & 0.677 (0.642, 0.699) & 0.052 (0.026, 0.086) & \\
\bottomrule
\end{tabular}}
\end{table}

\emph{Sensitivity.} Table~\ref{tab:stratsens} changes the stratifying covariate and the number of knots. Among the candidates with a reported diagnosis, the standardised one-year latent survival is between 0.782 and 0.799 in all analyses, including those with a fixed number of four or eight knots in place of the average, against 0.808 to 0.816 for Kaplan--Meier, and the common Clayton parameter is between 0.45 and 0.56. When the candidates without a reported diagnosis are added as a sixth stratum, the Clayton parameter is 0.44 (0.19 to 0.68) and the one-year latent survival is 0.769, against 0.803 for Kaplan--Meier, so the conclusion does not depend on leaving them out. In the analysis of all candidates without strata, reported below, the Clayton parameter is 0.43 (0.19 to 0.70) and the two-year latent survival is 0.673, against 0.724 for Kaplan--Meier. A parametric fit with Weibull margins selects the Frank copula and gives 0.556; the two analyses agree on the direction of the correction and not on its size, and in the simulations of Section~\ref{sec:simulation} the parametric fit is biased when its margins are wrong. In the analysis without strata the Clayton parameter is 0.28 ($-0.04$ to $0.62$) for candidates listed in 1990--1996 and 0.62 (0.25 to 0.98) for those listed in 1997--2002. The intervals overlap. The point estimates are compatible with a dependence between death and transplant that grew over the period, but also with a change in the composition of the list or with a misspecified model, and we draw no conclusion from them. This agrees with the lower Clayton parameter found when the candidates without a reported diagnosis, almost all early listings, are included.

\begin{table}[!htbp]\centering\small
\caption{Sensitivity of the standardised one-year latent survival on the list and of the common Clayton parameter to the choice of strata and of the number of knots, with 95\% percentile bootstrap intervals (300 samples). All rows use the candidates with a reported diagnosis, except the row with all candidates, which adds those without a reported diagnosis as a sixth stratum.}\label{tab:stratsens}
\begin{tabular}{l r ccc}
\toprule
Strata & Number & Kaplan--Meier & Proposed & $\widehat\theta$\\
\midrule
Diagnosis (main) & 5 & 0.814 (0.811, 0.818) & 0.790 (0.763, 0.802) & 0.56 (0.24, 0.83)\\
No stratification & 1 & 0.816 (0.812, 0.820) & 0.796 (0.770, 0.822) & 0.52 (0.23, 0.81)\\
Age class & 4 & 0.816 (0.812, 0.820) & 0.799 (0.784, 0.820) & 0.45 (0.19, 0.73)\\
Status 1 at listing & 2 & 0.808 (0.804, 0.812) & 0.783 (0.766, 0.800) & 0.54 (0.25, 0.79)\\
Diagnosis, all candidates & 6 & 0.803 (0.799, 0.807) & 0.769 (0.733, 0.787) & 0.44 (0.19, 0.68)\\
Diagnosis, $J=4$ & 5 & 0.814 (0.811, 0.818) & 0.782 (0.760, 0.809) & 0.56 (0.24, 0.83)\\
Diagnosis, $J=8$ & 5 & 0.814 (0.811, 0.818) & 0.782 (0.758, 0.806) & 0.56 (0.24, 0.83)\\
\bottomrule
\end{tabular}
\end{table}

\emph{Analysis without strata.} Tables~\ref{tab:app} and \ref{tab:appsens} report the analysis of Section~\ref{sec:application} without strata and on all 66,405 candidates, including those without a reported diagnosis; the blood group is then excluded in the whole cohort. The Clayton fit has weight 0.86 in the average \eqref{eq:avg}, so the proposed estimate is within 0.001 of the Clayton fit; its intervals are wider because the weights are computed again in each bootstrap sample, where the mean weight of the Clayton fit is 0.57. The Clayton parameter is 0.43 (0.19 to 0.70; the interval in Table~\ref{tab:appsens} comes from a separate bootstrap run and ends at 0.69), and the likelihood ratio statistic of independence against the Clayton link is 12.5 ($p=4\times10^{-4}$). The parametric fit has Weibull margins and a copula family chosen by likelihood, which is the Frank family, with parameter 4.0 (Kendall's $\tau_K=0.39$, against 0.18 for a Clayton copula with the fitted parameter, $\widehat\theta/(\widehat\theta+2)$). Its two-year survival is 0.556, against 0.673 for the proposed estimator and 0.724 for Kaplan--Meier. The data cannot tell which of the two is closer to the truth: the parametric fit is the more efficient when its Weibull margins hold and is biased when they do not (Section~\ref{sec:simulation}), while the proposed estimate is here close to the Clayton fit. In the variants of Table~\ref{tab:appsens} the one-year latent survival is between 0.775 and 0.788, within 0.01 of the Clayton fit in each of them; with a fixed number of four or eight knots, without averaging, it is 0.773 and 0.767.
\begin{table}[!htbp]\centering\small
\caption{Latent survival on the liver waiting list, four blood groups, $\tau=730$ days. Percentile bootstrap intervals, 1000 samples (200 for the parametric fit). Based on OPTN data as of October 2, 2026.}\label{tab:app}
\setlength{\tabcolsep}{4pt}\resizebox{\textwidth}{!}{%
\begin{tabular}{l cccc}
\toprule
Method & 90 days & 180 days & 365 days & 730 days\\
\midrule
Kaplan--Meier & 0.906 (0.904, 0.909) & 0.868 (0.865, 0.871) & 0.808 (0.805, 0.812) & 0.724 (0.719, 0.728)\\
Proposed & 0.901 (0.852, 0.907) & 0.857 (0.807, 0.869) & 0.784 (0.738, 0.805) & 0.673 (0.630, 0.707)\\
Clayton & 0.902 (0.898, 0.905) & 0.858 (0.851, 0.865) & 0.784 (0.768, 0.799) & 0.673 (0.640, 0.704)\\
Parametric (Frank) & 0.877 (0.871, 0.898) & 0.806 (0.796, 0.841) & 0.700 (0.682, 0.755) & 0.556 (0.531, 0.639)\\
\bottomrule
\end{tabular}}
\end{table}

\begin{table}[!htbp]\centering\small
\caption{Sensitivity of the estimated one-year latent survival on the list and of the Clayton parameter, with 95\% percentile bootstrap intervals (500 samples).}\label{tab:appsens}
\setlength{\tabcolsep}{4pt}\resizebox{\textwidth}{!}{%
\begin{tabular}{l r cccc}
\toprule
Analysis & $n$ & Kaplan--Meier & Proposed & Clayton & $\widehat\theta$\\
\midrule
Main: 4 groups, $\tau=730$ & 66,405 & 0.808 (0.805, 0.812) & 0.784 (0.736, 0.805) & 0.784 (0.768, 0.799) & 0.43 (0.19, 0.69)\\
$J=4$ & 66,405 & 0.808 (0.805, 0.812) & 0.773 (0.739, 0.812) & 0.784 (0.768, 0.799) & 0.43 (0.19, 0.69)\\
$J=8$ & 66,405 & 0.808 (0.805, 0.812) & 0.767 (0.732, 0.802) & 0.784 (0.768, 0.799) & 0.43 (0.19, 0.69)\\
3 groups (B and AB merged) & 66,405 & 0.808 (0.805, 0.812) & 0.780 (0.730, 0.800) & 0.780 (0.763, 0.797) & 0.51 (0.25, 0.79)\\
$\tau=365$ & 66,405 & 0.808 (0.805, 0.812) & 0.779 (0.732, 0.799) & 0.783 (0.764, 0.802) & 0.45 (0.14, 0.78)\\
Listed 1990--1996 & 28,270 & 0.809 (0.803, 0.815) & 0.775 (0.691, 0.804) & 0.784 (0.753, 0.813) & 0.28 (-0.04, 0.62)\\
Listed 1997--2002 & 38,135 & 0.808 (0.804, 0.813) & 0.788 (0.765, 0.807) & 0.788 (0.774, 0.801) & 0.62 (0.25, 0.98)\\
\bottomrule
\end{tabular}}
\end{table}

\section{Relation to the literature}
\label{app:lit}
This appendix expands the account of the literature given in the introduction.

Identification needs restrictions, and the literature can be organised by where it places them.
\begin{itemize}[nosep,leftmargin=1.5em]
\item \emph{The copula is known.} The margins then follow from the copula-graphic construction \citep{zhengklein1995,rivestwells2001}. The dependence is chosen by the analyst, not learned, and within the Archimedean class the data cannot choose it either: without covariates different generators fit the observables equally well \citep{wang2012}. With known margins, parametric families of generators are identified, and with known and equal margins so is the class of strict generators with a nonzero slope at one \citep{schwarz2013}.
\item \emph{The margins are restricted.} With parametric margins and a parametric copula the copula parameter is identified \citep{czado2023}, and \citet{wang2023} studies the identifiability of copula models with exponential margins; \citet{deresa2024} allow a Cox model for $T$, with a parametric model for $C$ and a parametric copula, and \citet{deresa2025} semiparametric transformation models for both times with a parametric Archimedean copula, provided each time has a continuous covariate that does not enter the model of the other. In these papers the dependence is learned, and what identifies it is the parametric or semiparametric form of the margins, together with covariates in the last two; a misspecified margin can therefore bias it. \citet{zhang2024} replace the generator and both margins by neural networks fitted by maximum likelihood; their identifiability result holds for parametric margins. In the review of \citet{crommen2025}, identification with Archimedean copulas generally requires a parametric specification of at least one margin, the exception being the exclusion restrictions discussed next.
\item \emph{Covariates act in a restricted way.} In the mixed proportional hazards model for competing risks, covariates that enter both risks multiplicatively, with effects on the two risks that vary over an open set, identify the dependence \citep{heckmanhonore1989,abbring2003}, under a condition at the origin of time, finite derivatives of the dependence function or finite frailty means, as in the univariate result of \citet{elbersridder1982}. With proportional effects of a covariate on both risks, a finite frailty mean and a parametric frailty family, \citet{wang2015} show that a discrete covariate is enough. \citet{lowilke2022} identify the parameter of an Archimedean family from a semiparametric model for $T$ with at least one covariate, leaving the distribution of $C$ unspecified. Exclusion restrictions avoid the multiplicative structure: \citet{hiabu2025} use two continuous covariates, each excluded from one risk, to identify the parameter of a known one-parameter Archimedean family from the overall survival function alone; \citet{akhmedov2026} extends this to categorical covariates, with cross-differences in place of derivatives, uses the cause indicator to recover the margins and to derive testable restrictions, and gives confidence sets that remain valid under weak identification, with a specification test; \citet{shih2026gumbel} study the identifiability of a semiparametric competing risks model with a Gumbel copula under exclusion restrictions; \citet{shih2026} take two continuous covariates excluded from the same risk, leave the copula nonparametric and identify ratios of covariate effects, not the copula or the margins; \citet{lowilke2017} identify the signs of covariate effects under a covariate-invariant copula.
\end{itemize}
In short, existing results assume the copula, or the form of the margins together with a copula family, or a multiplicative effect of covariates, or a copula family together with two exclusions.

\emph{Connections.} Three connections should be stated plainly. The basic identity of Lemma~\ref{lem:factor} is the differential form of the copula-graphic representation of \citet{rivestwells2001}; what is new is reading it as an invariance in $z$. When $\phi^{-1}$ is a Laplace transform the model is a shared frailty model \citep{oakes1989}, the slope condition of Theorem~\ref{thm:categorical} is the finite-mean condition of \citet{elbersridder1982}, and the Gumbel copula corresponds to the positive stable frailty, the classical nonidentified case; Theorem~\ref{thm:categorical} and Proposition~\ref{prop:counter} are the counterparts of those results when censoring depends on $z$ in an unrestricted way. Finally, under the two exclusions of \citet{hiabu2025}, $\phi(G)$ is additively separable in the two covariates, which implies $\phi''(G)/\phi'(G)=-G_{z_1z_2}/(G_{z_1}G_{z_2})$, which is their equation (4). Functional identification is therefore implicit in that setting, although they use the equation to identify the parameter of a known family; it involves the overall survival function only and needs both exclusions and continuous covariates. \citet{akhmedov2026} brings in the cause indicator, in the same two-exclusion setting with a known family: his condition that the copula-graphic transform of a risk does not vary with the covariate excluded from it is the parametric counterpart of \eqref{eq:Aint}. The point here is that this invariance alone, with one exclusion, identifies the whole generator. The closest argument for a categorical covariate is that of \citet{wang2015}. In a frailty model in which the covariate has proportional effects on both risks, they compare the ratio of two generator derivatives at the overall survival of two covariate values, as in Step~1 of our proof of Theorem~\ref{thm:categorical}, and conclude from the monotonicity of that ratio within a parametric family. Here there is no family and no model for the effect of the covariate, and the conclusion comes from iterating towards one. The slope condition of Theorem~\ref{thm:categorical} has other precedents in different settings: \citet{schwarz2013} use it for known and equal margins, where it excludes the Gumbel family for the same reason, and \citet{lowilke2022} use it in their proofs. \citet{shih2026} remark that with nonparametric margins identification is usually thought to require a known copula; within the Archimedean class, one exclusion replaces that knowledge. We have not found the one-exclusion functional identification result, the categorical boundary condition with its counterexample, the Cox representation or the estimator in these papers or elsewhere in the literature.


\begin{thebibliography}{99}\small
\bibitem[Abbring and van~den Berg(2003)]{abbring2003}
Abbring, J.~H. and van~den Berg, G.~J. (2003).
The identifiability of the mixed proportional hazards competing risks model.
\emph{Journal of the Royal Statistical Society, Series B}, 65(3), 701--710.

\bibitem[Akhmedov(2026)]{akhmedov2026}
Akhmedov, I. (2026).
Refutable exclusion restrictions in competing risks with categorical covariates.
Preprint, arXiv:2609.28866.

\bibitem[Andersen et~al.(1993)]{abgk1993}
Andersen, P.~K., Borgan, {\O}., Gill, R.~D. and Keiding, N. (1993). \emph{Statistical Models Based on Counting Processes}. Springer, New York.

\bibitem[Andersen and Gill(1982)]{andersengill1982}
Andersen, P.~K. and Gill, R.~D. (1982).
Cox's regression model for counting processes: a large sample study.
\emph{Annals of Statistics}, 10(4), 1100--1120.

\bibitem[Andersen and Keiding(2012)]{andersenkeiding2012}
Andersen, P.~K. and Keiding, N. (2012).
Interpretability and importance of functionals in competing risks and multistate models.
\emph{Statistics in Medicine}, 31(11--12), 1074--1088.

\bibitem[Andrews(2000)]{andrews2000}
Andrews, D.~W.~K. (2000).
Inconsistency of the bootstrap when a parameter is on the boundary of the parameter space.
\emph{Econometrica}, 68(2), 399--405.

\bibitem[Breslow(1972)]{breslow1972}
Breslow, N.~E. (1972).
Discussion of the paper by D.~R. Cox.
\emph{Journal of the Royal Statistical Society, Series B}, 34(2), 216--217.

\bibitem[Buckland et~al.(1997)]{buckland1997}
Buckland, S.~T., Burnham, K.~P. and Augustin, N.~H. (1997).
Model selection: an integral part of inference.
\emph{Biometrics}, 53(2), 603--618.

\bibitem[Cox(1972)]{cox1972}
Cox, D.~R. (1972).
Regression models and life-tables.
\emph{Journal of the Royal Statistical Society, Series B}, 34(2), 187--220.

\bibitem[Crommen et~al.(2025)]{crommen2025}
Crommen, G., Deresa, N.~W., D'Haen, M., Ding, J., Willems, I. and Van~Keilegom, I. (2025).
Recent advances in copula-based methods for dependent censoring.
\emph{SORT}, 49(1), 3--42.

\bibitem[Czado and Van~Keilegom(2023)]{czado2023}
Czado, C. and Van~Keilegom, I. (2023).
Dependent censoring based on parametric copulas.
\emph{Biometrika}, 110(3), 721--738.

\bibitem[Deresa and Van~Keilegom(2024)]{deresa2024}
Deresa, N.~W. and Van~Keilegom, I. (2024).
Copula based Cox proportional hazards models for dependent censoring.
\emph{Journal of the American Statistical Association}, 119(546), 1044--1054.

\bibitem[Deresa and Van~Keilegom(2025)]{deresa2025}
Deresa, N.~W. and Van~Keilegom, I. (2025).
Semiparametric transformation models for survival data with dependent censoring.
\emph{Annals of the Institute of Statistical Mathematics}, 77, 425--457.

\bibitem[Elbers and Ridder(1982)]{elbersridder1982}
Elbers, C. and Ridder, G. (1982).
True and spurious duration dependence: the identifiability of the proportional hazard model.
\emph{Review of Economic Studies}, 49(3), 403--409.

\bibitem[Hannan and Quinn(1979)]{hannanquinn1979}
Hannan, E.~J. and Quinn, B.~G. (1979).
The determination of the order of an autoregression.
\emph{Journal of the Royal Statistical Society, Series B}, 41(2), 190--195.

\bibitem[Heckman and Honor\'e(1989)]{heckmanhonore1989}
Heckman, J.~J. and Honor\'e, B.~E. (1989).
The identifiability of the competing risks model.
\emph{Biometrika}, 76(2), 325--330.

\bibitem[Hiabu et~al.(2025)]{hiabu2025}
Hiabu, M., Lo, S.~M.~S. and Wilke, R.~A. (2025).
Identifiability and estimation of the competing risks model under exclusion restrictions.
\emph{Statistica Neerlandica}, 79(1), e70003. doi:10.1111/stan.70003.

\bibitem[Ling et~al.(2020)]{ling2020}
Ling, C.~K., Fang, F. and Kolter, J.~Z. (2020).
Deep {A}rchimedean copulas.
In \emph{Advances in Neural Information Processing Systems 33}.

\bibitem[Lo and Wilke(2017)]{lowilke2017}
Lo, S.~M.~S. and Wilke, R.~A. (2017).
Identifiability of the sign of covariate effects in the competing risks model.
\emph{Econometric Theory}, 33(5), 1186--1217.

\bibitem[Lo and Wilke(2024)]{lowilke2022}
Lo, S.~M.~S. and Wilke, R.~A. (2024).
A single risk approach to the semiparametric competing risks model with parametric Archimedean risk dependence.
\emph{Journal of Multivariate Analysis}, 201, 105276.

\bibitem[Oakes(1989)]{oakes1989}
Oakes, D. (1989).
Bivariate survival models induced by frailties.
\emph{Journal of the American Statistical Association}, 84(406), 487--493.

\bibitem[Prentice et~al.(1978)]{prentice1978}
Prentice, R.~L., Kalbfleisch, J.~D., Peterson, A.~V., Flournoy, N., Farewell, V.~T. and Breslow, N.~E. (1978).
The analysis of failure times in the presence of competing risks.
\emph{Biometrics}, 34(4), 541--554.

\bibitem[Rivest and Wells(2001)]{rivestwells2001}
Rivest, L.-P. and Wells, M.~T. (2001).
A martingale approach to the copula-graphic estimator for the survival function under dependent censoring.
\emph{Journal of Multivariate Analysis}, 79(1), 138--155.

\bibitem[Schwarz et~al.(2013)]{schwarz2013}
Schwarz, M., Jongbloed, G. and Van~Keilegom, I. (2013).
On the identifiability of copulas in bivariate competing risks models.
\emph{Canadian Journal of Statistics}, 41(2), 291--303.

\bibitem[Shih et~al.(2026a)]{shih2026gumbel}
Shih, J.-H., Lo, S.~M.~S. and Wilke, R.~A. (2026a).
Identifiability of the semiparametric competing risks model with Gumbel dependence under exclusion restrictions.
\emph{Statistical Papers}, 67(5). doi:10.1007/s00362-026-01893-0.

\bibitem[Shih et~al.(2026b)]{shih2026}
Shih, J.-H., Lo, S.~M.~S. and Wilke, R.~A. (2026b).
Nonparametric regression with dependent censoring or competing risks.
Preprint, arXiv:2603.22914.

\bibitem[Tsiatis(1975)]{tsiatis1975}
Tsiatis, A. (1975).
A nonidentifiability aspect of the problem of competing risks.
\emph{Proceedings of the National Academy of Sciences}, 72(1), 20--22.

\bibitem[van~der Vaart(1998)]{vdv1998}
van~der Vaart, A.~W. (1998).
\emph{Asymptotic Statistics}.
Cambridge University Press, Cambridge.

\bibitem[van~der Vaart and Wellner(1996)]{vdvw1996}
van~der Vaart, A.~W. and Wellner, J.~A. (1996).
\emph{Weak Convergence and Empirical Processes}.
Springer, New York.

\bibitem[Wang(2012)]{wang2012}
Wang, A. (2012).
On the nonidentifiability property of Archimedean copula models under dependent censoring.
\emph{Statistics \& Probability Letters}, 82(3), 621--625.

\bibitem[Wang(2023)]{wang2023}
Wang, A. (2023).
The identifiability of copula models for dependent competing risks data with exponentially distributed margins.
\emph{Statistica Sinica}, 33(2), 983--1001.

\bibitem[Wang et~al.(2015)]{wang2015}
Wang, A., Chandra, K., Xu, R. and Sun, J. (2015).
The identifiability of dependent competing risks models induced by bivariate frailty models.
\emph{Scandinavian Journal of Statistics}, 42(2), 427--437.

\bibitem[Wiesner et~al.(2003)]{wiesner2003}
Wiesner, R., Edwards, E., Freeman, R., Harper, A., Kim, R., Kamath, P., Kremers, W., Lake, J., Howard, T., Merion, R.~M., Wolfe, R.~A. and Krom, R. (2003).
Model for end-stage liver disease (MELD) and allocation of donor livers.
\emph{Gastroenterology}, 124(1), 91--96.

\bibitem[Zhang et~al.(2024)]{zhang2024}
Zhang, W., Ling, C.~K. and Zhang, X. (2024).
Deep copula-based survival analysis for dependent censoring with identifiability guarantees.
\emph{Proceedings of the AAAI Conference on Artificial Intelligence}, 38(18), 20613--20621.

\bibitem[Zheng and Klein(1995)]{zhengklein1995}
Zheng, M. and Klein, J.~P. (1995).
Estimates of marginal survival for dependent competing risks based on an assumed copula.
\emph{Biometrika}, 82(1), 127--138.
\end{thebibliography}
\end{document}